\documentclass[12pt,letterpaper]{article}
\usepackage[T1]{fontenc}
\usepackage[margin=1in]{geometry}
\usepackage{amsmath,amssymb,amsthm,mathtools,txfonts,microtype}
\usepackage{xcolor,graphicx,booktabs,array,tikz}
\newcolumntype{L}[1]{>{\raggedright\arraybackslash}p{#1}}
\usetikzlibrary{arrows.meta,positioning,calc,fit,backgrounds}
\usepackage{caption,needspace,placeins,tocloft}
\usepackage[numbers,sort&compress]{natbib}

\usepackage[colorlinks=true,allcolors=blue!65!black,bookmarksdepth=2]{hyperref}
\newcommand{\doi}[1]{doi: \begingroup\urlstyle{rm}\href{https://doi.org/#1}{\nolinkurl{#1}}\endgroup}
\hypersetup{pdftitle={Two-way assisted quantum and secret-key capacities from bipartite state distillation},pdfauthor={Vishal Singh and Mark M. Wilde}}
\numberwithin{equation}{section}
\newtheorem{theorem}{Theorem}[section]
\newtheorem{lemma}[theorem]{Lemma}

\newtheorem{corollary}[theorem]{Corollary}
\theoremstyle{definition}

\theoremstyle{remark}

\newcommand{\Tr}{\operatorname{Tr}}
\newcommand{\supp}{\operatorname{supp}}
\newcommand{\Prob}{\mathbb P}
\newcommand{\E}{\mathbb E}
\newcommand{\eps}{\varepsilon}
\newcommand{\ket}[1]{\lvert #1\rangle}
\newcommand{\bra}[1]{\langle #1\rvert}
\newcommand{\proj}[1]{\ket{#1}\!\bra{#1}}
\newcommand{\braket}[2]{\langle #1|#2\rangle}
\newcommand{\norm}[1]{\left\|#1\right\|}
\definecolor{retain}{HTML}{245D75}
\definecolor{loss}{HTML}{884A23}
\definecolor{pale}{HTML}{EFF5F7}
\allowdisplaybreaks[2]
\makeatletter
\newcommand{\ContentsFile}{mtoc}
\def\ContentsListName{toc}
\newcommand{\PrintContentsList}{%
  \begingroup
  \let\StartContentsFile\@starttoc
  \renewcommand{\@starttoc}[1]{\StartContentsFile{\ContentsFile}}%
  \tableofcontents
  \endgroup}

\makeatother
\ifdefined\pdfglyphtounicode
  \InputIfFileExists{glyphtounicode-cmex.tex}{}{}
  \pdfglyphtounicode{nequal}{2260}
  \pdfglyphtounicode{nelement}{2209}
  \pdfglyphtounicode{colonequal}{2254}
  \ifdefined\pdfliteral
    \ifnum\pdfoutput>0\relax
      \let\originalmapsto\mapsto
      \let\originallongmapsto\longmapsto
      \newcommand{\copymappingarrow}[2]{\mathrel{%
        \pdfliteral direct {/Span << /ActualText <FEFF#1> >> BDC}%
        #2\pdfliteral direct {EMC}}}
      \renewcommand{\mapsto}{\copymappingarrow{21A6}{\originalmapsto}}
      \renewcommand{\longmapsto}{\copymappingarrow{27FC}{\originallongmapsto}}
    \fi
  \fi
\fi

\definecolor{ink}{HTML}{163347}
\definecolor{rust}{HTML}{994621}
\definecolor{mist}{HTML}{E5F1F4}
\definecolor{sand}{HTML}{FBEBDD}
\definecolor{slate}{HTML}{50616C}
\definecolor{graybg}{HTML}{F1F3F4}
\tikzset{
 scheme/.style={x=1cm,y=1cm,>=Latex,font=\small,text=ink,
   every node/.style={inner sep=1.7pt},line join=round},
 wire/.style={line width=.78pt,draw=ink},
 flow/.style={wire,-{Latex[length=2.0mm,width=1.4mm]}},
 msg/.style={draw=rust,double=white,double distance=1pt,line width=.42pt,
     -{Latex[length=2.2mm,width=1.6mm]}},
 gate/.style={draw=retain,line width=.75pt,fill=mist,rounded corners=1.6pt,
     minimum height=.66cm,minimum width=1.05cm,align=center,inner sep=3.5pt},
 local/.style={gate,fill=graybg,draw=slate},
 notice/.style={gate,fill=sand,draw=rust,text=rust},
 subtitle/.style={font=\bfseries\small,text=retain,anchor=west},
 muted/.style={text=slate,font=\footnotesize},
 subnote/.style={text=rust,font=\footnotesize},
 dot/.style={circle,inner sep=0pt,minimum size=4pt,fill=retain},
 cell/.style={minimum width=.88cm,minimum height=.58cm,inner sep=1pt,
 rounded corners=1.5pt,fill=mist,draw=retain,line width=.75pt},
 extra/.style={cell,fill=sand,draw=rust,text=rust,densely dashed}}

\newcommand{\N}{\mathcal{N}}
\newcommand{\M}{\mathcal{M}}
\newcommand{\id}{\operatorname{id}}
\newcommand{\ED}{E_D}
\newcommand{\KD}{K_D}
\newcommand{\Pt}{P_{\leftrightarrow}}

\newcommand{\Qt}{Q_{\leftrightarrow}}
\newcommand{\cS}{\mathcal S}
\newcommand{\cL}{\mathcal L}
\newcommand{\cT}{\mathcal T}
\newcommand{\cP}{\mathcal P}
\newcommand{\cD}{\mathcal D}
\newcommand{\cA}{\mathcal A}
\newcommand{\cF}{\mathcal F}
\newcommand{\cE}{\mathcal E}
\newcommand{\cR}{\mathcal R}
\newcommand{\av}{\overline{\theta}}
\newcommand{\rev}{\mathsf{T}}

\begin{document}
\let\WriteContentsLine\addtocontents
\renewcommand{\addtocontents}[2]{%
  \def\RequestedListName{#1}%
  \ifx\RequestedListName\ContentsListName
    \WriteContentsLine{\ContentsFile}{#2}%
  \else
    \WriteContentsLine{#1}{#2}%
  \fi}
\vspace*{0.055\textheight}
\begin{center}
{\LARGE\bfseries Two-way assisted quantum and secret-key capacities\\from bipartite state distillation\par}
\vspace{1.35em}{\large Vishal Singh\textsuperscript{1} and Mark M. Wilde\textsuperscript{2}\par}
\vspace{0.55em}{\small\itshape
\textsuperscript{1}Mathematical Quantum Information RIKEN Hakubi Research Team,\\
RIKEN Pioneering Research Institute and RIKEN Center for Quantum Computing,\\
Wako, Saitama 351-0198, Japan\\
\textsuperscript{2}School of Electrical and Computer Engineering,\\
Cornell University, Ithaca, NY, USA\par}
\end{center}

\vspace{1.5em}
\begin{abstract}
Can Alice and Bob postpone all classical communication until after the last transmission through a noisy quantum channel? We prove that they can, both for quantum communication with two-way classical assistance and for secret-key agreement with authenticated public communication. For every finite-dimensional memoryless quantum channel, the two-way assisted quantum capacity equals the maximum distillable entanglement of a state obtained by sending one share of a pure state through the channel. The secret-key capacity equals the corresponding supremum of the distillable key. Thus, at every rate below either capacity, Alice can repeat one preparation independently, and the parties can distill jointly at the end. For the converse, we consider $m$ independent runs of an adaptive protocol. Using exactly $m$ shared output states, we simulate one transmission across the runs with vanishing error on each output and its memories. Alice's measurement tells Bob which systems to keep. To bound the error, we combine convex splitting on the references with a random choice of how many extra systems to prepare in each state. Strong superadditivity lets us distill from the resulting marginals simultaneously, even when the shields protecting different keys are correlated. In fixed dimensions, we establish uniform continuity of the two-way assisted quantum capacity and continuity of the secret-key capacity wherever the former is positive.
\end{abstract}

\clearpage
\begingroup
\setlength{\cftbeforesecskip}{9pt}
\setlength{\cftbeforesubsecskip}{1.25pt}
\renewcommand{\contentsname}{Contents}
\pdfbookmark[1]{Contents}{main-contents}
\PrintContentsList
\endgroup
\clearpage

\setlength{\jot}{2pt}
\setlength{\abovedisplayskip}{8pt plus 2pt minus 4pt}
\setlength{\belowdisplayskip}{8pt plus 2pt minus 4pt}
\setlength{\belowdisplayshortskip}{6pt plus 2pt minus 2pt}
\setlength{\textfloatsep}{14pt plus 2pt minus 2pt}

\section{Introduction}\label{sec:intro}
\subsection{Background and motivation}
Suppose that Alice prepares a pair of qubits in a maximally entangled state and sends one of the qubits to Bob through a quantum erasure channel. Bob knows whether he received the qubit or an erasure symbol. By informing Alice of the locations of the erasures, he enables her to identify the qubits in her laboratory that are maximally entangled with qubits in his. If the erasure probability is $p$, then they obtain $1-p$ ebits per channel use in the limit of many independent transmissions. This rate is optimal even if Bob reports each erasure immediately and Alice is free to change her subsequent transmissions \cite{BDS97}.

In this example, Bob can wait until the end to tell Alice everything that she needs to know. There is a considerable difference, in general, between learning the outcome of an experiment in time to choose the next experiment and learning it after all the experiments have taken place. Can Alice and Bob always afford to wait if their goal is to communicate quantum information at the highest possible rate? What if they want to agree on a secret key and an eavesdropper hears every classical message?

To state the question more precisely, let $\N\colon A\to B$ be a quantum channel from Alice to Bob. They start without shared entanglement and are allowed local operations and classical communication (LOCC) before, between, and after uses of $\N$. An ebit is equivalent to one use of a noiseless qubit channel in this setting. Alice can send one share of a maximally entangled pair through the noiseless channel, and, conversely, she can use an ebit and classical communication to teleport a qubit to Bob \cite{BBCJPW93}. The two-way assisted quantum capacity $\Qt(\N)$ is thus the optimal asymptotic rate at which they can generate ebits.

\begin{figure}[!t]
\centering
\IfFileExists{figures/overview.pdf}{%
\includegraphics[width=0.99\linewidth]{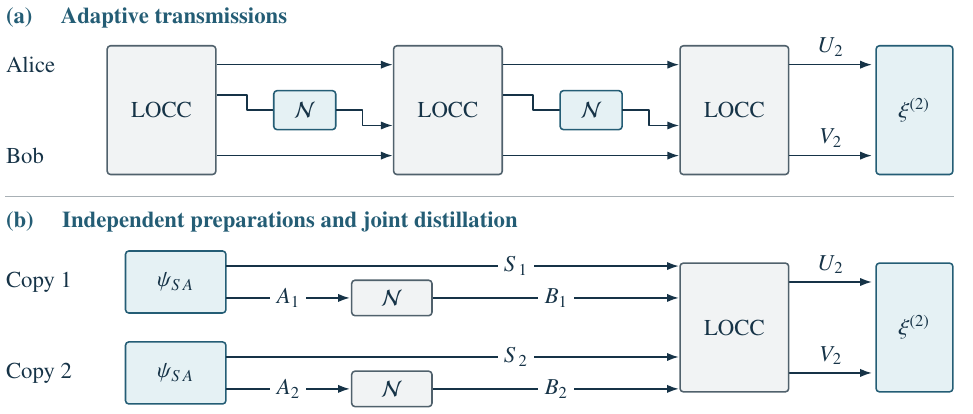}}{%
\resizebox{0.99\linewidth}{!}{%
\begin{tikzpicture}[scheme]
\path[use as bounding box] (0,0) rectangle (16.4,6.94);
\node[subtitle] at (0,6.67) {(a) \quad Adaptive transmissions};
\foreach \y/\name in {5.88/Alice,4.34/Bob,2.20/{Copy 1},.66/{Copy 2}}{
 \node[anchor=west] at (0,\y) {\name};}
\foreach \x in {2.7,7.55,12.4}{
 \node[local,minimum width=1.84cm,minimum height=2.18cm] at (\x,5.11) {LOCC};}
\foreach \x in {5.125,9.975}{
 \draw[flow] (\x-1.49,5.88)--(\x+1.49,5.88);
 \draw[flow] (\x-1.49,4.34)--(\x+1.49,4.34);
 \draw[wire] (\x-1.49,5.37)--(\x-.98,5.37)--(\x-.98,5.11)--(\x-.53,5.11);
 \node[gate] at (\x,5.11) {$\N$};
 \draw[flow] (\x+.53,5.11)--(\x+.98,5.11)--(\x+.98,4.85)--(\x+1.49,4.85);}
\foreach \y/\n in {4.34/V,5.88/U,.66/V,2.20/U}{
 \draw[flow] (13.33,\y)--(14.73,\y) node[midway,above=2pt] {$\n_2$};}
\foreach \y in {5.11,1.43}{\node[gate,minimum width=1.30cm,minimum height=2.18cm] at (15.45,\y) {$\xi^{(2)}$};}
\draw[slate!50,line width=.5pt] (.05,3.65)--(16.12,3.65);
\node[subtitle] at (0,3.22) {(b) \quad Independent preparations and joint distillation};
\foreach \y/\j in {2.20/1,.66/2}{
 \node[gate,minimum width=1.70cm,minimum height=1.05cm] at (2.94,\y) {$\psi_{SA}$};
 \draw[flow] (3.8,\y+.27)--(11.46,\y+.27) node[pos=.64,fill=white,inner sep=2.8pt] {$S_{\j}$};
 \draw[flow] (3.8,\y-.27)--(5.89,\y-.27) node[midway,fill=white,inner sep=2.8pt] {$A_{\j}$};
 \node[local,minimum width=1.36cm,minimum height=.60cm] at (6.6,\y-.27) {$\N$};
 \draw[flow] (7.30,\y-.27)--(11.46,\y-.27) node[midway,fill=white,inner sep=2.8pt] {$B_{\j}$};}
\node[local,minimum width=1.84cm,minimum height=2.18cm] at (12.4,1.43) {LOCC};
\end{tikzpicture}%
}}
\caption{Two protocols for generating entanglement. Time runs from left to right. In (a), Bob can tell Alice what happened in the first transmission before she prepares the second input. In (b), Alice prepares two copies of $\psi_{SA}$ independently. The parties wait until both transmissions are complete to perform LOCC. In either case, they want their final state $\xi^{(2)}_{U_2V_2}$ to approximate $\ell_2$ ebits. The criterion for $n$ transmissions is given in \eqref{eq:q}. Theorem~\ref{thm:main} shows that the two procedures attain the same optimal asymptotic rate.}
\label{fig:overview}
\end{figure}

Consider the following particular protocol. Alice prepares a pure state $\psi_{SA}$, holds on to system $S$, and sends system $A$ through $\N$. Let $\id_S$ denote the identity channel on $S$. After one transmission, they share the state
\begin{equation}
 \rho_{SB}\coloneqq(\id_S\otimes\N_{A\to B})(\psi_{SA}).
 \label{eq:basic}
\end{equation}
By repeating this procedure independently, they obtain as many copies of $\rho_{SB}$ as there are transmissions. The optimal rate at which they can distill ebits from these copies by LOCC is the distillable entanglement $\ED(S:B)_\rho$ \cite{BDSW96,DW05}. It follows immediately that
\begin{equation}
 \Qt(\N)\geq \sup_{\psi_{SA}}\ED(S:B)_{(\id_S\otimes\N)(\psi)} ,
 \qquad S\simeq A ,
 \label{eq:obvious}
\end{equation}
where the supremum is over pure states. Figure~\ref{fig:overview} depicts the two protocols under consideration.

There are two apparent shortcomings of the protocol leading to \eqref{eq:obvious}. First, even if Alice does not wait for feedback, she could prepare a single state entangled across all of the channel inputs. Second, she could retain a quantum memory and act on it in response to Bob's messages. We prove that neither freedom increases the optimal rate in \eqref{eq:obvious}. The same conclusion holds for secret key, even though some states with no distillable entanglement have positive distillable key \cite{HHHO05,HHHO09}.

\subsection{From teleportation simulation to a general channel}
The reverse inequality in \eqref{eq:obvious} has a particularly instructive proof for certain channels. Suppose that Alice and Bob can simulate the action of $\N$ on an arbitrary input, including its correlations with a reference, by LOCC and one copy of a bipartite state $\omega$. Replace each use of $\N$ in an $n$-use adaptive protocol by this simulation. What remains is a single LOCC channel acting on $n$ copies of $\omega$. Thus $\Qt(\N)\leq\ED(\omega)$. If, in addition, Alice and Bob can obtain $\omega$ from one use of $\N$ by LOCC, then $\Qt(\N)=\ED(\omega)$.

Bennett, DiVincenzo, Smolin, and Wootters gave this argument for mutually convertible states and channels in 1996 \cite[Section~V]{BDSW96}. In particular, the argument applies to a qubit Pauli channel and the associated Bell-diagonal state. The ability to recover the resource state from the channel is called \emph{resource seizability} \cite[Definition~2]{Wilde18}. Christandl and M\"uller-Hermes called the equivalent property \emph{implementability from the image} and exhibited a channel that does not have this property \cite[Appendix~A]{CMH17}. See also \cite[Appendix~A]{Wilde18}. To see how resource seizability leads to equality in \eqref{eq:obvious}, consider the state just before the channel use that produces $\omega$. It is separable between Alice and Bob, so they can prepare it by choosing a classical label, preparing a pure state of Alice's input and memory, and preparing a local state at Bob depending on the label. Alice can retain the label and send it to Bob after transmission. As we show in \eqref{eq:anyensemble}, a single purification of the average input allows Alice to generate this labeled ensemble locally. Thus one choice of $\psi_{SA}$ in \eqref{eq:obvious} suffices to obtain $\omega$ by LOCC.

The requirement that Alice and Bob can recover $\omega$ matters. For example, Alice could always teleport the input to Bob and have him apply $\N$ locally. The entanglement consumed by this simulation can substantially exceed the capacity, even for a channel that discards its input and prepares a fixed state.

M\"uller-Hermes developed teleportation simulation as a method for bounding assisted capacities \cite[Chapter~4]{MH12}. Pirandola, Laurenza, Ottaviani, and Banchi combined the reduction of adaptive protocols with relative-entropy bounds and obtained capacity formulas for several channels \cite[Lemma~3 and Theorem~5]{PLOB17}. For finite-dimensional channels admitting an exact simulation with their normalized Choi state, the secret-key formula in \eqref{eq:introkey} reduces to \cite[Proposition~6]{PLOB17}. Wilde, Tomamichel, and Berta established strong converse bounds for private communication over teleportation-simulable channels \cite{WTB17}. See also the treatment of teleportation simulation and the historical discussion in \cite[Chapters~5 and~19]{KLW26}. For a general channel, useful converse bounds follow from the squashed entanglement of a channel \cite{TGW14}, amortized entanglement \cite{KW18}, and the max-Rains information \cite{BW18}. These bounds compare the entanglement available before and after a channel use.

Horodecki \textit{et al}.~related capacities to the coherent information obtainable from a communication protocol \cite{HHH00}. Devetak and Winter stated a regularized expression for the two-way assisted quantum capacity in terms of the coherent information after LOCC \cite[Theorem~4.1]{DW05}. The expression there allows a general pure input state on a reference and $n$ channel inputs, followed by $\N^{\otimes n}$ and a two-way LOCC channel. We distinguish two steps in passing from an adaptive protocol to \eqref{eq:obvious}. One must account for operations interleaved with the transmissions, and one must show that a tensor power of a single pure state suffices. The proof below addresses both steps.

A related qualitative question is whether the two-way assisted quantum capacity is positive \cite{HHHBinding,DCH04}. The normalized Choi state of $\N$ is the state in \eqref{eq:basic} obtained by taking $\psi_{SA}$ maximally entangled. With this shared state, Alice can simulate $\N$ probabilistically by accepting the outcome of the teleportation measurement corresponding to the identity correction. This outcome has probability $1/|A|^2$ for every input, so requiring success at all $n$ transmissions has probability $|A|^{-2n}$. This small probability suffices to establish that $\Qt(\N)>0$ if and only if its normalized Choi state is distillable. Indeed, at positive capacity, fix one finite protocol whose output has positive distillable entanglement, as guaranteed by \eqref{eq:nearbell} in Appendix~\ref{app:hash}. By repeating the simulation of this fixed protocol independently, Alice and Bob obtain a positive fraction of successful runs and can distill from their outputs. Conversely, Alice can distribute copies of the Choi state by sending halves of maximally entangled states through the channel. To prove equality in \eqref{eq:obvious}, we need a simulation that also accounts for the rate at which the shared states are consumed.

\subsection{Summary of results}
Our main result, Theorem~\ref{thm:main}, establishes that for every finite-dimensional channel $\N\colon A\to B$,
\begin{equation}
 \Qt(\N)=\max_{\substack{\psi_{SA}\ {\rm pure}\\ S\simeq A}}
 \ED(S:B)_{(\id_S\otimes\N)(\psi)} .
 \label{eq:intro}
\end{equation}
Now allow Eve to collect every channel environment and a copy of every public message. Write $\Pt(\N)$ for the secret-key agreement capacity with two-way public communication and $\KD$ for distillable key. Our second main result, Theorem~\ref{thm:key}, is that
\begin{equation}
 \Pt(\N)=\sup_{\substack{\psi_{SA}\ {\rm pure}\\ S\simeq A}}
 \KD(S:B)_{(\id_S\otimes\N)(\psi)} .
 \label{eq:introkey}
\end{equation}
Both optimizations involve one channel use, although distillation can involve arbitrarily many copies. The maximum in \eqref{eq:intro} is attained. In \eqref{eq:introkey}, one input suffices for any rate below capacity, and the supremum is attained for qubit inputs (Appendix~\ref{sec:cost}).

We prove a more detailed statement. Fix an adaptive protocol with $n$ transmissions, and let $\theta_t$ be the average input state just before transmission $t$, with all measurement outcomes averaged according to their actual probabilities. Let $\av\coloneqq n^{-1}\sum_{t=1}^n\theta_t$. The distillable entanglement of the final state is at most $n$ times the distillable entanglement obtained by sending one share of a purification of $\av$ through $\N$. The same bound holds for distillable key, with the final state including the shields that protect the key.

How can we account for feedback? Imagine running the same protocol independently many times and grouping the inputs to a fixed transmission across the runs. Pirandola used this grouping in converses for bosonic channels \cite[Figure~4 and Appendix~B.5]{PirLoss}. For the qubit amplitude-damping channel, Pirandola established the reduction to identical pairs and joint distillation in \cite[Section~VI.A, Eq.~(46)]{Pir26b}. The simulation there tracks pairs of runs to control the excitation count at the next transmission. The rate bound uses the coherent information of the individual final outputs \cite[Appendix~I, Eqs.~(I6)--(I7)]{Pir26b}.

Here we simulate just one transmission on independent copies of its input and memories. Each output must have the correct correlations with its memories in the limit. Alice and Bob can distill from all the marginals simultaneously, even if the simulation correlates the runs. This gives an exact inequality for distillable entanglement (Lemma~\ref{lem:onestep}). We apply the inequality backward through the original protocol, beginning with the last transmission. In this way, we never feed simulated outputs into the next simulation.

In port-based teleportation \cite{IH08,SHO13}, extended to several inputs in \cite{KMSH21,MSK21}, Alice tells Bob which systems, called ports, to keep and in which order. Simulations for adaptive channel discrimination use many Choi states per transmission \cite{PLLP19}. How can we use just one shared pair per transmission? Knowing the input marginal lets us design Alice's measurement by prescribing the joint state of the references and Bob's ports for each outcome. For the error analysis, we follow one of the shared pairs, chosen uniformly at random, to its position among the ports. A convex-split estimate \cite{ADJ17,Gour25,MWCS26} and a choice of correlated extra ports give a simulation error tending to zero uniformly over input marginals of fixed dimension. With a different resource, we obtain deterministic multi-port teleportation. When Bob can only select and order the output ports, the optimal joint entanglement fidelity for $m$ qubits tends to one if and only if the number of extra ports grows faster than $\sqrt m$ (Appendix~\ref{app:canonical}).

By \eqref{eq:intro}, we can compare two channels on the same pure input. The continuity theorem of Schmitt and Sutter \cite[Theorem~1.2]{SS26} then gives a uniform continuity bound for $\Qt$ (Corollary~\ref{cor:continuity}). This resolves the continuity question raised in \cite{LS09}, including the case of positive capacity and a rank-deficient Choi state singled out in \cite[Open Problem~S7]{DBH26}. For secret key, we use the state conversion of \cite[Lemma~2.1]{SS26} to prove continuity at every channel with positive two-way assisted quantum capacity (Corollary~\ref{cor:keylocal}). We also prove the equivalence noted in \cite[Open Problem~S7]{DBH26} between global continuity of secret-key capacity and of distillable key.

\subsection{Organization of this paper}
Section~\ref{sec:prelim} reviews the properties of distillable entanglement needed for the converse. Section~\ref{sec:proof} proves the capacity formula \eqref{eq:intro} assuming the simulation in Theorem~\ref{thm:sim}. Section~\ref{sec:simulation} constructs the simulation, and Section~\ref{sec:counts} proves the decoupling estimate on which it relies. A reader interested first in secret-key agreement can proceed directly from Section~\ref{sec:proof} to Section~\ref{sec:key}, where we prove \eqref{eq:introkey} and study continuity. Section~\ref{sec:conclusion} concludes.

Appendix~\ref{app:hash} gives distillation bounds for approximate target states. Appendix~\ref{app:block} explains why we control individual outputs. Appendices~\ref{sec:examples} and~\ref{app:further} treat input constraints, symmetries, parallel channels, and forward communication. Appendix~\ref{app:canonical} gives a bound for canonical purifications and determines how many extra ports are needed for reliable teleportation of an entire block of qubits.

\section{Distilling entanglement from correlated systems}\label{sec:prelim}
We first explain why it is sufficient to simulate the individual output states of a channel. The essential property is strong superadditivity of distillable entanglement. To see its content, suppose that Alice holds $X_1X_2$ and Bob holds $Y_1Y_2$. Even if $X_1Y_1$ and $X_2Y_2$ are correlated, they can distill the entanglement available in $X_1Y_1$ and that available in $X_2Y_2$ simultaneously.

\subsection{States, channels, and purifications}\label{sec:states}
We fix conventions for the two kinds of states that occur in a simulation. One is an input state with a reference system that neither party can access. The other is a shared resource state, one share of which Alice can manipulate.

All systems are finite dimensional. At each blocklength we allow an arbitrary finite number of LOCC rounds with finite message alphabets and no bound on the classical communication rate. We denote the dimension of $A$ by $|A|$. A state on $A$ is a positive semidefinite operator with unit trace, and $\cS(A)$ denotes the set of such states. A channel is a completely positive, trace-preserving linear map. We write $A^m\coloneqq A_1\cdots A_m$ for $m$ copies of $A$, and $\theta_A^{\otimes m}$ for the state in which the $m$ systems are prepared independently in the state $\theta_A$. The channel $\N^{\otimes m}$ applies $\N$ to each of the $m$ systems. A tensor product with zero factors is the scalar one.

Fix orthonormal bases of the isomorphic systems $S$ and $A$. For $\theta_A\in\cS(A)$, define the canonical purification and the corresponding channel output as
\begin{align}
 \ket{\psi^\theta}_{SA}
 &\coloneqq (I_S\otimes\sqrt{\theta_A})\sum_{a=1}^{|A|}\ket a_S\ket a_A,
 \qquad \psi^\theta_{SA}\coloneqq\proj{\psi^\theta}_{SA},\label{eq:canonical}\\
 \rho^\theta_{SB}
 &\coloneqq(\id_S\otimes\N_{A\to B})(\psi^\theta_{SA}).
 \label{eq:resource}
\end{align}
Here and throughout, $I$ denotes the identity operator. The reduced states of $\psi^\theta_{SA}$ on $A$ and $S$ are $\theta$ and $\theta^\rev$, respectively, where $\rev$ denotes transposition in the chosen basis. We use the same convention for a composite system, with the product basis. In particular, for states $\alpha$ and $\beta$ on the same system,
\begin{equation}
 \langle\psi^\alpha|\psi^\beta\rangle
 =\sum_a\bra a\sqrt\alpha\sqrt\beta\ket a
 =\Tr[\sqrt\alpha\sqrt\beta].
 \label{eq:overlap}
\end{equation}
The right side is real and nonnegative. Every purification of $\theta_A$ is related to \eqref{eq:canonical} by an isometry on the support of the purifying system \cite[Theorem~5.1.1]{Wilde17}. Consequently, the choice of purification does not affect the distillable entanglement of \eqref{eq:resource}.

We measure the distance between states $\alpha$ and $\beta$ by the normalized trace distance $\frac12\norm{\alpha-\beta}_1$. The trace norm of an operator $Z$ and the fidelity of $\alpha$ and $\beta$ are defined as
\begin{align}
 \norm{Z}_1&\coloneqq\Tr[\sqrt{Z^\dagger Z}],\label{eq:norm}\\
 F(\alpha,\beta)&\coloneqq\norm{\sqrt{\alpha}\sqrt{\beta}}_1^2 .
 \label{eq:fidelity}
\end{align}
Trace distance contracts under channels and satisfies the Fuchs--van de Graaf inequalities~\cite{FvdG99}
\begin{equation}
 1-\sqrt{F(\alpha,\beta)}\leq\frac12\norm{\alpha-\beta}_1
 \leq\sqrt{1-F(\alpha,\beta)} .
 \label{eq:fvg}
\end{equation}
The upper bound is an equality for two pure states.

\subsection{Operational definitions}\label{sec:definitions}
To compare the two rates in \eqref{eq:intro}, we use the same target state and the same error criterion for both tasks. Let $\Phi_M$ denote the maximally entangled state of Schmidt rank $M$, where
\begin{equation}
 \ket{\Phi_M}_{UV}\coloneqq \frac{1}{\sqrt M}\sum_{i=1}^M\ket i_U\ket i_V,
 \qquad \Phi_M\coloneqq\proj{\Phi_M}.
 \label{eq:phi}
\end{equation}
One ebit is a shared state $\Phi_2$. Up to a local relabeling, $\ell$ ebits are in the state $\Phi_{2^\ell}$. All logarithms are to base two.

Let $\omega_{XY}$ be a bipartite state shared by Alice and Bob. A rate $R\geq 0$ is achievable for distillation if, for each blocklength $n$, Alice and Bob can apply an LOCC channel $\cD_n$ to $n$ copies of $\omega_{XY}$ with the goal of producing $\ell_n$ ebits, where the nonnegative integers $\ell_n$ and the channels $\cD_n$ satisfy
\begin{equation}
 \lim_{n\to\infty}\frac12\norm{\cD_n(\omega_{XY}^{\otimes n})-\Phi_{2^{\ell_n}}}_1=0,
 \qquad \liminf_{n\to\infty}\frac{\ell_n}{n}\geq R.
 \label{eq:ed}
\end{equation}
The supremum of these rates is $\ED(X:Y)_\omega$, also denoted by $\ED(\omega)$ when the division of the systems is understood. We group Alice's systems together and Bob's systems together when writing tensor products of shared states. In particular, if $\Lambda$ is an LOCC channel and $m$ is a positive integer, then
\begin{align}
 \ED(\Lambda(\omega))&\leq\ED(\omega),\label{eq:mon}\\
 \ED(\omega^{\otimes m})&=m\ED(\omega).\label{eq:weak}
\end{align}
For \eqref{eq:mon}, Alice and Bob can perform $\Lambda$ on each copy before distilling. Equality~\eqref{eq:weak} is called \emph{weak additivity} of distillable entanglement \cite[condition~(E4) and discussion following Definition~16]{DHR02}. Indeed, $n$ copies of $\omega^{\otimes m}$ are $mn$ copies of $\omega$, so an achievable rate of $R$ ebits per copy of $\omega$ yields $mR$ ebits per group. Conversely, from $n$ copies of $\omega$, Alice and Bob can form $\lfloor n/m\rfloor$ groups. Discarding fewer than $m$ copies has no effect on the asymptotic rate.

In the channel coding problem, $n$ counts transmissions through $\N$, and $\ell_n$ is the number of ebits the parties aim to generate in these $n$ transmissions. Figure~\ref{fig:overview}(a) illustrates the case $n=2$. Alice and Bob initially have only local systems in a product state. They can perform LOCC with arbitrary finite-dimensional memories. In particular, they can keep classical records and choose later operations as a function of these records. Denote the final state of an $n$-use protocol by $\xi^{(n)}_{U_nV_n}$, with $|U_n|=|V_n|=2^{\ell_n}$. The two-way assisted quantum capacity $\Qt(\N)$ is the supremum of rates $R\geq0$ for which a sequence of such protocols satisfies
\begin{equation}
 \lim_{n\to\infty}\frac12\norm{\xi^{(n)}_{U_nV_n}-\Phi_{2^{\ell_n}}}_1=0,
 \qquad \liminf_{n\to\infty}\frac{\ell_n}{n}\geq R.
 \label{eq:q}
\end{equation}
The equivalence with quantum transmission follows by teleportation as discussed in Section~\ref{sec:intro}. Indeed, using an imperfect resource in place of $\Phi_{2^{\ell_n}}$ changes the teleported state, including a reference, by at most the trace distance in \eqref{eq:q}, by contractivity. Conversely, by applying a reliable transmission code to one share of a locally prepared maximally entangled state, Alice and Bob generate entanglement with at most the transmission error.

\subsection{Why individual marginals suffice}\label{sec:strong}
There are two issues in using approximate marginals to bound a rate. The marginals can be correlated with one another, and each can differ slightly from the desired state. Strong superadditivity of distillable entanglement was noted in \cite{MSW04,WGC06}. The following two properties address these issues separately. They are also useful in the study of marginal transformations in quantum resource theories \cite{FLTP23,GKS24,APS26}.

\Needspace{8\baselineskip}
\begin{lemma}[Strong superadditivity {\cite[Supplemental Material, Proposition~9]{GKS24}}]\label{lem:strong}
Let $m$ be a positive integer. Suppose that Alice holds $X_1\cdots X_m$ and Bob holds $Y_1\cdots Y_m$ in a state $\Omega$. The distillable entanglement $\ED$ defined by \eqref{eq:ed} satisfies
\begin{equation}
 \ED(X_1\cdots X_m:Y_1\cdots Y_m)_\Omega
 \geq\sum_{i=1}^m \ED(X_i:Y_i)_\Omega .
 \label{eq:strong}
\end{equation}
Here $\ED(X_i:Y_i)_\Omega$ is evaluated on the marginal $\Omega_{X_iY_i}$. The pairs need not be independent.
\end{lemma}
\begin{proof}
Fix $m$. We use $b$ for the number of independent copies of $\Omega$ in \eqref{eq:ed}, reserving $n$ for the number of transmissions in \eqref{eq:q}. The state on $X_i^bY_i^b$ is exactly $\Omega_{X_iY_i}^{\otimes b}$. For each $i$, apply a distillation protocol as in \eqref{eq:ed} to $X_i^bY_i^b$ alone. The operations on the other systems are trace preserving and leave the marginal output of this protocol unchanged.

Denote the joint output state by $\zeta$ and the target projector for pair $i$ by $\Phi^{(i)}$. For purposes of the following calculation, a projector on one output pair acts as the identity on the others. These projectors commute, so that
\begin{align}
 I-\bigotimes_{i=1}^m\Phi^{(i)}
 &\leq\sum_{i=1}^m(I-\Phi^{(i)}),\label{eq:union}\\
 1-\Tr\!\left[\left(\bigotimes_{i=1}^m\Phi^{(i)}\right)\zeta\right]
 &\leq\sum_{i=1}^m\left(1-\Tr[\Phi^{(i)}\zeta_i]\right).
 \label{eq:union2}
\end{align}
Inequality~\eqref{eq:union} follows by considering the common eigenbasis. Every summand in \eqref{eq:union2} tends to zero as $b\to\infty$. Since $m$ is fixed, the fidelity with the pure product target tends to one, and \eqref{eq:fvg} implies convergence in trace distance. The number of ebits is the sum of the numbers distilled by the individual protocols. Taking their rates arbitrarily close to the corresponding distillable entanglements proves \eqref{eq:strong}.
\end{proof}

The second property is lower semicontinuity of distillable entanglement \cite[Proposition~8.7]{Kretschmann07}. For each fixed state $\omega_{XY}$ and each $\delta>0$, there exists $\eta>0$ such that
\begin{equation}
 \frac12\norm{\omega-\omega'}_1\leq\eta
 \quad\Longrightarrow\quad
 \ED(\omega')\geq\ED(\omega)-\delta .
 \label{eq:lsc}
\end{equation}
It is helpful to recall why this one-sided assertion holds. A fixed distillation protocol on a sufficiently large, finite number of copies of $\omega$ still produces a state close to maximally entangled when applied to copies of a nearby state $\omega'$. The hashing inequality then yields a rate close to the original rate. Appendix~\ref{app:hash} gives the details, including the estimate for an imperfect maximally entangled state that we use below. In particular, our proof of the capacity formula with a supremum requires only \eqref{eq:lsc}. We use the full continuity theorem of Schmitt and Sutter \cite{SS26} to prove attainment and the uniform continuity bound.

\section{The capacity formula}\label{sec:proof}
We now give the proof of \eqref{eq:intro}, assuming a simulation theorem that we state precisely below. We first consider one transmission by Alice when she and Bob already share an arbitrary state. We then apply the resulting inequality to each transmission of an adaptive protocol. The final step explains why a single pure state suffices even when the protocol uses many different input states.

We can parameterize Alice's pure input by the state $\theta_A$ of the system she sends. Indeed, all purifications of $\theta_A$ are equivalent up to a local isometry on the purifying system. For a channel $\N\colon A\to B$, set
\begin{equation}
 f_\N(\theta)\coloneqq\ED(S:B)_{\rho^\theta}.
 \label{eq:f}
\end{equation}

\Needspace{18\baselineskip}
\begin{theorem}[Two-way assisted quantum capacity]\label{thm:main}
Let $\N\colon A\to B$ be a finite-dimensional memoryless channel. Let $\cS(A)$ denote the states on $A$. For each $\theta\in\cS(A)$, Alice prepares the canonical purification \eqref{eq:canonical}, retains $S$, and sends $A$ through $\N$ to Bob. Let $\rho^\theta_{SB}$ be the resulting state in \eqref{eq:resource}, and let $f_\N(\theta)$ in \eqref{eq:f} be its distillable entanglement \eqref{eq:ed}. The two-way assisted quantum capacity defined by \eqref{eq:q} satisfies
\begin{equation}
 \Qt(\N)=\max_{\theta\in\cS(A)} f_{\N}(\theta).
 \label{eq:main}
\end{equation}
More precisely, suppose Alice and Bob start without shared entanglement, use $\N$ a positive integer $n$ times with LOCC assistance, and end with $\xi_{UV}$ on Alice's system $U$ and Bob's system $V$. Let $\theta_t$ be the unconditional input state for transmission $t\in\{1,\ldots,n\}$. Then
\begin{align}
 \ED(U:V)_\xi
 &\leq \ED\!\left(\rho^{\theta_1}\otimes\cdots\otimes\rho^{\theta_n}\right)
 \label{eq:product-bound}\\
 &\leq n f_{\N}(\av),\qquad
 \av\coloneqq\frac1n\sum_{t=1}^n\theta_t .
 \label{eq:mean-bound}
\end{align}
\end{theorem}

The state $\theta_t$ in Theorem~\ref{thm:main} is unconditional. For example, Bob could obtain a fair bit $Z$ after the first transmission and ask Alice to send $\ket0$ if $Z=0$ and $\ket+\coloneqq(\ket0+\ket1)/\sqrt2$ if $Z=1$. The state of the record and the second input, and the reduced state of the second input, are then
\begin{align}
 \lambda_{ZA}&\coloneqq\tfrac12\proj0_Z\otimes\proj0_A
              +\tfrac12\proj1_Z\otimes\proj+_A,\label{eq:feedback}\\
 \theta_2&=\Tr_Z[\lambda_{ZA}]=\tfrac12(\proj0_A+\proj+_A).
 \label{eq:feedback-marg}
\end{align}
An essential point in proving \eqref{eq:product-bound} is to retain the correlations with $Z$ in \eqref{eq:feedback} when using a simulation designed for $\theta_2$ in \eqref{eq:feedback-marg}.

\subsection{A simulation criterion for one transmission}\label{sec:marginal}
Imagine running the protocol in Figure~\ref{fig:overview}(a) independently $m$ times. Pause each run just before transmission $t$. At this point, Alice holds the input $A$ and her memory $X$, and Bob holds his memory $Y$. Write $\lambda^{(t)}_{XAY}$ for their joint state in one run, including the classical records. The records can differ from run to run. Nevertheless, the state across all runs is $(\lambda^{(t)}_{XAY})^{\otimes m}$, since the runs are independent. Each input has the same marginal $\theta_t$.

\begin{figure}[!t]
\centering
\IfFileExists{figures/parallel.pdf}{%
\includegraphics[width=0.99\linewidth]{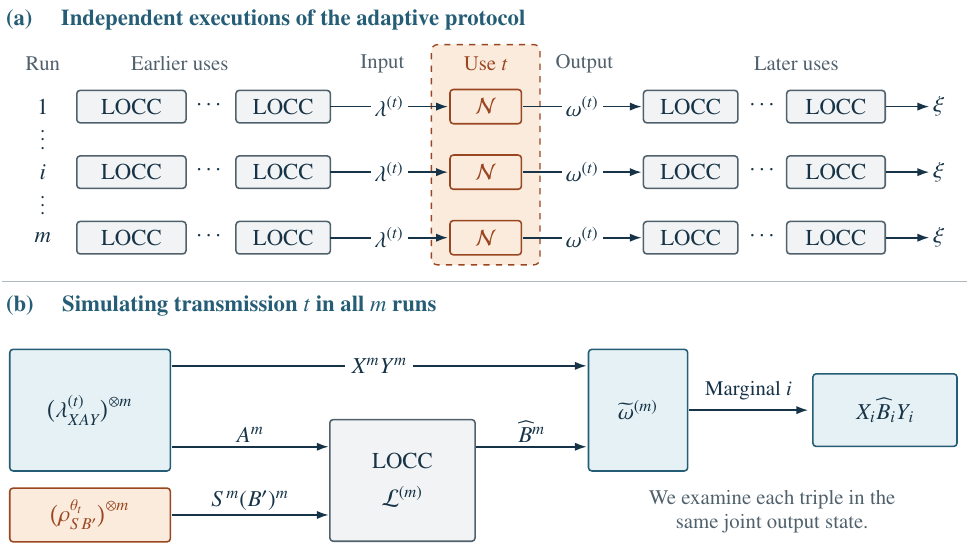}}{%
\resizebox{0.99\linewidth}{!}{%
\begin{tikzpicture}[scheme]
\path[use as bounding box] (0,0) rectangle (16.4,9.33);
\node[subtitle] at (0,9.03) {(a) \quad Independent executions of the adaptive protocol};
\filldraw[rounded corners=3pt,fill=sand,draw=rust,dashed,line width=.65pt]
 (7.27,4.88) rectangle (9.11,8.61);
\node[muted] at (.69,8.28) {Run};
\node[muted] at (3.01,8.28) {Earlier uses};
\node[muted] at (6.44,8.28) {Input};
\node[subnote] at (8.19,8.28) {Use $t$};
\node[muted] at (9.86,8.28) {Output};
\node[muted] at (13.45,8.28) {Later uses};
\foreach \i/\y in {1/7.56,i/6.45,m/5.34}{
 \node at (.69,\y) {$\i$};
 \node[local,minimum width=1.85cm,minimum height=.55cm] at (2.19,\y) {LOCC};
 \node at (3.53,\y) {$\cdots$};
 \node[local,minimum width=1.60cm,minimum height=.55cm] at (4.76,\y) {LOCC};
 \draw[flow] (5.56,\y)--(7.55,\y) node[midway,fill=white,inner sep=2pt] {$\lambda^{(t)}$};
 \node[notice,minimum height=.58cm,minimum width=1.21cm,inner sep=2pt] at (8.19,\y) {$\N$};
 \draw[flow] (8.82,\y)--(10.83,\y) node[midway,fill=white,inner sep=2pt] {$\omega^{(t)}$};
 \node[local,minimum width=1.60cm,minimum height=.55cm] at (11.66,\y) {LOCC};
 \node at (12.90,\y) {$\cdots$};
 \node[local,minimum width=1.67cm,minimum height=.55cm] at (14.12,\y) {LOCC};
 \draw[flow] (14.96,\y)--(15.7,\y) node[right] {$\xi$};}
\foreach \y in {7.1,5.99}{\node[font=\footnotesize] at (.69,\y) {$\vdots$};}
\draw[slate!45] (0,4.60)--(16.34,4.60);
\node[subtitle] at (0,4.18) {(b) \quad Simulating transmission $t$ in all $m$ runs};
\node[gate,minimum height=2.06cm,minimum width=2.72cm] at (1.49,2.42)
 {$\big(\lambda^{(t)}_{XAY}\big)^{\otimes m}$};
\node[notice,minimum height=.91cm,minimum width=2.72cm] at (1.49,.645)
 {$\big(\rho^{\theta_t}_{SB'}\big)^{\otimes m}$};
\draw[flow] (2.87,3.17)--(9.9,3.17) node[midway,fill=white,inner sep=3pt] {$X^mY^m$};
\draw[flow] (2.87,1.80)--(5.53,1.80) node[midway,above] {$A^m$};
\draw[flow] (2.87,.645)--(5.53,.645) node[midway,above] {$S^m(B')^m$};
\node[local,minimum height=2.06cm,minimum width=2.46cm] at (6.78,1.23) {LOCC\\[4pt]$\cL^{(m)}$};
\draw[flow] (8.03,1.80)--(9.9,1.80) node[midway,above] {$\widehat B^m$};
\node[gate,minimum height=2.06cm,minimum width=1.68cm] at (10.77,2.42) {$\widetilde\omega^{(m)}$};
\draw[flow] (11.63,2.42)--(13.65,2.42) node[midway,above=3pt,font=\footnotesize] {Marginal $i$};
\node[gate,minimum height=1.23cm,minimum width=2.44cm] at (14.95,2.42) {$X_i\widehat B_iY_i$};
\node[muted,align=center] at (13.04,.70) {We examine each triple in the\\same joint output state.};
\end{tikzpicture}%
}}
\caption{From an adaptive protocol to a simulation of a single transmission. Panel (a) groups the uses in column $t$ across independent runs, as in \cite[Figure~4, Appendix~B.5, Lemma~7, and Eqs.~(B55)--(B57)]{PirLoss}. The ellipses include earlier and later transmissions. Each state $\lambda^{(t)}$ becomes $\omega^{(t)}$ when Alice sends $A$ to Bob. In (b), Alice and Bob jointly simulate just this column by LOCC using $m$ copies of the shared state in \eqref{eq:resource}. We compare each marginal $X_i\widehat B_iY_i$ of the same output state with $\omega^{(t)}$.}
\label{fig:parallel}
\end{figure}

Consider the highlighted column in Figure~\ref{fig:parallel}(a). Can Alice and Bob replace the $m$ transmissions by LOCC and $m$ copies of $\rho^{\theta_t}$? The answer depends on what we ask them to reproduce. In Figure~\ref{fig:parallel}(b) we ask only that the output in each row, together with both memories in that row, approach its ideal state. This is why the second panel stops at the highlighted column. Its output rows can be correlated, so we cannot assume that the next column has independent inputs.

How, then, do we treat the next transmission? Strong superadditivity \eqref{eq:strong} lets us count the distillable entanglement of all $m$ triples in this one block. Dividing by $m$ and taking the limit gives the inequality of Lemma~\ref{lem:onestep} for one transmission. We apply this inequality backward through the original protocol, including the resources for later transmissions in the memories.

To handle every possible memory, we first consider a purification $\psi^\theta_{RA}$ of the input state $\theta_A$. Imagine that Alice holds $A$ and $S$, Bob holds $B$, and neither has access to $R$. Simply giving Bob's share $B$ of $\rho^\theta_{SB}$ as the output would leave $R$ and $B$ independent. The task is to produce the correct correlations with $R$.

\Needspace{15\baselineskip}
\begin{theorem}[Simulation of individual output states]\label{thm:sim}
Let $\N\colon A\to B$ be a finite-dimensional channel and let $\theta_A$ be a state. Let $\psi^\theta_{RA}$ and $\psi^\theta_{SA}$ be its canonical purifications in \eqref{eq:canonical}, with $R\simeq S\simeq A$, and set $\rho^\theta_{SB}=(\id_S\otimes\N)(\psi^\theta_{SA})$ as in \eqref{eq:resource}. There exists a sequence of LOCC channels $(\cL^{(m)})_{m\geq1}$ acting on Alice's $A^mS^m$ and Bob's $B^m$, with output $\widehat B^m$ at Bob and $\widehat B\simeq B$, having the following property. For each operator $Z$ on $A^m$, define
\begin{equation}
 \cS_m(Z_{A^m})\coloneqq\cL^{(m)}\!\left(Z_{A^m}\otimes
       (\rho^\theta_{SB})^{\otimes m}\right).
 \label{eq:sim}
\end{equation}
For the output state on the inaccessible references and Bob's systems,
\begin{equation}
 \Omega^{(m)}_{R^m\widehat B^m}
 \coloneqq(\id_{R^m}\otimes\cS_m)((\psi^\theta_{RA})^{\otimes m}),
 \label{eq:simtest}
\end{equation}
we have, with the trace norm in \eqref{eq:norm} and $R_i\widehat B_i$ identified with $RB$,
\begin{equation}
 \lim_{m\to\infty}\max_{1\leq i\leq m}
 \frac12\norm{\Omega^{(m)}_{R_i\widehat B_i}-(\id_R\otimes\N)(\psi^\theta_{RA})}_1=0 .
 \label{eq:marg}
\end{equation}
Alice and Bob use only forward classical communication and the shared state displayed in \eqref{eq:sim}.
\end{theorem}

\begin{figure}[!t]
\centering
\IfFileExists{figures/marginals.pdf}{%
\includegraphics[width=0.99\linewidth]{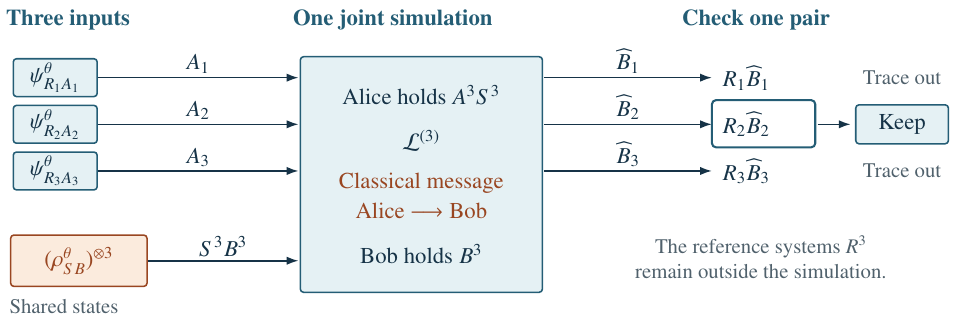}}{%
\resizebox{0.99\linewidth}{!}{%
\begin{tikzpicture}[scheme]
\path[use as bounding box](0,0) rectangle(16.4,5.40);
\node[subtitle] at (0,5.1) {Three inputs};
\node[subtitle] at (4.86,5.1) {One joint simulation};
\node[subtitle] at (11.45,5.1) {Check one pair};
\foreach \j/\y in {1/4.12,2/3.33,3/2.54}{
 \node[cell,minimum width=1.42cm,minimum height=.64cm] at (.9,\y) {$\psi^\theta_{R_{\j}A_{\j}}$};
 \draw[flow] (1.62,\y)--(5.02,\y) node[midway,above] {$A_{\j}$};
 \draw[flow] (9.18,\y)--(12.02,\y) node[midway,above] {$\widehat B_{\j}$};
 \node[anchor=west] at (12.14,\y) {$R_{\j}\widehat B_{\j}$};}
\node[gate,minimum width=4.1cm,minimum height=3.99cm] at (7.1,2.48) {Alice holds $A^3 S^3$\\[8pt] $\cL^{(3)}$\\[5pt] \textcolor{rust}{Classical message}\\[1pt] \textcolor{rust}{Alice $\longrightarrow$ Bob}\\[8pt] Bob holds $B^3$};
\node[notice,minimum width=2.31cm,minimum height=.87cm] at (1.30,1.02) {$(\rho^\theta_{SB})^{\otimes3}$};
\draw[flow] (2.47,1.02)--(5.02,1.02) node[midway,above] {$S^3B^3$};
\node[muted,anchor=west] at (.06,.25) {Shared states};
\draw[retain,rounded corners=2pt,line width=1pt](12.02,2.94) rectangle (13.77,3.74);
\draw[flow] (13.81,3.33)--(14.37,3.33);
\node[gate,minimum width=1.57cm] at (15.24,3.33) {Keep};
\foreach \y in {4.12,2.54}{\node[muted] at (15.24,\y) {Trace out};}
\node[muted,align=center] at (12.85,1.08) {The reference systems $R^3$\\remain outside the simulation.};
\end{tikzpicture}%
}}
\caption{Theorem~\ref{thm:sim} for $m=3$. Alice acts jointly on the three inputs and her shares of the three resource states. She communicates classically with Bob, who holds $B^3$. The references $R^3$ are untouched. To check the guarantee for $i=2$, we keep $R_2\widehat B_2$ and discard the other pairs. We can make the same comparison at any position. The three output pairs can be correlated.}
\label{fig:marginals}
\end{figure}

Figure~\ref{fig:marginals} illustrates the comparison in \eqref{eq:marg}. Theorem~\ref{thm:sim} makes no assertion that the full state $\Omega^{(m)}$ in \eqref{eq:simtest} is close to a tensor power. For example, starting from $m$ Bell pairs, replace one uniformly random pair by an orthogonal Bell state and forget its location. Each pair has trace distance $1/m$ from its target. The joint state has trace distance one from the product target because each replacement gives a vector orthogonal to that target. Could a different simulation always make the joint error vanish? For the qutrit channel in Appendix~\ref{app:block}, even the optimal joint error tends to $1/2$ with exactly the resources in \eqref{eq:sim}. The number of Bell pairs available to the simulator fluctuates independently of the number needed to reproduce the entire output. We prove Theorem~\ref{thm:sim} in Sections~\ref{sec:simulation} and~\ref{sec:counts}.

We now explain why \eqref{eq:marg} applies to an input such as \eqref{eq:feedback}. Let $\lambda_{XAY}$ be an arbitrary extension of $\theta_A$, with Alice holding $XA$ and Bob holding $Y$. A purification of $\lambda_{XAY}$ is also a purification of $\theta_A$. By uniqueness of purification, followed by discarding the extra purifying system, there is a channel $\cE\colon R\to XY$ satisfying
\begin{equation}
 \lambda_{XAY}=(\cE_{R\to XY}\otimes\id_A)(\psi^\theta_{RA}),
 \qquad \lambda_A=\theta_A .
 \label{eq:extension}
\end{equation}
If $\theta$ is singular, extend the isometry from the support of $\theta^\rev_R$ to all of $R$ by enlarging the system to be discarded. Here and below we order registers according to their labels. The channel $\cE$ in \eqref{eq:extension} is used only to compare states. Alice and Bob need never implement it.

Apply $\cS_m$ in \eqref{eq:sim} to the $A^m$ systems of $\lambda_{XAY}^{\otimes m}$. Write
\begin{align}
 \widetilde\omega^{(m)}_{X^m\widehat B^mY^m}
 &\coloneqq(\id_{X^mY^m}\otimes\cS_m)(\lambda_{XAY}^{\otimes m}),
 \label{eq:out-ext}\\
 \omega_{XBY}&\coloneqq(\id_{XY}\otimes\N)(\lambda_{XAY}).
 \label{eq:out-true}
\end{align}
Since $\cE^{\otimes m}$ acts only on the reference systems, it commutes with the simulation. Tracing out all triples except the one at position $i$ gives
\begin{align}
 \widetilde\omega^{(m)}_{X_i\widehat B_iY_i}
 &=(\cE\otimes\id_{\widehat B_i})(\Omega^{(m)}_{R_i\widehat B_i}),\label{eq:out-i}\\
 \frac12\norm{\widetilde\omega^{(m)}_{X_i\widehat B_iY_i}-\omega_{XBY}}_1
 &\leq\frac12\norm{\Omega^{(m)}_{R_i\widehat B_i}-(\id_R\otimes\N)(\psi^\theta_{RA})}_1.
 \label{eq:contract-ext}
\end{align}
For \eqref{eq:out-i} we used that tracing out the output of a trace-preserving channel amounts to tracing out its input. Inequality~\eqref{eq:contract-ext} follows from contractivity. The systems $X$ and $Y$ can thus include the entire classical record and the quantum memories of both parties. For a classical record such as $Z$ in \eqref{eq:feedback}, the joint trace distance is the probability-weighted average of the conditional trace distances. A uniform bound over histories is unnecessary.

\subsection{Replacing one channel use by one shared state}\label{sec:onestep}
\begin{figure}[!t]
\centering
\IfFileExists{figures/onestep.pdf}{%
\includegraphics[width=0.99\linewidth]{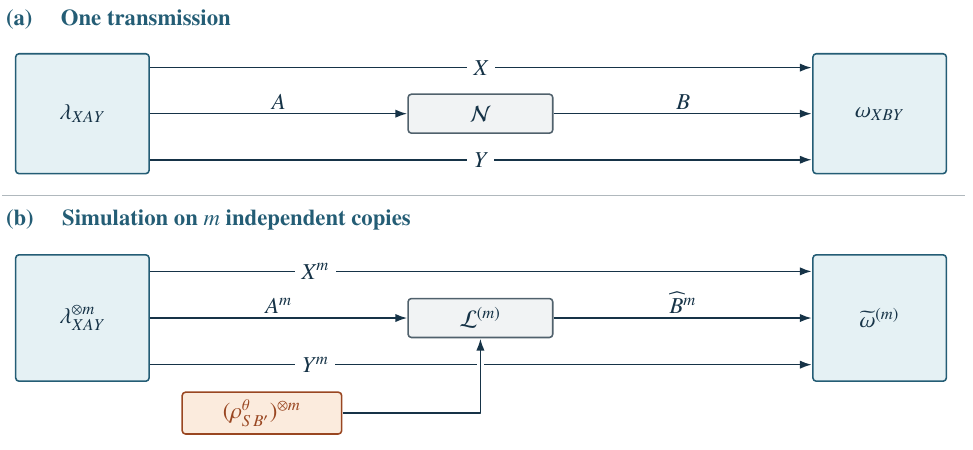}}{%
\resizebox{0.99\linewidth}{!}{%
\begin{tikzpicture}[scheme]
\path[use as bounding box](0,-.64) rectangle(16.4,6.90);
\node[subtitle] at (0,6.60) {(a) \quad One transmission};
\node[gate,minimum width=2.26cm,minimum height=2.03cm] at (1.36,5.01) {$\lambda_{XAY}$};
\node[gate,minimum width=2.26cm,minimum height=2.03cm] at (14.86,5.01) {$\omega_{XBY}$};
\foreach \y/\lbl in {5.79/X,4.23/Y}{
 \draw[flow] (2.5,\y)--(13.71,\y) node[midway,fill=white,inner sep=3pt] {$\lbl$};}
\node[local,minimum width=2.45cm] at (8.10,5.01) {$\N$};
\draw[flow] (2.5,5.01)--(6.86,5.01) node[midway,above] {$A$};
\draw[flow] (9.34,5.01)--(13.71,5.01) node[midway,above] {$B$};
\draw[slate!45] (0,3.62)--(16.3,3.62);
\node[subtitle] at (0,3.21) {(b) \quad Simulation on $m$ independent copies};
\node[gate,minimum width=2.26cm,minimum height=2.14cm] at (1.36,1.55) {$\lambda_{XAY}^{\otimes m}$};
\node[gate,minimum width=2.26cm,minimum height=2.14cm] at (14.86,1.55) {$\widetilde\omega^{(m)}$};
\foreach \y/\lbl in {2.34/X,.76/Y}{
 \draw[flow] (2.50,\y)--(13.71,\y) node[pos=.25,fill=white,inner sep=3pt] {$\lbl^m$};}
\node[local,minimum width=2.45cm] at (8.10,1.55) {$\cL^{(m)}$};
\draw[flow] (2.5,1.55)--(6.86,1.55) node[midway,above] {$A^m$};
\draw[flow] (9.34,1.55)--(13.71,1.55) node[midway,above] {$\widehat B^m$};
\node[notice,minimum width=2.7cm] at (4.40,-.06) {$(\rho^\theta_{SB'})^{\otimes m}$};
\draw[flow,preaction={draw=white,line width=3pt}](5.77,-.06)--(8.10,-.06)--(8.10,1.20);
\end{tikzpicture}%
}}
\caption{The two experiments in Lemma~\ref{lem:onestep}. In (a), Alice sends $A$ of the shared state $\lambda_{XAY}$ to Bob. In (b), Alice and Bob start with $m$ independent copies of the same state, as well as $m$ independent copies of the resource state $\rho^\theta_{SB'}$. They leave the memories $X^mY^m$ alone. Each output triple approaches the state in (a) as $m$ increases. Strong superadditivity allows us to count the distillable entanglement of all $m$ triples.}
\label{fig:onestep}
\end{figure}

How much can one transmission increase entanglement? A bound on the increase follows for squashed entanglement from \cite[Theorem~7 and proof of Theorem~9]{TGW14}. For the regularized relative entropy of entanglement, bounds depending on the input energy or population follow for certain Gaussian and qubit channels from \cite[Lemma~5, Eq.~(D8)]{PirNoise} and \cite[Eqs.~(B38)--(B40)]{Pir26c}. For distillable entanglement, we instead compare the output with a joint state comprising the input and the resource, as in Figure~\ref{fig:onestep}.

\Needspace{10\baselineskip}
\begin{lemma}[Replacing one transmission]\label{lem:onestep}
Let $\N\colon A\to B$ be a finite-dimensional channel. Alice and Bob share a state $\lambda_{XAY}$, with $XA$ at Alice and $Y$ at Bob. Set $\theta_A=\lambda_A$ as in \eqref{eq:extension} and $\omega_{XBY}=(\id_{XY}\otimes\N)(\lambda_{XAY})$ as in \eqref{eq:out-true}. Let $\rho^\theta_{SB'}$ be the state in \eqref{eq:resource} obtained by sending the $A$ share of the purification \eqref{eq:canonical} through $\N$, with $S$ at Alice and $B'$ at Bob. Then the distillable entanglement \eqref{eq:ed} satisfies
\begin{equation}
 \ED(X:BY)_\omega
 \leq\ED(XAS:YB')_{\lambda_{XAY}\otimes\rho^\theta_{SB'}} ,
 \qquad B'\simeq B .
 \label{eq:one}
\end{equation}
\end{lemma}
\begin{proof}
Consider Figure~\ref{fig:parallel}(b) with $\lambda^{(t)}=\lambda$. Alice and Bob may already share entanglement in $\lambda$. We include it on the right side of \eqref{eq:one} along with the resource state $\rho^\theta$. Fix $\delta>0$.

We now apply Theorem~\ref{thm:sim} to the channel $\N\colon A\to B$
and the input marginal $\theta_A=\lambda_A$. For each $m$, choose
the LOCC channel $\cL^{(m)}$ in \eqref{eq:sim} from the sequence
guaranteed by the theorem. Its guarantee in \eqref{eq:marg}
concerns the purification $\psi^\theta_{RA}$. Applying
\eqref{eq:contract-ext} to the extension $\lambda_{XAY}$ gives
\begin{equation*}
 \lim_{m\to\infty}\max_{1\leq i\leq m}
 \frac12\norm{\widetilde\omega^{(m)}_{X_i\widehat B_iY_i}
              -\omega_{XBY}}_1=0 .
\end{equation*}
By lower semicontinuity \eqref{eq:lsc} at the fixed state
$\omega_{XBY}$, it follows that, for all sufficiently large $m$,
\begin{equation}
 \ED(X_i:\widehat B_iY_i)_{\widetilde\omega^{(m)}}
 \geq\ED(X:BY)_\omega-\delta
 \qquad\text{for every } i\in\{1,\ldots,m\}.
 \label{eq:each}
\end{equation}
We next use the LOCC implementation supplied by
Theorem~\ref{thm:sim}. By \eqref{eq:sim} and \eqref{eq:out-ext},
Alice and Bob can obtain $\widetilde\omega^{(m)}$ from
$(\lambda_{XAY}\otimes\rho^\theta_{SB'})^{\otimes m}$
by applying $\cL^{(m)}$ to $A^m S^m(B')^m$ and leaving
$X^mY^m$ untouched. This is the LOCC operation to which
we apply \eqref{eq:mon} in \eqref{eq:cost2}. Consequently,
\begin{align}
 m\ED(\lambda\otimes\rho^\theta)
 &=\ED\!\left((\lambda\otimes\rho^\theta)^{\otimes m}\right)\label{eq:cost1}\\
 &\geq\ED(X^m:\widehat B^mY^m)_{\widetilde\omega^{(m)}}\label{eq:cost2}\\
 &\geq\sum_{i=1}^m \ED(X_i:\widehat B_iY_i)_{\widetilde\omega^{(m)}}\label{eq:cost3}\\
 &\geq m\left(\ED(X:BY)_\omega-\delta\right).
 \label{eq:cost4}
\end{align}
Equality~\eqref{eq:cost1} is weak additivity \eqref{eq:weak}. After the LOCC step in \eqref{eq:cost2}, we apply strong superadditivity \eqref{eq:strong} in \eqref{eq:cost3}. The distillation protocols of Lemma~\ref{lem:strong} act on many independent copies of the \emph{entire} simulated block at fixed $m$. Finally, \eqref{eq:each} gives \eqref{eq:cost4}. Dividing by $m$ and taking $\delta$ arbitrarily small gives \eqref{eq:one}.
\end{proof}

The argument in \eqref{eq:cost1}--\eqref{eq:cost4} is an instance of the monotonicity of distillable entanglement under a marginal LOCC conversion at unit rate \cite[Eq.~(38) and Proposition~9]{GKS24} (see also \cite[Theorem~1, Corollary~3, and Eq.~(6)]{APS26}). Here Theorem~\ref{thm:sim} and \eqref{eq:contract-ext} supply the conversion from $\lambda\otimes\rho^\theta$ to $\omega$.

Why keep the two states together in \eqref{eq:one}? For an exact teleportation simulation with resource $\sigma$, LOCC monotonicity gives $\ED(\omega)\leq\ED(\lambda\otimes\sigma)$, as in the first step of \cite[Proposition~8, Eq.~(2.35)]{KW18}. The next step there, Eq.~(2.36), uses subadditivity. Splitting the right side of \eqref{eq:one} this way would give $\ED(\omega)-\ED(\lambda)\leq\ED(\rho^\theta)\leq\Qt(\N)$ by \eqref{eq:obvious}. However, Das, B\"auml, and Horodecki exhibited a channel with $\Qt(\N)=0$ and a shared input state $\lambda$ for which $\ED(\omega)>\ED(\lambda)$ \cite[Proposition~S15(b)]{DBH26}. For their example, \eqref{eq:one} implies that $\ED(\lambda\otimes\rho^\theta)>\ED(\lambda)$ even though $\ED(\rho^\theta)=0$.

\subsection{Accounting for feedback}\label{sec:telescoping}
Return to Figure~\ref{fig:parallel}. We apply Lemma~\ref{lem:onestep} to the last transmission of the original protocol. We then use the same lemma at the preceding transmission, keeping the last resource state as part of the memories. Each application concerns independent copies of the state occurring in the original protocol.

\begin{figure}[!t]
\centering
\IfFileExists{figures/reverse.pdf}{%
\includegraphics[width=0.99\linewidth]{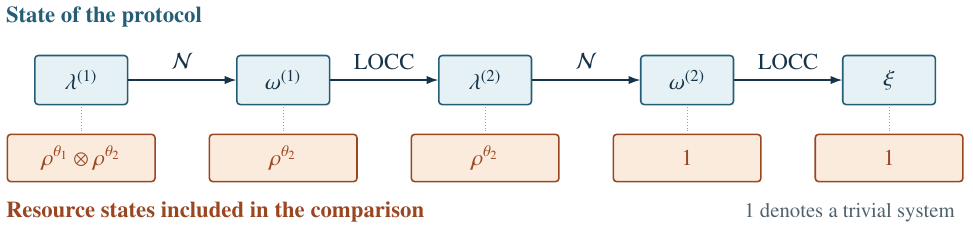}}{%
\resizebox{0.99\linewidth}{!}{%
\begin{tikzpicture}[scheme]
\path[use as bounding box](0,0) rectangle(16.4,3.94);
\node[subtitle] at (0,3.68) {State of the protocol};
\foreach \x/\a/\b in {1.34/{\lambda^{(1)}}/{\rho^{\theta_1}\otimes\rho^{\theta_2}},4.76/{\omega^{(1)}}/{\rho^{\theta_2}},8.18/{\lambda^{(2)}}/{\rho^{\theta_2}},11.60/{\omega^{(2)}}/{1},15.02/{\xi}/{1}} {
 \node[gate,minimum width=1.57cm,minimum height=.83cm] at (\x,2.62) {$\a$};
 \draw[slate!60,densely dotted] (\x,2.16)--(\x,1.76);
 \node[notice,minimum width=2.50cm,minimum height=.80cm] at (\x,1.30) {$\b$};}
\foreach \x/\name in {1.34/{\N},4.76/{\mathrm{LOCC}},8.18/{\N},11.6/{\mathrm{LOCC}}}{
 \draw[flow] (\x+.79,2.62)--(\x+2.63,2.62) node[midway,above=3pt] {$\name$};}
\node[subtitle,text=rust] at (0,.38) {Resource states included in the comparison};
\node[muted,anchor=east] at (16.2,.38) {$1$ denotes a trivial system};
\end{tikzpicture}%
}}
\caption{Two transmissions with feedback. The top row gives the states of the original protocol in chronological order. The bottom row lists the resource states that we include in the comparison at each stage. The distillable entanglement of the tensor product in each column cannot increase from left to right. The two channel steps follow from Lemma~\ref{lem:onestep}, as in \eqref{eq:twod} and~\eqref{eq:twob}. To bound the final distillable entanglement, we read the inequalities starting at the right.}
\label{fig:reverse}
\end{figure}

For example, consider two uses with input marginals $\theta_1$ and $\theta_2$. As in Figure~\ref{fig:parallel}(a), write $\lambda^{(t)}$ and $\omega^{(t)}$ for the states just before and just after transmission $t$. LOCC takes $\omega^{(1)}$ to $\lambda^{(2)}$ and $\omega^{(2)}$ to the final state $\xi$. We have
\begin{align}
 \ED(\xi)&\leq\ED(\omega^{(2)})\label{eq:twoa}\\
 &\leq\ED(\lambda^{(2)}\otimes\rho^{\theta_2})\label{eq:twob}\\
 &\leq\ED(\omega^{(1)}\otimes\rho^{\theta_2})\label{eq:twoc}\\
 &\leq\ED(\lambda^{(1)}\otimes\rho^{\theta_1}\otimes\rho^{\theta_2})\label{eq:twod}\\
 &=\ED(\rho^{\theta_1}\otimes\rho^{\theta_2}).
 \label{eq:twoe}
\end{align}
The first inequality, \eqref{eq:twoa}, follows from LOCC monotonicity. We apply Lemma~\ref{lem:onestep} twice, first in \eqref{eq:twob} to transmission~2 with input state $\lambda^{(2)}$, and then in \eqref{eq:twod} to transmission~1 with input state $\lambda^{(1)}\otimes\rho^{\theta_2}$. In the second application, the shares of $\rho^{\theta_2}$ are part of the memories $X$ and $Y$. The intervening inequality \eqref{eq:twoc} follows because Alice and Bob can perform the feedback operations while leaving $\rho^{\theta_2}$ alone. Finally, they can prepare $\lambda^{(1)}$ by LOCC and discard it, giving \eqref{eq:twoe}. Figure~\ref{fig:reverse} depicts the order of these operations.

For the general case, let $\theta_t$ again denote the $A$ marginal of $\lambda^{(t)}$, and let
\begin{equation}
 \sigma_{>t}\coloneqq\bigotimes_{j=t+1}^n\rho^{\theta_j},
 \qquad 0\leq t\leq n .
 \label{eq:reserve}
\end{equation}
Thus $\sigma_{>n}$ is trivial. When we include $\sigma_{>t}$ among the memories, the input marginal $\theta_t$ for transmission $t$ is unchanged. Lemma~\ref{lem:onestep} implies
\begin{align}
 \ED(\omega^{(t)}\otimes\sigma_{>t})
 &\leq\ED(\lambda^{(t)}\otimes\rho^{\theta_t}\otimes\sigma_{>t})\label{eq:treplace}\\
 &=\ED(\lambda^{(t)}\otimes\sigma_{>t-1}).
 \label{eq:tshift}
\end{align}
For $t\geq2$, the LOCC channel between transmissions $t-1$ and $t$ gives
\begin{equation}
 \ED(\lambda^{(t)}\otimes\sigma_{>t-1})
 \leq\ED(\omega^{(t-1)}\otimes\sigma_{>t-1}).
 \label{eq:tlocc}
\end{equation}
Starting with $\ED(\xi)\leq\ED(\omega^{(n)})$ and applying \eqref{eq:treplace}--\eqref{eq:tlocc} for decreasing $t$ proves \eqref{eq:product-bound}. This is a sequence of inequalities for a fixed protocol. In particular, we never feed a correlated block of simulated outputs into another simulation that requires independent inputs.

\subsection{A single purification of the average input}\label{sec:average}
To prove \eqref{eq:mean-bound}, we need an upper bound on $\ED(\bigotimes_t\rho^{\theta_t})$. Controlling $\sum_t\ED(\rho^{\theta_t})$ would be insufficient because \eqref{eq:strong} bounds the former quantity from below by the latter. Instead, we obtain copies of the entire product by purifying the average input and keeping a classical record.

For $\av$ as in \eqref{eq:mean-bound}, consider the unit state vector
\begin{equation}
 \ket{\varphi}_{JSA}\coloneqq
 \frac{1}{\sqrt n}\sum_{t=1}^n\ket t_J\ket{\psi^{\theta_t}}_{SA}.
 \label{eq:superposition}
\end{equation}
The form of \eqref{eq:superposition} is reminiscent of a history state in quantum computational complexity theory \cite[Section~14.4.1]{KSV02} (see also \cite[Eq.~(1)]{AvDKLLR07}). In a history state, the clock value $t$ labels the state of a computation after $t$ steps. Here $J$ plays the role of the clock, and $\ket t_J$ labels a purification of the input marginal for transmission $t$. The purifications need not be successive states of a computation. Measuring $J$ samples a transmission time uniformly.

Tracing out $J$ eliminates the cross terms, and tracing out $S$ then gives $\av_A$. Thus \eqref{eq:superposition} and $\ket{\psi^{\av}}$ in \eqref{eq:canonical} purify the same state. Alice can perform the corresponding isometry on her purifying system either before or after $\N$ acts on $A$. Measuring $J$ in the displayed basis, she obtains the flagged state
\begin{equation}
 \nu_{JSB}\coloneqq\frac1n\sum_{t=1}^n\proj t_J\otimes\rho^{\theta_t}_{SB},
 \qquad f_\N(\av)\geq\ED(JS:B)_\nu .
 \label{eq:flag}
\end{equation}
The inequality follows from \eqref{eq:mon}.

\begin{figure}[!t]
\centering
\IfFileExists{figures/sorting.pdf}{%
\includegraphics[width=0.99\linewidth]{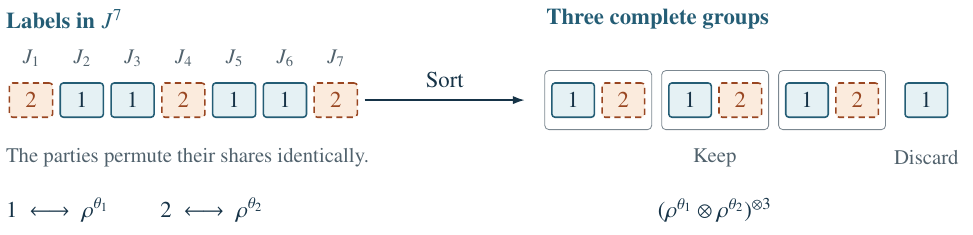}}{%
\resizebox{0.99\linewidth}{!}{%
\begin{tikzpicture}[scheme]
\path[use as bounding box](0,0) rectangle (16.4,3.90);
\node[subtitle] at (0,3.61) {Labels in $J^7$};
\node[subtitle] at (9.15,3.61) {Three complete groups};
\foreach \i/\t in {0/2,1/1,2/1,3/2,4/1,5/1,6/2}{
 \ifnum\t=1 \node[cell,minimum width=.73cm] at (.49+\i*.86,2.24) {$\t$};
 \else \node[extra,minimum width=.73cm] at (.49+\i*.86,2.24) {$\t$};\fi
 \node[muted] at (.49+\i*.86,2.95) {$J_{\the\numexpr\i+1\relax}$};}
\draw[flow](6.14,2.24)--(8.85,2.24) node[midway,above=4pt]{Sort};
\foreach \i in {0,1,2}{
 \draw[slate!75,rounded corners=2pt] (9.19+1.98*\i,1.74) rectangle (11.00+1.98*\i,2.74);
 \node[cell,minimum width=.72cm] at (9.67+1.98*\i,2.24) {$1$};
 \node[extra,minimum width=.72cm] at (10.52+1.98*\i,2.24) {$2$};}
\node[muted] at (12.07,1.26) {Keep};
\node[cell,minimum width=.72cm] at (15.65,2.24) {$1$};
\node[muted] at (15.65,1.26) {Discard};
\node[muted,anchor=west] at (0,1.26) {The parties permute their shares identically.};
\node[anchor=west] at (0,.38) {$1\ \longleftrightarrow\ \rho^{\theta_1}$ \qquad $2\ \longleftrightarrow\ \rho^{\theta_2}$};
\node at (12.07,.38) {$(\rho^{\theta_1}\otimes\rho^{\theta_2})^{\otimes3}$};
\end{tikzpicture}%
}}
\caption{Sorting the copies in \eqref{eq:flag} for two input states. Each label $t_a$ identifies the state $\rho^{\theta_{t_a}}$ on $S_aB_a$. After Alice communicates the values in $J^L$, the parties apply the same permutation to their respective shares. In this example, they obtain three copies of $\rho^{\theta_1}\otimes\rho^{\theta_2}$ and discard one extra copy of $\rho^{\theta_1}$. Here we show every complete group. In the proof, the parties fix the number of groups to keep in advance.}
\label{fig:sorting}
\end{figure}

We next sort the states according to the classical label, as in the two-label setting of \cite{SST01}. For $L$ independent copies of $\nu_{JSB}$ in \eqref{eq:flag}, Alice reads her classical registers $J^L=J_1\cdots J_L$ and sends their values $(t_1,\ldots,t_L)\in\{1,\ldots,n\}^L$ to Bob. Conditioned on this list, they share $\bigotimes_{a=1}^L\rho^{\theta_{t_a}}_{S_aB_a}$. Thus both parties know the positions of every copy of $\rho^{\theta_t}$, for each $t$. Figure~\ref{fig:sorting} gives an example.

Set $b_L\coloneqq\lfloor L/n-L^{2/3}\rfloor$, which is positive for sufficiently large $L$ at fixed $n$. For each $t$, the number $N_t$ of occurrences of $t$ is binomial with mean $L/n$ and variance at most $L/n$. By a union bound and Chebyshev's inequality,
\begin{align}
 \Prob\{\text{some }N_t<b_L\}
 &\leq\sum_{t=1}^n\Prob\{|N_t-L/n|\geq L^{2/3}\}\label{eq:sort1}\\
 &\leq\sum_{t=1}^n\frac{L/n}{L^{4/3}}=L^{-1/3}.
 \label{eq:sort2}
\end{align}
On obtaining at least $b_L$ copies of each state, they keep the first $b_L$ of each and reorder locally. Conditional on every successful label sequence, the result is exactly $\sigma_{>0}^{\otimes b_L}$, with $\sigma_{>0}$ as in \eqref{eq:reserve}. On failure they output a fixed state. The additional trace distance is at most the probability in \eqref{eq:sort2}.

They can now distill jointly from these $b_L$ copies at every achievable rate for $\sigma_{>0}$. Since $b_L/L\to 1/n$, taking the supremum of these rates gives
\begin{equation}
 \ED(\nu)\geq\frac1n\ED(\sigma_{>0}).
 \label{eq:sort3}
\end{equation}
Combining \eqref{eq:sort3} with \eqref{eq:flag} proves \eqref{eq:mean-bound}.

More generally, suppose that Alice prepares a pure state $\psi^j_{SA}$ with probability $p_j$ and retains a classical record of $j$. The vector $\sum_j\sqrt{p_j}\ket j_J\ket{\psi^j}_{SA}$ purifies $\sum_j p_j\psi^j_A$. By the same local isometry and measurement as in \eqref{eq:superposition}--\eqref{eq:flag},
\begin{equation}
 \ED(JS:B)_{\sum_j p_j\proj j_J\otimes(\id_S\otimes\N)(\psi^j)}
 \leq f_\N\!\left(\sum_j p_j\psi^j_A\right).
 \label{eq:anyensemble}
\end{equation}
Since a single pure state is an ensemble of size one, optimizing over all finite flagged ensembles gives exactly the optimization in \eqref{eq:main}.

\subsection{From a fixed protocol to the capacity}\label{sec:limit}
Before passing from \eqref{eq:mean-bound} to the capacity, let us review the order of limits. In Lemma~\ref{lem:strong}, the distillation blocklength $b$ tends to infinity for each fixed number $m$ of marginals. Lemma~\ref{lem:onestep} then takes $m$ large at fixed input and fixed memories. The sorting argument takes $L$ large at fixed $n$. We now let $n\to\infty$.

\begin{proof}[Completion of the proof of Theorem~\ref{thm:main}]
Recall that $\ell_n$ is the number of ebits that the code aims to generate with $n$ uses of $\N$. Let $\eps_n\coloneqq\frac12\norm{\xi^{(n)}_{U_nV_n}-\Phi_{2^{\ell_n}}}_1$ be the error in \eqref{eq:q}, and set
\begin{equation}
 h_2(x)\coloneqq-x\log_2 x-(1-x)\log_2(1-x),\qquad
 g(x)\coloneqq(1+x)h_2\!\left(\frac{x}{1+x}\right),
 \quad x\in[0,1],
 \label{eq:binary}
\end{equation}
with $0\log_2 0\coloneqq0$. By the hashing inequality and continuity of conditional entropy, in the form of \eqref{eq:nearbell} in Appendix~\ref{app:hash},
\begin{align}
 (1-2\eps_n)\ell_n-g(\eps_n)
 &\leq\ED(\xi^{(n)})\label{eq:code1}\\
 &\leq n f_\N(\av^{(n)})\leq n\sup_{\theta\in\cS(A)} f_\N(\theta),
 \label{eq:code2}
\end{align}
where $\av^{(n)}$ is the average input state of the $n$-use code. The error $\eps_n$ refers to one execution of this code, whereas $\ED(\xi^{(n)})$ quantifies distillation after many independent executions. For large $n$, we have $1-2\eps_n>0$. Divide by $n(1-2\eps_n)$ and let $n\to\infty$. Every achievable rate is at most $\sup_{\theta}f_\N(\theta)$. The reverse inequality is \eqref{eq:obvious}, applied to the canonical purifications in \eqref{eq:canonical}.

Finally, the map $\theta\mapsto\sqrt\theta$ is continuous in finite dimensions, including at singular states. It follows from \eqref{eq:canonical}--\eqref{eq:resource} and the continuity of $\ED$ \cite{SS26} that $f_\N$ is continuous on the compact set $\cS(A)$. Let $\theta_*$ maximize $f_\N$ and set $R_*\coloneqq f_\N(\theta_*)$. For each positive integer $k$, choose a distillation rate for $\rho^{\theta_*}$ within $1/(2k)$ of $R_*$, as allowed by \eqref{eq:ed}. The corresponding protocols have error at most $1/k$ and rate at least $R_*-1/k$ for all $n\geq n_k$, for some strictly increasing thresholds $n_k$. Using protocol sequence $k$ for $n_k\leq n<n_{k+1}$ achieves $R_*$.
\end{proof}

\subsection{Uniform continuity}\label{sec:cont}
Leung and Smith used an interior-point argument to prove continuity at channels with positive two-way assisted quantum capacity and full-rank Choi states \cite[Section~VI]{LS09}. Das, B\"auml, and Horodecki proved continuity at every zero-capacity channel and gave a local Lipschitz bound at channels with full-rank Choi states \cite[Theorem~6 and Proposition~S14(b)]{DBH26}. They also obtained \eqref{eq:cont} for teleportation-covariant channels \cite[Proposition~S15(a)]{DBH26}. Theorem~\ref{thm:main} gives this bound in general, including at positive-capacity channels with rank-deficient Choi states \cite[Open Problem~S7]{DBH26}.

\begin{corollary}[Uniform continuity]\label{cor:continuity}
Let $\N,\M\colon A\to B$ be finite-dimensional memoryless channels. Write $\Qt$ for the two-way assisted quantum capacity in \eqref{eq:q}, $h_2$ for the binary entropy in \eqref{eq:binary}, and $\norm{\cdot}_1$ for the trace norm in \eqref{eq:norm}. Set $d\coloneqq\min\{|A|,|B|\}$. Suppose that the normalized diamond distance satisfies
\begin{equation}
 \eps\coloneqq\frac12\norm{\N-\M}_\diamond
 =\max_{\psi_{SA}\ {\rm pure}}
   \frac12\norm{(\id_S\otimes\N)(\psi)-(\id_S\otimes\M)(\psi)}_1
 <\frac1{16},\qquad S\simeq A .
 \label{eq:diamond}
\end{equation}
Then
\begin{equation}
 \left|\Qt(\N)-\Qt(\M)\right|
 \leq 4\sqrt{\eps}\log_2 d+4h_2(\sqrt{\eps}).
 \label{eq:cont}
\end{equation}
\end{corollary}
\begin{proof}
The characterization of the normalized diamond distance in \eqref{eq:diamond} follows from \cite[Proposition~6.18]{KLW26}. For every $\theta\in\cS(A)$, the two states obtained by using $\psi^\theta_{SA}$ in \eqref{eq:diamond} have trace distance at most $\eps$. Their smaller local dimension is $d$. Theorem~1.2 of \cite{SS26} thus gives
\begin{equation}
 |f_\N(\theta)-f_\M(\theta)|\leq4\sqrt{\eps}\log_2 d+4h_2(\sqrt{\eps}).
 \label{eq:point}
\end{equation}
Let $\theta_\N$ attain the maximum for $\N$ in \eqref{eq:main}. Then
\begin{align}
 \Qt(\N)-\Qt(\M)
 &=f_\N(\theta_\N)-\max_\theta f_\M(\theta)\label{eq:c1}\\
 &\leq f_\N(\theta_\N)-f_\M(\theta_\N)\label{eq:c2}\\
 &\leq 4\sqrt{\eps}\log_2 d+4h_2(\sqrt{\eps}).
 \label{eq:c3}
\end{align}
Interchanging $\N$ and $\M$ gives the other direction.
\end{proof}

\section{Simulating a transmission by selecting output ports}\label{sec:simulation}
Let us first consider Theorem~\ref{thm:sim} for the identity channel. If $\theta_A$ is maximally mixed, Alice and Bob could simply use ordinary teleportation. Why seek another protocol? To obtain the simulation for a general channel $\N$, we would then have to move Bob's teleportation correction through $\N$. A correction on the input need not correspond to any correction on the output.

Bob can, however, select and reorder systems before or after identical copies of $\N$, as we show in \eqref{eq:commute}. Can Alice transfer the correlations with the references to Bob by telling him only which systems to keep and in which order? Figure~\ref{fig:circuit} shows the resulting protocol. We design Alice's measurement by specifying the desired state for each outcome. To analyze the measurement, we follow a single shared pair, chosen uniformly at random.

\subsection{A target experiment with a permutation record}\label{sec:target}
Fix positive integers $m$ and $s$. Bob has $K\coloneqq m+s$ systems $P_1,\ldots,P_K$, called ports, each isomorphic to $A$. Which $m$ should he keep? We describe the ideal correlations between the ports, the references, and the message specifying Bob's choice.

\begin{figure}[!t]
\centering
\IfFileExists{figures/ports.pdf}{%
\includegraphics[width=0.99\linewidth]{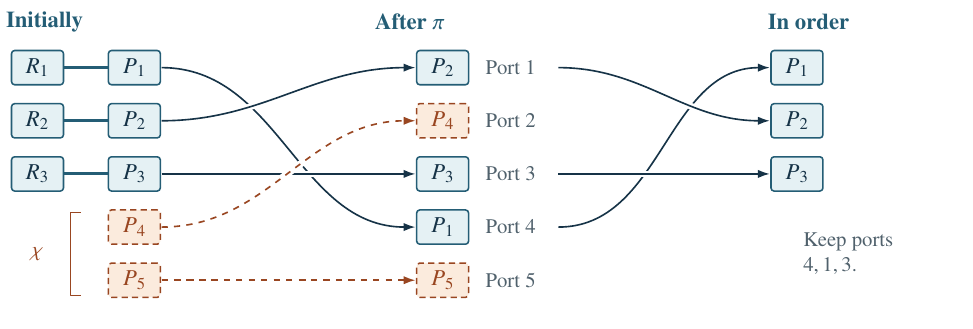}}{%
\resizebox{0.99\linewidth}{!}{%
\begin{tikzpicture}[scheme]
\path[use as bounding box] (0,0) rectangle (16.4,5.5);
\node[subtitle] at (0,5.16) {Initially};
\node[subtitle] at (6.25,5.16) {After $\pi$};
\node[subtitle] at (12.9,5.16) {In order};
\foreach \id/\y/\dest in {1/4.39/1.69,2/3.49/4.39,3/2.59/2.59}{
 \node[cell] at (.60,\y) {$R_\id$}; \draw[retain,line width=1.4pt] (1.04,\y)--(1.79,\y);
 \node[cell] at (2.24,\y) {$P_\id$};
 \draw[flow,preaction={draw=white,line width=3.1pt}] (2.70,\y) to[out=0,in=180] (7.0,\dest);
 \node[cell] at (7.46,\dest) {$P_\id$};}
\foreach \id/\y/\dest in {4/1.69/3.49,5/.79/.79}{
 \node[extra] at (2.24,\y) {$P_\id$};
 \draw[flow,rust,dashed,preaction={draw=white,line width=3.4pt,solid}] (2.70,\y) to[out=0,in=180] (7.0,\dest);
 \node[extra] at (7.46,\dest) {$P_\id$};}
\node[subnote] at (.60,1.24) {$\chi$};
\draw[rust] (1.33,1.93)--(1.15,1.93)--(1.15,.53)--(1.33,.53);
\foreach \i/\y in {1/4.39,2/3.49,3/2.59,4/1.69,5/.79}{\node[muted,anchor=west] at (8.12,\y){Port $\i$};}
\foreach \id/\source/\y in {1/1.69/4.39,2/4.39/3.49,3/2.59/2.59}{
 \draw[flow,preaction={draw=white,line width=3.2pt}] (9.42,\source) to[out=0,in=180] (13,\y);
 \node[cell] at (13.46,\y) {$P_\id$};}
\node[muted,align=left] at (14.33,1.24) {Keep ports\\$4,1,3$.};
\end{tikzpicture}%
}}
\caption{The target experiment in \eqref{eq:target} for $m=3$ and $s=2$. The positions after the permutation are the port numbers. Bob recovers the partners of $R_1,R_2,R_3$ by selecting ports $4,1,3$ in that order. Without the record $C$, the state is averaged over all permutations, as in \eqref{eq:xi}.}
\label{fig:ports}
\end{figure}

The $s$ extra ports start in a state $\chi_{P^s}$ specified in Section~\ref{sec:counts}. In this experiment $\chi$ is at Bob. In the protocol Alice will instead prepare $\chi^\rev$ locally. For a permutation $\pi$ of $\{1,\ldots,K\}$, let $U_\pi$ move the system at position $i$ to position $\pi(i)$. Define the permutation channel
\begin{equation}
 \cP_K(Z)\coloneqq\frac{1}{K!}\sum_\pi U_\pi ZU_\pi^\dagger .
 \label{eq:twirl}
\end{equation}
Pair $R_j$ with $P_j$ in the state $\psi^\theta_{R_jP_j}$ from \eqref{eq:canonical} for $1\leq j\leq m$. Choose $\pi$ uniformly, permute only the ports, and keep $\pi$ in a classical register $C$. In formulas $P_i$ always denotes the system at position $i$. The labels inside the boxes in Figures~\ref{fig:ports} and~\ref{fig:resource} track the original systems. The resulting state is
\begin{align}
 \gamma^{(\pi)}_{R^mP^K}
 &\coloneqq(I_{R^m}\otimes U_\pi)
 \left((\psi^\theta_{RP})^{\otimes m}\otimes\chi_{P^s}\right)
 (I_{R^m}\otimes U_\pi^\dagger),\label{eq:target-pi}\\
 \gamma_{CR^mP^K}
 &\coloneqq\frac{1}{K!}\sum_\pi\proj{\pi}_C\otimes\gamma^{(\pi)}_{R^mP^K}.
 \label{eq:target}
\end{align}
If Alice gives Bob $C$, he can retain $P_{\pi(1)},\ldots,P_{\pi(m)}$ in this order. The resulting state of the references and retained systems is exactly $(\psi^\theta_{RP})^{\otimes m}$. This observation is the reason for introducing the experiment in \eqref{eq:target}. See Figure~\ref{fig:ports}.

What do the reference systems and the ports look like to someone who does not know $\pi$? Tracing out the record in \eqref{eq:target} gives the state $\Xi$ with port marginal $\sigma$, where
\begin{align}
 \Xi_{R^mP^K}
 &\coloneqq(\id_{R^m}\otimes\cP_K)
       \left((\psi^\theta_{RP})^{\otimes m}\otimes\chi_{P^s}\right),\label{eq:xi}\\
 \sigma_{P^K}
 &\coloneqq\cP_K\!\left(\theta_P^{\otimes m}\otimes\chi_{P^s}\right).
 \label{eq:sigma}
\end{align}
The following lemma states that we can choose the extra systems so that the reference systems are nearly independent of \emph{all} the ports when the record is unavailable.

\Needspace{12\baselineskip}
\begin{lemma}[Decoupling by a random permutation]\label{lem:ports}
Fix a dimension $d\coloneqq|A|$, with $R\simeq P\simeq A$. For each integer $s\geq1$ there is a state $\chi_{P^s}$ depending only on $d$ and $s$ with the following property. For every state $\theta_A$ and every integer $m\geq1$, set $K\coloneqq m+s$. Prepare $m$ copies of the canonical purification $\psi^\theta_{RP}$ in \eqref{eq:canonical}, append $\chi_{P^s}$, and uniformly permute the $K$ ports by \eqref{eq:twirl}. For the resulting state $\Xi$ in \eqref{eq:xi} and port marginal $\sigma$ in \eqref{eq:sigma},
\begin{equation}
 \eta_{m,s}\coloneqq
 \frac12\norm{\Xi_{R^mP^K}-(\theta_R^\rev)^{\otimes m}\otimes\sigma_{P^K}}_1
 \leq c_d\frac{\sqrt m}{s+1},\qquad c_d\coloneqq 4d(d^2-1)^2 .
 \label{eq:decouple}
\end{equation}
Here $\norm{\cdot}_1$ is the trace norm in \eqref{eq:norm}, and $\rev$ denotes transposition in the purification basis.
\end{lemma}

Why ask for independence in \eqref{eq:decouple}? In the protocol, the references and Bob's ports start out independent. Alice's local measurement cannot change their joint state if we ignore her outcome. Thus we seek approximate independence in the target experiment when we discard~$C$.

We prove Lemma~\ref{lem:ports} in Section~\ref{sec:counts}. Taking $s=\lceil m^{3/4}\rceil$ makes both the bound in \eqref{eq:decouple} and the fraction $s/K$ of extra ports vanish as $m\to\infty$.

\subsection{Designing Alice's measurement}\label{sec:uhl}
In \eqref{eq:target}, Bob already holds the partners of the references. In the protocol Alice holds them. How should she measure? We first prescribe a state on which the measurement will work perfectly. This comparison state $\Psi$ is the canonical purification of $\Xi$ in \eqref{eq:xi}, with Alice holding the joint purifying system $A^mS^K\simeq R^mP^K$. In the convention of \eqref{eq:canonical},
\begin{equation}
 \Psi_{A^mS^KR^mP^K}\coloneqq\psi^\Xi_{A^mS^KR^mP^K}.
 \label{eq:comparison}
\end{equation}
The parties never need to prepare $\Psi$. Since $\gamma$ in \eqref{eq:target} extends $\Xi$ by the record $C$, the argument in \eqref{eq:extension} guarantees a measurement on $A^mS^K$ that produces this extension from $\Psi$. Let us work out the measurement explicitly~\cite{HJW93}.

For an effect $T$ on $A^mS^K$, expand \eqref{eq:canonical} in the chosen product basis. The unnormalized state on $R^mP^K$ for this outcome is
\begin{equation}
 \Tr_{A^mS^K}[(T\otimes I)\Psi]
 =\sum_{a,b}\bra bT\ket a\sqrt{\Xi}\ket a\bra b\sqrt{\Xi}
 =\sqrt{\Xi}\,T^\rev\sqrt{\Xi}.
 \label{eq:record-channel}
\end{equation}
We want this state to be $\gamma^{(\pi)}/K!$ for outcome $\pi$. Let $\Pi_\Xi$ project onto the support of $\Xi$, and take the inverse on this support and zero on its orthogonal complement. Solving \eqref{eq:record-channel} on the support and assigning the remaining subspace uniformly gives
\begin{equation}
 T_\pi\coloneqq\frac1{K!}
 \left(\Xi^{-1/2}\gamma^{(\pi)}\Xi^{-1/2}+I-\Pi_\Xi\right)^\rev .
 \label{eq:povm}
\end{equation}
Transposition preserves positivity, so $T_\pi\geq0$. Since $\Xi=\sum_\pi\gamma^{(\pi)}/K!$, we have $0\leq\gamma^{(\pi)}\leq K!\,\Xi$ and hence $\supp\gamma^{(\pi)}\subseteq\supp\Xi$. Thus
\begin{align}
 \sum_\pi T_\pi
 &=(\Xi^{-1/2}\Xi\Xi^{-1/2}+I-\Pi_\Xi)^\rev=I,\label{eq:effects-sum}\\
 \sqrt{\Xi}\,T_\pi^\rev\sqrt{\Xi}
 &=\frac1{K!}\Pi_\Xi\gamma^{(\pi)}\Pi_\Xi
 =\frac1{K!}\gamma^{(\pi)} .
 \label{eq:steer}
\end{align}
By \eqref{eq:effects-sum}, Alice can use the measurement operators $\sqrt{T_\pi}$. On $\Psi$, outcome $\pi$ has probability $1/K!$ by \eqref{eq:steer}. Bob then recovers the partner of $R_j$ by keeping $P_{\pi(j)}$, as in \eqref{eq:target-pi}.

\subsection{The protocol with independent shared pairs}\label{sec:replacement}
If Alice and Bob could choose their resource, sharing the canonical purification of $\sigma$ in \eqref{eq:sigma} would suffice to recover the entire block with small error (Appendix~\ref{app:canonical}). For the identity channel, Theorem~\ref{thm:sim} allows only $m$ copies of $\psi^\theta_{SP}$. How can Alice supply the $K=m+s$ systems needed for \eqref{eq:povm}?

\begin{figure}[!t]
\centering
\IfFileExists{figures/resource.pdf}{%
\includegraphics[width=0.99\linewidth]{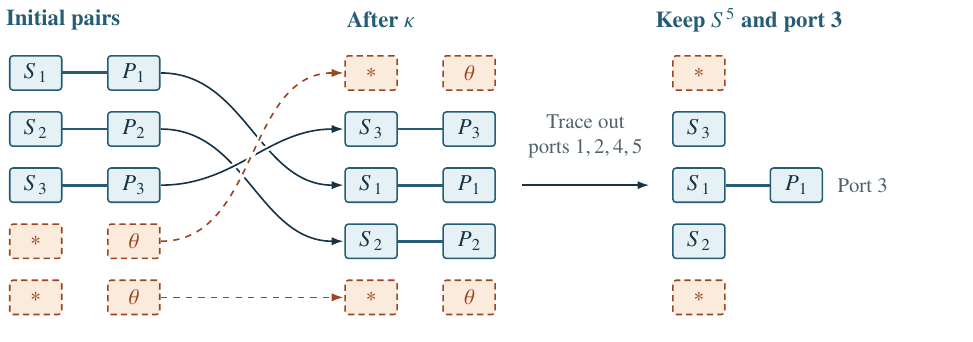}}{%
\resizebox{0.99\linewidth}{!}{%
\begin{tikzpicture}[scheme]
\path[use as bounding box](0,0) rectangle(16.4,5.72);
\node[subtitle] at (0,5.42) {Initial pairs};
\node[subtitle] at (5.77,5.42) {After $\kappa$};
\node[subtitle] at (11.00,5.42) {Keep $S^5$ and port 3};
\foreach \i/\j/\y/\z in {1/3/4.52/2.62,2/4/3.57/1.67,3/2/2.62/3.57}{
 \foreach \x/\w in {0/\y,5.68/\z}{
 \draw[retain,line width=1.4pt] (\x+.57,\w)--(\x+2.23,\w);
 \node[cell] at (\x+.57,\w) {$S_\i$};
 \node[cell] at (\x+2.23,\w) {$P_\i$};}
 \draw[flow,preaction={draw=white,line width=3pt}] (2.69,\y) to[out=0,in=180] (5.78,\z);}
\foreach \y/\z in {1.67/4.52,.72/.72}{
 \foreach \x/\w in {0/\y,5.68/\z}{
 \node[extra] at (\x+.57,\w) {$*$};
 \node[extra] at (\x+2.23,\w) {$\theta$};}
 \draw[flow,rust,dashed,preaction={draw=white,line width=3pt,solid}] (2.69,\y) to[out=0,in=180] (5.78,\z);}
\draw[flow,line width=.92pt] (8.80,2.62)--(10.96,2.62);
\node[muted,align=center] at (9.88,3.45) {Trace out\\ports $1,2,4,5$};
\foreach \i/\y in {3/3.57,1/2.62,2/1.67}{\node[cell] at (11.8,\y) {$S_\i$};}
\foreach \y in {4.52,.72}{\node[extra] at (11.8,\y) {$*$};}
\draw[retain,line width=1.4pt] (12.25,2.62)--(13.00,2.62);
\node[cell] at (13.45,2.62) {$P_1$};
\node[muted,anchor=west] at (14.08,2.62) {Port 3};
\end{tikzpicture}%
}}
\caption{One realization of the preparation in \eqref{eq:real-resource} for $m=3$ and $s=2$. Each arrow on the left moves a whole row. The permutation $\kappa$ sends positions $1,2,3,4,5$ to $3,4,2,1,5$, respectively. The stars denote the two systems of $\chi^\rev$. To follow the first shared pair we retain all of $S^5$ and port $3$. The partial trace is for the analysis only.}
\label{fig:resource}
\end{figure}

Alice prepares the known state $\chi^\rev$ locally, and Bob prepares $\theta^{\otimes s}$. No transposition of an unknown state is required. Alice chooses a uniform permutation $\kappa$ of the $K$ positions and sends it to Bob. They permute both lists by $\kappa$, moving each pair together, and discard the record. With $V_\kappa\coloneqq U_\kappa^{S^K}\otimes U_\kappa^{P^K}$, their shared state is
\begin{equation}
 \widetilde\Gamma_{S^KP^K}
 \coloneqq\frac1{K!}\sum_\kappa V_\kappa
 \left((\psi^\theta_{SP})^{\otimes m}\otimes\chi^\rev_{S^s}\otimes\theta_P^{\otimes s}\right)
 V_\kappa^\dagger .
 \label{eq:real-resource}
\end{equation}
Tracing out $P^K$ gives $\cP_K((\theta^\rev)^{\otimes m}\otimes\chi^\rev)=\sigma^\rev$ by \eqref{eq:sigma}, since the permutation matrices are real. Thus Alice's $S^K$ marginal agrees with that of $\Psi$ in \eqref{eq:comparison}. Bob's marginal is $\theta^{\otimes K}$, which can be far from $\sigma$. We will therefore keep all of Alice's systems but only one of Bob's ports in the comparison (Figure~\ref{fig:resource}).

Alice now measures $A^mS^K$ with $(T_\pi)_\pi$ in \eqref{eq:povm} on the state $(\psi^\theta_{RA})^{\otimes m}\otimes\widetilde\Gamma_{S^KP^K}$ and sends $\pi$ to Bob. He returns $P_{\pi(j)}$ as output $D_j$ for $1\leq j\leq m$. Write $\omega_{R^mD^m}$ for the resulting state. The placement $\kappa$ and the measurement outcome $\pi$ can be correlated.

\subsection{Following one shared pair}\label{sec:selection}
We wish to compare a uniformly chosen reference--output pair with the target state $\psi^\theta_{RP}$. Identifying $R_jD_j$ with $RP$, the state of this pair is
\begin{equation}
 \overline\omega_{RP}\coloneqq\frac1m\sum_{j=1}^m\omega_{R_jD_j}.
 \label{eq:avgout}
\end{equation}
We take the average before evaluating the trace distance. In Section~\ref{sec:commute}, we arrange for every pair to have this same state by randomly relabeling the inputs.

\begin{figure}[!t]
\centering
\IfFileExists{figures/sample.pdf}{%
\includegraphics[width=0.99\linewidth]{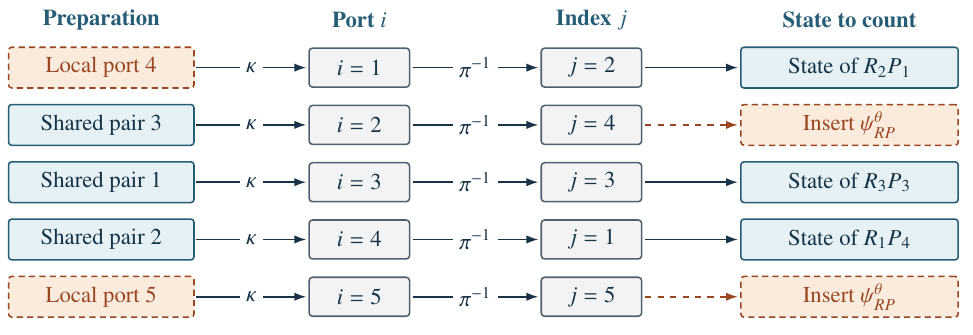}}{%
\resizebox{0.99\linewidth}{!}{%
\begin{tikzpicture}[scheme]
\path[use as bounding box] (0,0) rectangle(16.4,5.60);
\node[subtitle,anchor=center] at (1.68,5.29) {Preparation};
\node[subtitle,anchor=center] at (6.05,5.29) {Port $i$};
\node[subtitle,anchor=center] at (9.98,5.29) {Index $j$};
\node[subtitle,anchor=center] at (14.35,5.29) {State to count};
\foreach \r/\i/\j/\y in {4/1/2/4.49,3/2/4/3.52,1/3/3/2.55,2/4/1/1.58,5/5/5/.61}{
 \ifnum\r<4
  \node[cell,minimum width=3.14cm,minimum height=.69cm] at (1.68,\y) {Shared pair $\r$};
 \else
  \node[extra,minimum width=3.14cm,minimum height=.69cm] at (1.68,\y) {Local port $\r$};
 \fi
 \draw[flow](3.29,\y)--(5.15,\y) node[midway,fill=white,inner sep=3pt] {$\kappa$};
 \node[local,minimum width=1.70cm] at (6.05,\y) {$i=\i$};
 \draw[flow](6.95,\y)--(9.08,\y) node[midway,fill=white,inner sep=3pt] {$\pi^{-1}$};
 \node[local,minimum width=1.70cm] at (9.98,\y) {$j=\j$};
 \ifnum\j<4
  \draw[flow](10.89,\y)--(12.46,\y);
  \node[cell,minimum width=3.68cm,minimum height=.69cm] at (14.35,\y) {State of $R_{\j}P_{\i}$};
 \else
  \draw[flow,rust,dashed](10.89,\y)--(12.46,\y);
  \node[extra,minimum width=3.68cm,minimum height=.69cm] at (14.35,\y) {Insert $\psi^\theta_{RP}$};
 \fi}
\end{tikzpicture}%
}}
\caption{Counting the five states for $\kappa$ in Figure~\ref{fig:resource} and $\pi$ in Figure~\ref{fig:ports}. The shared pairs occupy ports $2,3,4$, and Bob selects $4,1,3$. The system labeled $P_1$ in Figure~\ref{fig:resource} reached position $3$, so it contributes to $R_3P_3$ here. Port $1$ was locally prepared and selected. Port $2$ came from a shared pair but was unused. We count the target for each unused port only in the proof.}
\label{fig:sample}
\end{figure}

\paragraph{Counting the ports in two ways.}
Which ports came from shared pairs, and which does Bob keep? To compare these two lists, assign one state to each port $i$ as in Figure~\ref{fig:sample}.

Measure $A^mS^K$ with $(T_\pi)_\pi$ in \eqref{eq:povm} and set $j\coloneqq\pi^{-1}(i)$. For $j\leq m$, keep $R_jP_i$. Otherwise, return $\psi^\theta_{RP}$. This channel $\cF_i$ acts on $A^mS^KR^mP_i$ alone, since we can trace out the other ports before Alice measures. We use $\cF_i$ only for the proof. Neither party accesses the references or supplies the fixed target.

Independently of the protocol, choose one of the $m$ original shared pairs uniformly. Follow it to its position $i$ under $\kappa$ and apply $\cF_i$, obtaining $\omega^{\rm sh}_{RP}$. Define $\omega^{\rm loc}_{RP}$ similarly for a uniform choice from Bob's $s$ local preparations. Then
\begin{equation}
 m\overline\omega_{RP}+s\psi^\theta_{RP}
 =m\omega^{\rm sh}_{RP}+s\omega^{\rm loc}_{RP}.
 \label{eq:twocounts}
\end{equation}
For each $\kappa$ and $\pi$, the list contains every output pair once and $s$ copies of the target. Group the same entries by preparation and average over the joint distribution of $\kappa$ and $\pi$ to obtain \eqref{eq:twocounts}. Consequently,
\begin{equation}
 \frac12\norm{\overline\omega_{RP}-\omega^{\rm sh}_{RP}}_1
 =\frac{s}{m}\,\frac12\norm{\omega^{\rm loc}_{RP}-\psi^\theta_{RP}}_1
 \leq\frac{s}{m},
 \label{eq:avport}
\end{equation}
because the trace distance between two states is at most one.

\paragraph{Following the pair through the permutation.}
For each shared pair $r$, its position $i=\kappa(r)$ is uniform over the $K$ ports. Given $i$, the other $K-1$ positions are uniformly permuted. Denote the systems there by $S_{\ne i}$ and $P_{\ne i}$. Tracing out $P_{\ne i}$ leaves $S_iP_i$ in $\psi^\theta$ and the systems of $(\theta^\rev)^{\otimes(m-1)}\otimes\chi^\rev$ uniformly shuffled on $S_{\ne i}$. Writing $\zeta$ for the shuffle before transposition, we obtain the input $Z_i$ to $\cF_i$ as follows.
\begin{align}
 \zeta_{P_{\ne i}}&\coloneqq\cP_{K-1}(\theta^{\otimes(m-1)}\otimes\chi),\label{eq:rest}\\
 Z_i&\coloneqq(\psi^\theta_{RA})^{\otimes m}\otimes\psi^\theta_{S_iP_i}\otimes\zeta^\rev_{S_{\ne i}} .
 \label{eq:zi}
\end{align}
It follows that
\begin{equation}
 \omega^{\rm sh}_{RP}=\frac1K\sum_{i=1}^K\cF_i(Z_i).
 \label{eq:shared-sample}
\end{equation}
We condition only on the location of the chosen pair. We need no assumption about the distribution of $\pi$ given $\kappa$.

\paragraph{Comparing the states before the measurement.}
For every $i$, applying $\cF_i$ to the corresponding marginal of $\Psi$ returns $\psi^\theta_{RP}$. This follows from \eqref{eq:steer} and \eqref{eq:target-pi} for a selected port, and by definition for an unused port.

Why put $P_{\ne i}$ back? Choosing a different purification of $\Xi$ for each port could change Alice's measurement. We instead fix $\Psi$ in \eqref{eq:comparison} and seek a nearby purification that reduces to $Z_i$ in \eqref{eq:zi}. With $\zeta$ from \eqref{eq:rest}, define
\begin{equation}
 \beta^{(i)}_{R^mP^K}\coloneqq
 (\theta_R^\rev)^{\otimes m}\otimes\theta_{P_i}\otimes\zeta_{P_{\ne i}}.
 \label{eq:beta}
\end{equation}
The canonical purification of $\beta^{(i)}$ provides the desired extension. Indeed, \eqref{eq:canonical} factors over tensor products, and the transpose trick~\cite[Exercise~3.7.12]{Wilde17} gives
\begin{align}
 \ket{\psi^{\theta^\rev}}_{AR}
 &=(I_A\otimes\sqrt{\theta^\rev}_R)\sum_a\ket a_A\ket a_R
 =(\sqrt{\theta}_A\otimes I_R)\sum_a\ket a_A\ket a_R
 =\ket{\psi^\theta}_{RA}.\label{eq:turnpair}
\end{align}
In the middle equality, moving the operator from $R$ to $A$ transposes it. The purifying share of $\psi^\zeta$ has state $\zeta^\rev$, so
\begin{align}
 \Tr_{P_{\ne i}}[\psi^{\beta^{(i)}}]
 &=(\psi^\theta_{RA})^{\otimes m}\otimes\psi^\theta_{S_iP_i}\otimes
   \Tr_{P_{\ne i}}[\psi^\zeta_{S_{\ne i}P_{\ne i}}]=Z_i .
 \label{eq:two-marginals}
\end{align}
This is why Alice prepared the transpose $\chi^\rev$ in \eqref{eq:real-resource}.

How close is $\beta^{(i)}$ in \eqref{eq:beta} to $\Xi$ in \eqref{eq:xi}? In the average defining $\sigma$ in \eqref{eq:sigma}, port $i$ contains one of the $m$ copies of $\theta$ with probability $m/K$. Conditioned on this event the port state is $\theta_{P_i}\otimes\zeta_{P_{\ne i}}$. The complementary event has probability $s/K$. By convexity of trace distance and the triangle inequality, respectively,
\begin{align}
 \frac12\norm{\sigma-\theta_{P_i}\otimes\zeta_{P_{\ne i}}}_1&\leq s/K,\label{eq:mixsigma}\\
 \frac12\norm{\Xi-\beta^{(i)}}_1
 &\leq\eta_{m,s}+\frac12\norm{\sigma-\theta_{P_i}\otimes\zeta_{P_{\ne i}}}_1
 \leq\eta_{m,s}+s/K .
 \label{eq:mixxi}
\end{align}
In \eqref{eq:mixxi} we inserted the product state $(\theta_R^\rev)^{\otimes m}\otimes\sigma$ in \eqref{eq:decouple} and used invariance of trace distance under tensoring with a state.

Apply the same partial trace in \eqref{eq:two-marginals} and the same channel $\cF_i$ to $\psi^{\beta^{(i)}}$ and $\psi^\Xi$. Contractivity gives the first inequality below.
\begin{align}
 \frac12\norm{\cF_i(Z_i)-\psi^\theta_{RP}}_1
 &\leq\frac12\norm{\psi^{\beta^{(i)}}-\psi^\Xi}_1\label{eq:goodport}\\
 &\leq\sqrt{\norm{\beta^{(i)}-\Xi}_1}
 \leq\sqrt{2(\eta_{m,s}+s/K)} .
 \label{eq:oneport}
\end{align}
The second line follows from \eqref{eq:canonical-bound} and \eqref{eq:mixxi}. Combining \eqref{eq:avport} and \eqref{eq:shared-sample} with the triangle inequality and convexity gives
\begin{align}
 \frac12\norm{\overline\omega_{RP}-\psi^\theta_{RP}}_1
 &\leq\frac{s}{m}+\frac1K\sum_{i=1}^K\frac12\norm{\cF_i(Z_i)-\psi^\theta_{RP}}_1
 \label{eq:avg-error}\\
 &\leq\frac{s}{m}+\sqrt{2(\eta_{m,s}+s/K)} .
 \label{eq:marg-error}
\end{align}
The first term accounts for locally prepared ports. The second comes from following one shared pair while retaining all of Alice's systems before she measures.

\subsection{Moving the channel to the resource preparation}\label{sec:commute}
\begin{figure}[!t]
\centering
\IfFileExists{figures/circuit.pdf}{%
\includegraphics[width=0.99\linewidth]{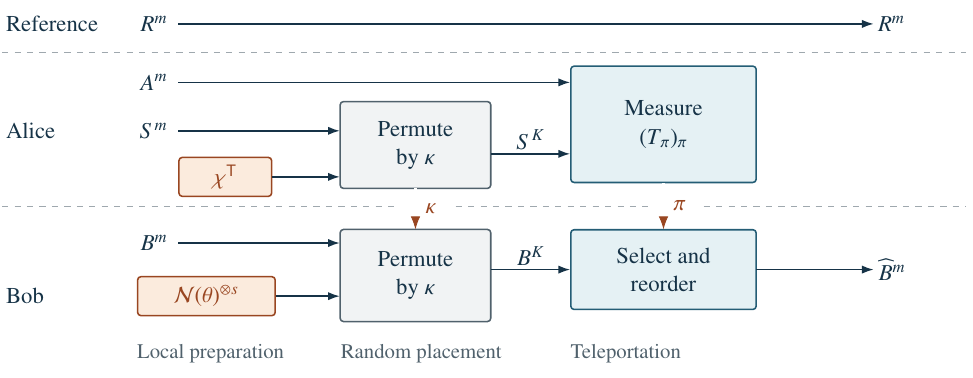}}{%
\resizebox{0.99\linewidth}{!}{%
\begin{tikzpicture}[scheme]
\path[use as bounding box] (0,0) rectangle(16.4,6.33);
\foreach \y/\n in {5.96/{Reference},4.15/{Alice},1.35/{Bob}}{\node[anchor=west] at (0,\y) {\n};}
\draw[slate!55,dashed] (0,5.48)--(16.32,5.48);
\draw[slate!55,dashed] (0,2.87)--(6.72,2.87) (7.68,2.87)--(10.94,2.87) (11.88,2.87)--(16.32,2.87);
\foreach \y/\n in {5.96/{R^m},4.97/{A^m},4.15/{S^m},2.25/{B^m}}{
 \node[anchor=east] at (2.87,\y) {$\n$};
}
\draw[flow] (2.98,5.96)--(14.76,5.96) node[right] {$R^m$};
\draw[flow] (2.98,4.97)--(9.62,4.97);
\draw[flow] (2.98,4.15)--(5.72,4.15);
\draw[flow] (2.98,2.25)--(5.72,2.25);
\node[notice,minimum width=1.57cm] at (3.78,3.37) {$\chi^{\mathsf T}$};
\node[notice,minimum width=2.33cm] at (3.46,1.35) {$\N(\theta)^{\otimes s}$};
\draw[flow] (4.57,3.37)--(5.72,3.37);
\draw[flow] (4.64,1.35)--(5.72,1.35);
\node[local,minimum width=2.55cm,minimum height=1.47cm] at (7,3.91) {Permute\\by $\kappa$};
\node[local,minimum width=2.55cm,minimum height=1.56cm] at (7,1.70) {Permute\\by $\kappa$};
\draw[msg] (7,3.18)--(7,2.48) node[midway,right=3pt,text=rust] {$\kappa$};
\draw[flow] (8.28,3.76)--(9.62,3.76) node[midway,above] {$S^K$};
\draw[flow] (8.28,1.8)--(9.62,1.8) node[midway,above] {$B^K$};
\node[gate,minimum height=1.97cm,minimum width=3.14cm] at (11.2,4.26) {Measure\\$(T_\pi)_\pi$};
\draw[msg] (11.2,3.27)--(11.2,2.48) node[midway,right=3pt,text=rust] {$\pi$};
\node[gate,minimum height=1.35cm,minimum width=3.14cm] at (11.2,1.8) {Select and\\reorder};
\draw[flow] (12.77,1.8)--(14.76,1.8) node[right] {$\widehat B^m$};
\node[muted,anchor=west] at (2.22,.37) {Local preparation};
\node[muted,anchor=west] at (5.67,.37) {Random placement};
\node[muted,anchor=west] at (9.56,.37) {Teleportation};
\end{tikzpicture}%
}}
\caption{The simulation that Alice and Bob perform. They share $m$ copies of $\rho^\theta$ from \eqref{eq:resource}. They append local states, permute both lists using $\kappa$, and discard $\kappa$. Alice measures $A^mS^K$ using \eqref{eq:povm} and sends the outcome $\pi$ to Bob. Bob returns the indicated systems in order. The reference is untouched. We omit the random relabeling that makes all the marginal errors equal.}
\label{fig:circuit}
\end{figure}

The estimate in \eqref{eq:marg-error} concerns a uniformly chosen pair and the identity channel. To prove Theorem~\ref{thm:sim}, we first make the state of every pair equal to this average. We then move $\N$ from the selected ports to the shared resource, obtaining the LOCC protocol in Figure~\ref{fig:circuit}.

\begin{proof}[Proof of Theorem~\ref{thm:sim} assuming Lemma~\ref{lem:ports}]
To pass from the average in \eqref{eq:avgout} to each position, Alice uniformly permutes the $m$ inputs before the protocol, tells Bob the permutation $\tau$, and has him undo it on the outputs. Simultaneously permuting both halves of the identical pairs in \eqref{eq:simtest} leaves their state invariant, so
\begin{equation}
 (I_{R^m}\otimes U_\tau^{A^m})\ket{\psi^\theta}_{RA}^{\otimes m}
 =((U_\tau^{R^m})^\dagger\otimes I_{A^m})\ket{\psi^\theta}_{RA}^{\otimes m}.
 \label{eq:undo}
\end{equation}
Sending input $j$ to position $k=\tau(j)$ therefore gives $R_j$ and its relabeled output the original marginal at position $k$. Neither party acts on $R^m$. Since $k$ is uniform, discarding the record leaves each pair in $\overline\omega$ from \eqref{eq:avgout}. Applying $\id_R\otimes\N$ to this pair and to $\psi^\theta_{RP}$ preserves the bound in \eqref{eq:marg-error} by contractivity.

For a fixed outcome $\pi$, write $\cR_\pi^P$ for the channel selecting $P_{\pi(1)},\ldots,P_{\pi(m)}$ and discarding the other ports, and define $\cR_\pi^B$ analogously for output systems. Then
\begin{equation}
 \N^{\otimes m}\circ\cR_\pi^P
 =\cR_\pi^B\circ\N^{\otimes K}.
 \label{eq:commute}
\end{equation}
Indeed, identical channels commute with relabeling, and a trace-preserving channel on a discarded system does not affect the remaining systems. We can move $\N^{\otimes K}$ past Alice's measurement because they act on disjoint systems. We can also move it past Bob's permutation $\kappa$ in \eqref{eq:real-resource}, up to relabeling, because each port undergoes the same channel. Before this permutation, we have
\begin{equation}
 (\id_{S^m}\otimes\N^{\otimes K})
 \left((\psi^\theta_{SP})^{\otimes m}\otimes\theta_P^{\otimes s}\right)
 =(\rho^\theta_{SB})^{\otimes m}\otimes\N(\theta)^{\otimes s}.
 \label{eq:resource-moved}
\end{equation}
The first factor is exactly the resource allowed in \eqref{eq:sim}. Bob can prepare the known state $\N(\theta)^{\otimes s}$ locally. Thus the protocol starting with the right side of \eqref{eq:resource-moved} requires no use of $\N$.

Taking $s\coloneqq\lceil m^{3/4}\rceil$, we have $\eta_{m,s}=O(m^{-1/4})$ by Lemma~\ref{lem:ports}. Both $s/K$ and $s/m$ are $O(m^{-1/4})$. By \eqref{eq:marg-error}, the output $\Omega^{(m)}$ in \eqref{eq:simtest} satisfies
\begin{equation}
 \max_{1\leq j\leq m}\frac12\norm{\Omega^{(m)}_{R_j\widehat B_j}-\rho^\theta_{RB}}_1
 \leq \frac{s}{m}+\sqrt{2\left(c_d\frac{\sqrt m}{s+1}+\frac{s}{K}\right)}
 =O(m^{-1/8}).
 \label{eq:sim-rate}
\end{equation}
This bound is uniform in $\theta$ for fixed $d$, although the measurement depends on $\theta$.
\end{proof}

\section{Decoupling by convex splitting and random counts}\label{sec:counts}
Lemma~\ref{lem:ports} asks us to hide the partners of $m$ references among $m+s$ ports. Anshu, Devabathini, and Jain used convex splitting to hide one exceptional state among identical states and applied it to port-based teleportation for a known ensemble \cite[p.~5 of the preprint]{ADJ17}. Here we apply convex splitting to the \emph{references} in the error analysis. A second averaging argument on the \emph{ports} gives the factor $1/(s+1)$ in \eqref{eq:decouple}.

To see why the second argument matters, take $m$ Bell pairs and measure all systems in the computational basis. The count of ones at the ports is $X+U$, where $X$ is the reference count and $U$ is the count on the extra ports. The standard deviation of $X$ is $\sqrt m/2$. Independent extra ports give $U$ a standard deviation of at most $\sqrt s/2$. For $s\ll m$, the port count would still reveal the reference count to within a small fraction of its typical fluctuations. Instead, choose $U$ uniformly from $\{0,\ldots,s\}$. Adding a zero or a one now gives distributions differing only at the endpoints.

\subsection{Two averages for one correlation}\label{sec:averages}
A measurement in one basis misses the coherence between $\ket{00}$ and $\ket{11}$. To control the whole state, we will expand its correlations as a sum of products of traceless operators. We first explain the two averages we will apply to each product.

\paragraph{One exceptional reference.}
Write $\tau=\theta_R^\rev$. Let $\alpha$ be a state on $R$ satisfying $\alpha\leq2\tau$. For $j\geq1$, the permutation channel in \eqref{eq:twirl} satisfies
\begin{align}
 C_j&\coloneqq\cP_j(\alpha\otimes\tau^{\otimes(j-1)})
 =\frac1j\sum_{a=1}^j\tau^{\otimes(a-1)}\otimes\alpha\otimes\tau^{\otimes(j-a)},\label{eq:cs}\\
 \norm{C_j-\tau^{\otimes j}}_1&\leq\frac1{\sqrt j}.
 \label{eq:csbound}
\end{align}
Equation~\eqref{eq:cs} is the convex-split construction with trivial side information~\cite{ADJ17}. The collision identity in \cite[Lemma~1]{Gour25} gives \eqref{eq:csbound}. See also \cite{MWCS26,BCG25}. The additional ingredient in Lemma~\ref{lem:ports} is the cancellation in \eqref{eq:boundary-r} due to correlations among the extra ports.

To prove \eqref{eq:csbound} directly, set $\tau_+=\alpha$ and $\tau_-=2\tau-\alpha$. Both are states and their average is $\tau$. Let $Z_1,\ldots,Z_j$ be independent uniform signs. Since $\E[Z_a\tau_{Z_a}]=\alpha-\tau$, independence gives
\begin{align}
 C_j-\tau^{\otimes j}
 &=\E\!\left[\left(\frac1j\sum_{a=1}^j Z_a\right)
           \tau_{Z_1}\otimes\cdots\otimes\tau_{Z_j}\right],\label{eq:signs}\\
 \norm{C_j-\tau^{\otimes j}}_1
 &\leq\E\!\left[\left|\frac1j\sum_{a=1}^j Z_a\right|\right]
 \leq\sqrt{\E\!\left[\left(\frac1j\sum_{a=1}^j Z_a\right)^2\right]}
 =\frac1{\sqrt j}.\label{eq:signbound}
\end{align}
We used the triangle inequality, the unit trace of each product state, and Cauchy--Schwarz. The cross terms have zero expectation.

\begin{figure}[!t]
\centering
\IfFileExists{figures/counts.pdf}{%
\includegraphics[width=0.99\linewidth]{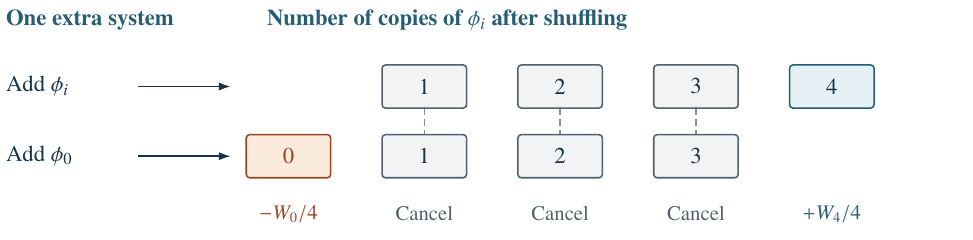}}{%
\resizebox{0.99\linewidth}{!}{%
\begin{tikzpicture}[scheme]
\path[use as bounding box](0,0) rectangle(16.4,3.98);
\node[subtitle] at (0,3.67) {One extra system};
\node[subtitle] at (4.42,3.67) {Number of copies of $\phi_i$ after shuffling};
\node[anchor=west] at (0,2.55) {Add $\phi_i$};
\node[anchor=west] at (0,1.37) {Add $\phi_0$};
\foreach \y in {2.55,1.37}{\draw[flow](2.30,\y)--(3.87,\y);}
\foreach \j in {1,2,3}{
 \draw[slate!70,line width=.65pt,densely dashed] (4.85+2.30*\j,2.17)--(4.85+2.30*\j,1.75);
 \foreach \y in {2.55,1.37}{
  \node[local,minimum width=1.43cm,minimum height=.73cm] at (4.85+2.30*\j,\y) {$\j$};}
 \node[muted] at (4.85+2.30*\j,.39) {Cancel};}
\node[notice,minimum width=1.43cm,minimum height=.73cm] at (4.85,1.37) {$0$};
\node[gate,minimum width=1.43cm,minimum height=.73cm] at (14.05,2.55) {$4$};
\node[subnote] at (4.85,.39) {$-W_0/4$};
\node[muted,text=retain] at (14.05,.39) {$+W_4/4$};
\end{tikzpicture}%
}}
\caption{Cancellation in \eqref{eq:boundary-r} for $h=3$. Each entry counts copies of $\phi_i$ among four ports. Adding $\phi_i$ gives counts $1,2,3,4$ and adding $\phi_0$ gives $0,1,2,3$. After shuffling, equal counts give identical states. Subtracting the bottom row from the top leaves only $W_4/4$ and $-W_0/4$.}
\label{fig:counts}
\end{figure}

\paragraph{One extra port.}
Fix two states $\phi_0$ and $\phi_i$ on $P$. Prepare a block of $h$ ports with a uniformly chosen number of copies of $\phi_i$, filling the other positions with $\phi_0$. The state of this block is
\begin{equation}
 \omega_i\coloneqq\frac1{h+1}\sum_{k=0}^h
 \phi_i^{\otimes k}\otimes\phi_0^{\otimes(h-k)}.
 \label{eq:types}
\end{equation}
Let $W_k$ denote the uniformly permuted state of $h+1$ ports, $k$ of which were prepared in $\phi_i$ and the others in $\phi_0$. Adding $\phi_i$ to a term of \eqref{eq:types} and shuffling gives $W_{k+1}$. Adding $\phi_0$ gives $W_k$. Hence
\begin{align}
 \cP_{h+1}((\phi_i-\phi_0)\otimes\omega_i)
 &=\frac1{h+1}\sum_{k=0}^h(W_{k+1}-W_k)\label{eq:boundary-r}\\
 &=\frac{\phi_i^{\otimes(h+1)}-\phi_0^{\otimes(h+1)}}{h+1}.
 \label{eq:cancel}
\end{align}
The trace norm in \eqref{eq:cancel} is at most $2/(h+1)$. As Figure~\ref{fig:counts} illustrates, we count preparations. The states need not be distinguishable.

\subsection{Removing the correlations one pair at a time}\label{sec:remove}
We prove Lemma~\ref{lem:ports} by replacing one pair at a time by the product of its marginals. When we make replacement $j$, we can hide the exceptional reference among $j$ references. This is the source of the sum $\sum_{j=1}^m 1/\sqrt j$.

\begin{proof}[Proof of Lemma~\ref{lem:ports}]
Write $\psi=\psi^\theta_{RP}$, with marginals $\tau$ and $\theta$. The following argument works for any bipartite state with these marginals. The case $d=1$ is immediate. For $d\geq2$, choose a basis $H_1,\ldots,H_D$ of the traceless Hermitian operators on $P$, where $D=d^2-1$ and $\Tr[H_iH_k]=\delta_{ik}$. For a qubit we can use the three Pauli matrices divided by $\sqrt2$. Since $\Tr[H_i^2]=1$, all eigenvalues lie in $[-1,1]$. Set
\begin{equation}
 \phi_0\coloneqq I/d,\qquad \phi_i\coloneqq(I+H_i)/d,\qquad
 A_i\coloneqq\Tr_P[(I_R\otimes H_i)(\psi-\tau\otimes\theta)].
 \label{eq:letters}
\end{equation}
Each $\phi_i$ is a state. The two terms in $A_i$ each lie between $-\tau$ and $\tau$, since $-I\leq H_i\leq I$. Indeed, for any vector $\ket v_R$, both expectations of $\proj v\otimes H_i$ lie between $-\bra v\tau\ket v$ and $\bra v\tau\ket v$. Also $\Tr[A_i]=0$ because $\psi$ and $\tau\otimes\theta$ have the same port marginal. Thus $\alpha_i\coloneqq\tau+A_i/2$ is a state satisfying $\alpha_i\leq2\tau$. Expanding in the orthonormal basis $I/\sqrt d,H_1,\ldots,H_D$ on $P$ gives
\begin{align}
 \psi-\tau\otimes\theta
 &=\sum_{i=1}^D A_i\otimes H_i\label{eq:expand1}\\
 &=2d\sum_{i=1}^D(\alpha_i-\tau)\otimes(\phi_i-\phi_0).
 \label{eq:expand}
\end{align}
The identity coefficient vanishes because the reference marginals agree. Equation~\eqref{eq:expand} puts each factor in the form needed for one of the two averages above.

Choose $h=\lfloor s/D\rfloor$. Reserve a block in the state $\omega_i$ from \eqref{eq:types} for each $i$, making the choices independently. Use $\phi_0$ for any remaining ports, so
\begin{equation}
 \chi_{P^s}\coloneqq\omega_1\otimes\cdots\otimes\omega_D\otimes\phi_0^{\otimes(s-Dh)} .
 \label{eq:chi}
\end{equation}
This choice is independent of $\theta$ and $m$. For $s<D$, all blocks are empty and \eqref{eq:cancel} still holds with $h=0$.

Let $\mathcal T=\cP_m^R\otimes\cP_K^P$ independently shuffle the references and the ports. For $0\leq j\leq m$, set
\begin{equation}
 Y_j\coloneqq\mathcal T\!\left((\tau\otimes\theta)^{\otimes j}
           \otimes\psi^{\otimes(m-j)}\otimes\chi\right).
 \label{eq:hybrid}
\end{equation}
We have $Y_0=\Xi$. Indeed, on $m$ identical pairs a permutation of the references has the same effect as the inverse permutation of their partners, which is absorbed by the uniform port permutation. This reference shuffle is only a calculation. No operation on the inaccessible references is required. At the other endpoint $Y_m=\tau^{\otimes m}\otimes\sigma$ by \eqref{eq:sigma}.

To compare $Y_{j-1}$ with $Y_j$, place the differing pair first, which does not affect either average. Then
\begin{equation}
 Y_{j-1}-Y_j=\mathcal T\!\left((\psi-\tau\otimes\theta)
 \otimes(\tau\otimes\theta)^{\otimes(j-1)}
 \otimes\psi^{\otimes(m-j)}\otimes\chi\right).
 \label{eq:hybriddiff}
\end{equation}
Insert \eqref{eq:expand} and fix $i$. Before $\mathcal T$, shuffle the first $j$ references and, independently, the first port with block $i$. These extra permutations leave the final uniform averages unchanged. The two shuffles act on separate tensor factors. Up to ordering, their outputs are
\begin{align}
 U_{ij}&\coloneqq\cP_j((\alpha_i-\tau)\otimes\tau^{\otimes(j-1)}),
   &\norm{U_{ij}}_1&\leq 1/\sqrt j,\label{eq:reftw}\\
 V_i&\coloneqq\cP_{h+1}((\phi_i-\phi_0)\otimes\omega_i),
   &\norm{V_i}_1&\leq 2/(h+1),\label{eq:porttw}
\end{align}
tensored with a state of trace norm one. This remaining state consists of $\theta^{\otimes(j-1)}$ on ports $2,\ldots,j$, the $m-j$ intact pairs, and all extra ports outside block $i$. Here \eqref{eq:csbound} gives the first estimate and \eqref{eq:cancel} the second. The trace norm is multiplicative on tensor products and contracts under $\mathcal T$. By the triangle inequality,
\begin{align}
 \frac12\norm{Y_{j-1}-Y_j}_1
 &\leq d\sum_{i=1}^D\norm{U_{ij}}_1\norm{V_i}_1
 \leq\frac{2dD}{(h+1)\sqrt j},\label{eq:onediff}\\
 \eta_{m,s}&\leq\sum_{j=1}^m\frac12\norm{Y_{j-1}-Y_j}_1
 \leq\frac{4dD^2\sqrt m}{s+1}.
 \label{eq:finishshuffle}
\end{align}
In the last step, we used $s+1\leq D(h+1)$ and $\sum_{j=1}^m j^{-1/2}\leq1+\int_1^m x^{-1/2}\,dx\leq2\sqrt m$.
\end{proof}

\section{Secret-key agreement}\label{sec:key}
Suppose now that Alice and Bob want to agree on a secret key. Eve receives all the channel environments and a copy of every authenticated public message. The simulation in Theorem~\ref{thm:sim} controls only the state in Alice's and Bob's laboratories. How can we use it to establish secrecy against Eve? A bipartite private state lets us express the secrecy requirement entirely in terms of this state.

\subsection{From a private state to a secret key}\label{sec:private}
Alice holds $K_A S_A$ and Bob holds $K_B S_B$. The registers $K_A$ and $K_B$ have dimension $M$ and contain the key. We call $S_A S_B$ the \emph{shield}. A private state with $\log_2 M$ secret bits has the form \cite{HHHO05,HHHO09}
\begin{align}
 \gamma_{K_AK_B S_A S_B}
 &\coloneqq W(\Phi_{M,K_AK_B}\otimes\zeta_{S_A S_B})W^\dagger,\label{eq:private}\\
 W&\coloneqq\sum_{x,y=1}^M\proj x_{K_A}\otimes\proj y_{K_B}\otimes W_{xy},
 \label{eq:twist}
\end{align}
where $\Phi_M$ is defined in \eqref{eq:phi}, $\zeta$ is any state, and each $W_{xy}$ is a unitary on the joint shield. To see the secrecy, purify $\zeta$ to $\ket z_{S_A S_B E}$. A purification of $\gamma$ is
\begin{equation}
 \frac1{\sqrt M}\sum_{x=1}^M\ket{x,x}_{K_AK_B}
       (W_{xx}\otimes I_E)\ket z_{S_A S_B E}.
 \label{eq:keypur}
\end{equation}
Measuring both key registers gives the same uniform outcome $x$. Eve's conditional state is always $\zeta_E\coloneqq\Tr_{S_A S_B}[\proj z]$ because $W_{xx}$ acts only on the shield. This conclusion holds for every extension by uniqueness of purification and data processing.

For a state $\omega$ or a channel $\N$, a rate $R$ is achievable if there are protocols with outputs $\xi_n$ and target private states $\gamma_n$ as in \eqref{eq:private} with $M_n$ key values such that
\begin{equation}
 \lim_{n\to\infty}\frac12\norm{\xi_n-\gamma_n}_1=0,\qquad
 \liminf_{n\to\infty}\frac{\log_2 M_n}{n}\geq R .
 \label{eq:keycriterion}
\end{equation}
The shields are finite dimensional for each $n$ and may grow with $n$. Define
\begin{align}
 \KD(\omega)&\coloneqq\sup\{R:\text{\eqref{eq:keycriterion} holds by LOCC on }\omega^{\otimes n}\},\label{eq:kd}\\
 \Pt(\N)&\coloneqq\sup\{R:\text{\eqref{eq:keycriterion} holds with $n$ adaptive uses of $\N$}\}.
 \label{eq:pt}
\end{align}
In \eqref{eq:pt}, the parties start in a product state with no shared key and may perform LOCC before, between, and after transmissions as in \eqref{eq:q}. For state distillation, Eve holds a purification of the supplied state. In both tasks her system $E$ includes the public transcript. The equivalent classical criterion \cite[Theorem~5]{HHHO09}, \cite[Section~3.3 of the preprint]{WTB17} requires the measured state $\omega_{XYE}$ to approach $M^{-1}\sum_x\proj{x,x}_{XY}\otimes\omega_E$ in trace distance for a key of size $M$.

Why keep the shields? The reduced state of two perfectly correlated classical keys is separable. For the converse, Alice and Bob retain their local purifying systems and postpone the final key measurements. For a perfect key, the conditional vectors then purify the same state of Eve. Unitaries on the joint shield relate these purifications, just as in \eqref{eq:keypur}. Appendix~\ref{app:coherent-key} gives the argument for approximate keys.

\subsection{Combining keys with correlated shields}\label{sec:correlatedkeys}
Are the keys distilled from the marginals secret \emph{jointly}? Individual secrecy would allow the same secret bit to occur twice. The privacy test of \cite[Definition~8 of the preprint]{WTB17} for the state in \eqref{eq:private} is the projector
\begin{equation}
 \Pi\coloneqq W(\Phi_M\otimes I_{S_A S_B})W^\dagger .
 \label{eq:ptest}
\end{equation}
It accepts every private state with this twisting unitary. The test and the inverse twisting below are mathematical tools. Alice and Bob need not implement them by LOCC.

\begin{figure}[!t]
\centering
\IfFileExists{figures/jointkey.pdf}{%
\includegraphics[width=0.99\linewidth]{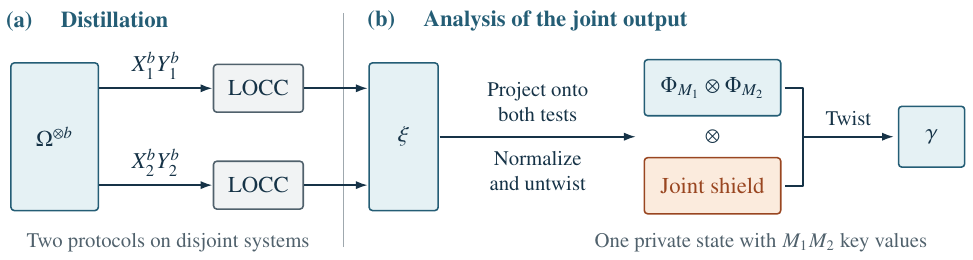}}{%
\resizebox{0.99\linewidth}{!}{%
\begin{tikzpicture}[scheme]
\path[use as bounding box] (0,0) rectangle (16.4,4.33);
\node[subtitle] at (0,4.00) {(a) \quad Distillation};
\node[subtitle] at (6.12,4.00) {(b) \quad Analysis of the joint output};
\draw[slate!55] (5.78,.18)--(5.78,4.15);
\node[gate,minimum width=1.48cm,minimum height=2.50cm] at (.89,2.05) {$\Omega^{\otimes b}$};
\foreach \i/\y in {1/2.87,2/1.23}{
 \draw[flow] (1.64,\y)--(3.56,\y) node[midway,above=2pt] {$X_\i^bY_\i^b$};
 \node[local,minimum width=1.52cm,minimum height=.81cm] at (4.34,\y) {LOCC};
 \draw[flow] (5.12,\y)--(6.19,\y);
}
\node[gate,minimum height=2.5cm,minimum width=1.17cm] at (6.8,2.05) {$\xi$};
\draw[flow] (7.41,2.05)--(10.73,2.05) node[midway,above=5pt,align=center,font=\footnotesize] {Project onto\\both tests}
 node[midway,below=5pt,align=center,font=\footnotesize] {Normalize\\and untwist};
\node[gate,minimum width=2.31cm,minimum height=.95cm] at (12.03,2.88) {$\Phi_{M_1}\otimes\Phi_{M_2}$};
\node[notice,minimum width=2.31cm,minimum height=.95cm] at (12.03,1.22) {Joint shield};
\node at (12.03,2.05) {$\otimes$};
\draw[wire] (13.25,2.88)--(13.56,2.88)--(13.56,1.22)--(13.25,1.22);
\draw[flow] (13.56,2.05)--(15.1,2.05) node[midway,above=3pt,font=\footnotesize] {Twist};
\node[gate,minimum height=1.03cm,minimum width=1.12cm] at (15.74,2.05) {$\gamma$};
\node[muted] at (2.81,.26) {Two protocols on disjoint systems};
\node[muted] at (12.85,.26) {One private state with $M_1M_2$ key values};
\end{tikzpicture}%
}}
\caption{Combining two keys. In (a), the distillation protocols act on disjoint systems. In (b), we analyze their joint output conditioned on both privacy tests accepting. Untwisting leaves pure key registers and a possibly correlated shield. Restoring the twistings gives one private state. Only (a) is performed in the protocol.}
\label{fig:jointkey}
\end{figure}

\begin{lemma}[Distilling from correlated systems]\label{lem:keystrong}
Let $m\geq1$ be an integer, and let Alice and Bob hold $X_1\cdots X_m$ and $Y_1\cdots Y_m$, respectively, in a state $\Omega$. The distillable key \eqref{eq:kd} satisfies
\begin{equation}
 \KD(X_1\cdots X_m:Y_1\cdots Y_m)_\Omega\geq
 \sum_{i=1}^m\KD(X_i:Y_i)_{\Omega_{X_iY_i}}.
 \label{eq:keystrong}
\end{equation}
\end{lemma}
\begin{proof}
Strong superadditivity of distillable key was noted in \cite{WGC06}. Fix $m$ and run separate key-distillation protocols on $b$ independent copies of $\Omega$, as in Lemma~\ref{lem:strong}. Denote the joint output by $\xi$. If output $i$ is within trace distance $\eps_i$ of its target private state with $M_i$ key values, then $\Tr[\Pi_i\xi]\geq1-\eps_i$ for the corresponding test \eqref{eq:ptest}. The projectors act on disjoint systems. Thus \eqref{eq:union} gives
\begin{equation}
 q\coloneqq\Tr[\Pi_{\rm all}\xi]\geq1-\sum_i\eps_i,\qquad
 \Pi_{\rm all}\coloneqq\bigotimes_i\Pi_i .
 \label{eq:alltests}
\end{equation}
For $q>0$, project a purification of $\xi$ onto this subspace and normalize. The overlap with the original purification is $\sqrt q$, so \eqref{eq:fvg} and contractivity give
\begin{equation}
 \frac12\norm{\xi-\Pi_{\rm all}\xi\Pi_{\rm all}/q}_1\leq\sqrt{1-q}.
 \label{eq:testdist}
\end{equation}
Upon undoing the twistings, the normalized projection has the rank-one key state $\bigotimes_i\Phi_{M_i}$ tensored with a \emph{single, possibly correlated} shield state. Restoring the twistings gives a private state with $\prod_i M_i$ key values, as shown in Figure~\ref{fig:jointkey}. As $b\to\infty$, all $\eps_i$ tend to zero. The logarithms of the key dimensions add, proving \eqref{eq:keystrong}.
\end{proof}

The other ingredient is a lower bound independent of the shield dimensions. If $\Tr[\Pi\xi]\geq1-\eps$ for a test in \eqref{eq:ptest} with $0\leq\eps\leq1/2$, then
\begin{equation}
 \KD(\xi)\geq(1-2\eps)\log_2 M-2h_2(\eps).
 \label{eq:nearprivate}
\end{equation}
Appendix~\ref{app:privacy} proves this bound and deduces lower semicontinuity of $\KD$. See also \cite[Supplemental Material, Eqs.~(55)--(59)]{APS26} for the use of these properties in the presence of correlated catalysts.

\subsection{The capacity formula for secret key}\label{sec:keyformula}
Let us distinguish two experiments. In the first, Alice and Bob run a code using the channel $n$ times. They retain their shields and have a state $\xi_n$ just before measuring their keys. In the second, they are given many independent copies of $\xi_n$ and can perform LOCC to distill key. How does the security of the first experiment constrain the rate in the second? If the code is good, its privacy test succeeds with high probability. Thus \eqref{eq:nearprivate} gives a lower bound on $\KD(\xi_n)$ in terms of the key size of the code, irrespective of the size of its shields.

We will upper-bound this same quantity $\KD(\xi_n)$ by using Theorem~\ref{thm:sim} and Lemma~\ref{lem:keystrong}. This is why we can use a simulation that controls only the systems in the laboratories. We never have to reproduce Eve's channel environments or her copies of the public messages.

\Needspace{13\baselineskip}
\begin{theorem}[Two-way secret-key agreement]\label{thm:key}
Let $\N\colon A\to B$ be a finite-dimensional memoryless channel. For a state $\theta$ on $A$, let Alice retain $S$ and send $A$ of the purification \eqref{eq:canonical} through $\N$ to Bob, producing $\rho^\theta_{SB}$ in \eqref{eq:resource}. The secret-key agreement capacity \eqref{eq:pt} and the distillable key \eqref{eq:kd} satisfy
\begin{equation}
 \Pt(\N)=\sup_{\theta\in\cS(A)}\KD(S:B)_{\rho^\theta},
 \qquad \cS(A)\coloneqq\{\text{states on }A\}.
 \label{eq:keyformula}
\end{equation}
For any LOCC-assisted protocol starting in a product state with no shared key, with $n\geq1$ uses of $\N$, unconditional input marginals $\theta_1,\ldots,\theta_n$, and final state $\xi$ shared by Alice and Bob,
\begin{equation}
 \KD(\xi)\leq\KD\!\left(\bigotimes_{t=1}^n\rho^{\theta_t}\right)
 \leq n\KD(\rho^{\av}),\qquad
 \av\coloneqq\frac1n\sum_{t=1}^n\theta_t .
 \label{eq:keyproduct}
\end{equation}
\end{theorem}
\begin{proof}
For achievability, fix $\theta$ and let Alice prepare $n$ independent copies of the purification in \eqref{eq:canonical}. Sending the $A$ systems through $\N$ leaves Alice and Bob with $(\rho^\theta)^{\otimes n}$. Every rate achievable in \eqref{eq:kd} for $\rho^\theta$ is therefore achievable in \eqref{eq:pt}. Taking the supremum over $\theta$ gives the desired lower bound.

\emph{One transmission.}
Suppose that Alice holds $XA$ and Bob holds $Y$ in the state $\lambda_{XAY}$ of Lemma~\ref{lem:onestep}. As in \eqref{eq:out-true}, let $\theta=\lambda_A$ and $\omega_{XBY}=(\id_{XY}\otimes\N)(\lambda_{XAY})$. Alice and Bob run the simulation of Theorem~\ref{thm:sim} on $m$ independent copies of $\lambda$ using $m$ copies of $\rho^\theta$. Denote the joint output by $\widetilde\omega^{(m)}$ as in \eqref{eq:out-ext}. By \eqref{eq:contract-ext} and \eqref{eq:marg}, every output marginal on $X_i\widehat B_iY_i$ approaches $\omega_{XBY}$, uniformly in $i$. Thus, for every $\delta>0$, lower semicontinuity in \eqref{eq:lsc-key} gives the last inequality below for all sufficiently large $m$.
\begin{align}
 m\KD(\lambda\otimes\rho^\theta)
 &=\KD\!\left((\lambda\otimes\rho^\theta)^{\otimes m}\right)\label{eq:keygroup}\\
 &\geq\KD(X^m:\widehat B^mY^m)_{\widetilde\omega^{(m)}}\label{eq:keycost}\\
 &\geq\sum_{i=1}^m\KD(X_i:\widehat B_iY_i)_{\widetilde\omega^{(m)}}\label{eq:keymarg}\\
 &\geq m(\KD(\omega)-\delta).
 \label{eq:keycost2}
\end{align}
The grouping and preprocessing arguments following \eqref{eq:mon}--\eqref{eq:weak} apply to key distillation as well. They give weak additivity in \eqref{eq:keygroup} and LOCC monotonicity in \eqref{eq:keycost}. Lemma~\ref{lem:keystrong} gives \eqref{eq:keymarg} even though the $m$ outputs can be correlated. Dividing by $m$ and letting $\delta$ decrease to zero gives
\begin{equation}
 \KD(X:BY)_\omega\leq\KD(XAS:YB')_{\lambda_{XAY}\otimes\rho^\theta_{SB'}},
 \qquad B'\simeq B .
 \label{eq:keyreplace}
\end{equation}

\emph{An adaptive protocol.}
Now fix the $n$-use protocol in \eqref{eq:keyproduct}. Recall that $\lambda^{(t)}$ and $\omega^{(t)}$ are its states just before and after transmission $t$, respectively. We work backward from the last transmission. Include $\sigma_{>t}=\bigotimes_{j=t+1}^n\rho^{\theta_j}$ from \eqref{eq:reserve} in the memories of Alice and Bob. This leaves the input marginal $\theta_t$ unchanged. By \eqref{eq:keyreplace},
\begin{align}
 \KD(\omega^{(t)}\otimes\sigma_{>t})
 &\leq\KD(\lambda^{(t)}\otimes\rho^{\theta_t}\otimes\sigma_{>t})
 =\KD(\lambda^{(t)}\otimes\sigma_{>t-1}).
 \label{eq:keybackward}
\end{align}
For $t\geq2$, LOCC monotonicity bounds the last quantity from above by $\KD(\omega^{(t-1)}\otimes\sigma_{>t-1})$. Beginning with $\KD(\xi)\leq\KD(\omega^{(n)})$ and iterating gives
\begin{equation}
 \KD(\xi)\leq\KD(\lambda^{(1)}\otimes\sigma_{>0})=\KD(\sigma_{>0}).
 \label{eq:keybackward-end}
\end{equation}
For the equality, Alice and Bob can prepare $\lambda^{(1)}$ by LOCC from a product state, and they can also discard it.

\emph{A single input state.}
Why keep all of $\sigma_{>0}$ together? Strong superadditivity gives a \emph{lower} bound on its distillable key by the sum of the individual distillable keys. We need an upper bound. Starting from $L$ copies of $\rho^{\av}$, the parties prepare the flagged states in \eqref{eq:flag} and sort them as in Figure~\ref{fig:sorting}. For fixed $n$, they obtain $b_L=\lfloor L/n-L^{2/3}\rfloor$ complete copies of $\sigma_{>0}$ except with probability at most $L^{-1/3}$ by \eqref{eq:sort1}--\eqref{eq:sort2}. They distill jointly on success and output a fixed state on failure. For every achievable rate $R$ for $\sigma_{>0}$,
\begin{equation}
 \KD(\rho^{\av})\geq\lim_{L\to\infty}\frac{b_L}{L}R=\frac Rn .
 \label{eq:keysorted}
\end{equation}
Taking the supremum over $R$ and using \eqref{eq:keybackward-end} proves \eqref{eq:keyproduct}.

\emph{From a fixed code to the capacity.}
Apply \eqref{eq:keyproduct} before the final key measurements, with the shields retained. For a code satisfying \eqref{eq:keycriterion}, let $\eps_n$ be the trace distance there. Let $\Pi_n$ denote the privacy test in \eqref{eq:ptest} for the target $\gamma_n$. Since $\Tr[\Pi_n\gamma_n]=1$, the variational characterization of trace distance gives
\begin{equation}
 \Tr[\Pi_n\xi_n]\geq\Tr[\Pi_n\gamma_n]-\frac12\norm{\xi_n-\gamma_n}_1=1-\eps_n.
 \label{eq:keycode-test}
\end{equation}
For sufficiently large $n$, $\eps_n<1/2$. Applying \eqref{eq:nearprivate} to \eqref{eq:keycode-test}, dividing by $n$, and then using \eqref{eq:keyproduct} gives
\begin{equation}
 (1-2\eps_n)\frac{\log_2 M_n}{n}-\frac{2h_2(\eps_n)}n
 \leq\frac{\KD(\xi_n)}n\leq\sup_{\theta\in\cS(A)}\KD(\rho^\theta).
 \label{eq:keyend}
\end{equation}
Dividing by $1-2\eps_n$ and taking the limit inferior proves the converse.
\end{proof}

\subsection{Continuity of the secret-key capacity}\label{sec:positive}
Theorem~\ref{thm:key} already implies lower semicontinuity of $\Pt$. Indeed, \eqref{eq:keyformula} is a supremum of lower semicontinuous functions by \eqref{eq:lsc-key} and continuity of the channel output for each fixed input.

How can we rule out a large increase in the secret-key capacity when we change the channel slightly? Suppose Alice and Bob have access to $\N$. For any rate below $\Pt(\M)$, Theorem~\ref{thm:key} gives a pure input for which the output of $\M$ has distillable key above that rate. How can they prepare many copies of this output? The state conversion of Schmitt and Sutter \cite[Lemma~2.1]{SS26} lets them do so with the corresponding outputs of $\N$ and some ebits. If $\Qt(\N)>0$, they can generate these ebits by using $\N$ additional times. We now count these transmissions.

\Needspace{12\baselineskip}
\begin{corollary}[Continuity of the secret-key capacity at positive quantum capacity]\label{cor:keylocal}
Let $\N,\M\colon A\to B$ be finite-dimensional memoryless channels with normalized diamond distance $\eps<1/16$ as in \eqref{eq:diamond}. Let $\Qt$ and $\Pt$ be the capacities in \eqref{eq:q} and \eqref{eq:pt}. Suppose $\Qt(\N)>0$. With $d=\min\{|A|,|B|\}$ and binary entropy $h_2$ in \eqref{eq:binary},
\begin{equation}
 |\Pt(\M)-\Pt(\N)|\leq\frac{\Pt(\N)}{\Qt(\N)}b_d(\eps),\qquad
 b_d(\eps)\coloneqq4\sqrt\eps\log_2 d+4h_2(\sqrt\eps).
 \label{eq:localkey}
\end{equation}
Consequently, $\Pt$ is continuous at $\N$.
\end{corollary}

\begin{proof}
Fix an input state $\theta$. Let $\sigma$ and $\rho$ be the states in \eqref{eq:resource} for $\N$ and $\M$, respectively. By \eqref{eq:diamond}, $\delta\coloneqq\frac12\norm{\sigma-\rho}_1\leq\eps$. The LOCC state conversion lemma of Schmitt and Sutter \cite[Lemma~2.1 and Eq.~(51)]{SS26} gives LOCC channels $\mathcal L_n$ such that
\begin{align}
 \frac12\norm{\mathcal L_n(\sigma^{\otimes a_n}\otimes\Phi_{2^{k_n}})-
 \rho^{\otimes c_n}}_1&\longrightarrow0,\label{eq:convkey}\\
 a_n/n\to1,\qquad c_n/n&\to1,\qquad
 \limsup_{n\to\infty} k_n/n\leq b_d(\eps).
 \label{eq:convcounts}
\end{align}
More precisely, their lemma gives an ebit rate $\kappa_\delta$ defined in their Eq.~(9). Alternatively, the parties can ignore $\sigma$ and prepare $\rho$ by teleporting the smaller share at a rate of $\log_2 d$ ebits. Their Eq.~(51) bounds $\min\{\kappa_\delta,\log_2 d\}$ by $b_d(\delta)\leq b_d(\eps)$, with $b_d$ as in \eqref{eq:localkey}. For $\delta=0$, use the identity channel.

Fix $0<r<\Qt(\N)$ and $\eta>0$. Alice and Bob use $\N$ independently $a_n$ times to prepare $\sigma^{\otimes a_n}$. They then use $\N$ another
\begin{equation}
 t_n\coloneqq\left\lceil\frac{n(b_d(\eps)+\eta)}r\right\rceil
 \label{eq:extras}
\end{equation}
times to generate the ebits needed in \eqref{eq:convkey}. By \eqref{eq:q}, they can choose an achievable rate strictly above $r$. Hence for all large $n$ they can generate at least $t_n r\geq k_n$ ebits with vanishing error. They discard any surplus. They run the state conversion and then distill private states at an achievable rate $R$ for $\rho$. By contractivity and the triangle inequality, the final trace distance is at most the sum of the errors in entanglement generation, conversion, and key distillation. All three tend to zero.

We use $a_n+t_n$ transmissions to obtain the key that we would have distilled from $c_n$ copies of $\rho$. Since $a_n/n$ and $c_n/n$ tend to one by \eqref{eq:convcounts} and $t_n/n$ tends to $(b_d(\eps)+\eta)/r$ by \eqref{eq:extras}, we obtain
\begin{equation}
 \Pt(\N)\geq R\lim_{n\to\infty}\frac{c_n}{a_n+t_n}
 =\frac{R}{1+(b_d(\eps)+\eta)/r}.
 \label{eq:paykey}
\end{equation}
To obtain codes at every blocklength $L$, fix $\nu>0$, take $n=\lfloor L/(1+(b_d(\eps)+\eta)/r+\nu)\rfloor$, and send a fixed input on any unused calls. For all sufficiently large $L$, $a_n+t_n\leq L$, and $c_n/L$ tends to $1/(1+(b_d(\eps)+\eta)/r+\nu)$. Let $\nu$ decrease to zero. Taking $R$ up to $\KD(\rho)$, letting $\eta$ decrease to zero and $r$ increase to $\Qt(\N)$, and taking the supremum over $\theta$ gives
\begin{equation}
 \Pt(\M)\leq\left(1+\frac{b_d(\eps)}{\Qt(\N)}\right)\Pt(\N)
 \label{eq:upperlocal}
\end{equation}
by Theorem~\ref{thm:key}. These capacities are finite. One can simulate each transmission by teleporting the input and applying a local channel, and $\KD(\Phi_M)=\log_2 M$ \cite{HHHO09,MW16key}.

Write $b=b_d(\eps)$ and $Q=\Qt(\N)$. If $b<Q$, then $\Qt(\M)\geq Q-b>0$ by \eqref{eq:cont}. Interchanging the channels in \eqref{eq:upperlocal} gives
\begin{equation}
 \Pt(\N)\leq\left(1+\frac{b}{\Qt(\M)}\right)\Pt(\M)
 \leq\frac{Q}{Q-b}\Pt(\M).
 \label{eq:lowerlocal}
\end{equation}
Thus $\Pt(\M)\geq(1-b/Q)\Pt(\N)$. For $b\geq Q$, the same lower bound follows from nonnegativity. Together with \eqref{eq:upperlocal}, this proves \eqref{eq:localkey}.
\end{proof}

\subsection{Equivalence of the continuity questions for channels and states}\label{sec:keyequiv}
If $\Qt(\N)=0$, the preceding proof does not tell us how to supply the ebits in \eqref{eq:convkey}. Is $\Pt$ nevertheless continuous for every finite-dimensional channel? Das, B\"auml, and Horodecki noted in \cite[Open Problem~S7]{DBH26} that this question is equivalent to continuity of $\KD$ for all finite-dimensional bipartite states. We give a proof.

First suppose that $\KD$ is continuous. Fix input and output dimensions, and let $\rho^{\theta,\N}$ denote the state in \eqref{eq:resource} for the channel $\N$. As in the proof of Corollary~\ref{cor:continuity}, we compare the two channels on the same input. By Theorem~\ref{thm:key},
\begin{align}
 |\Pt(\N)-\Pt(\M)|
 &\leq\sup_{\theta\in\cS(A)}
 \left|\KD(\rho^{\theta,\N})-\KD(\rho^{\theta,\M})\right|.
 \label{eq:keycompare}
\end{align}
The trace distance between the two states is at most $\frac12\norm{\N-\M}_\diamond$ for every $\theta$. Uniform continuity of $\KD$ on the compact state space of $SB$ thus implies continuity of $\Pt$. Moreover, continuity of $\theta\mapsto\rho^{\theta,\N}$ would give a maximum in \eqref{eq:keyformula}.

For the converse, fix a state $\omega_{AB}$. We will construct a channel $\mathcal B^\omega$ that Alice and Bob can simulate with one copy of $\omega$ and from which they can recover one copy of $\omega$. Let $C\simeq A$, set $d_A=|A|$, and choose a maximally entangled basis of $CA$ with vectors
\begin{equation}
 \ket{\beta_j}_{CA}=(I_C\otimes U_j)\ket{\Phi_{d_A}}_{CA},
 \qquad 1\leq j\leq d_A^2,
 \label{eq:keybellbasis}
\end{equation}
where the $U_j$ are unitaries and $\ket{\Phi_{d_A}}$ is defined in \eqref{eq:phi}. For example, take all products of the generalized Pauli shift and phase operators. The channel $\mathcal B^\omega\colon C\to JB$ appends $\omega_{AB}$, measures $CA$ in this basis, and gives Bob the outcome $j$ in $J$ along with $B$. Thus, given $\omega_{AB}$, Alice can perform the measurement and send $j$ to Bob, simulating the channel by LOCC.

For recovery, Alice prepares $\ket{\Phi_{d_A}}_{A'C}$ and inputs $C$ to $\mathcal B^\omega$. To compute the conditional output, let $\ket v_A$ be any vector and identify $A'$ with $A$ in the indicated bases. Expanding the maximally entangled vectors gives
\begin{align}
 (I_{A'}\otimes\bra{\beta_j}_{CA})
 (\ket{\Phi_{d_A}}_{A'C}\otimes\ket v_A)
 &=\frac{1}{d_A}\sum_{x=1}^{d_A}\ket x_{A'}\bra x U_j^\dagger\ket v_A
 =\frac{1}{d_A}U_j^\dagger\ket v_{A'} .
 \label{eq:keybellidentity}
\end{align}
Applying this identity to the $A$ system of a purification of $\omega_{AB}$ and tracing out the purifying system gives the unnormalized conditional state
\begin{equation}
 \frac{1}{d_A^2}(U_j^\dagger\otimes I_B)\omega_{A'B}(U_j\otimes I_B).
 \label{eq:keybellrecover}
\end{equation}
Every outcome has probability $1/d_A^2$. Bob announces $j$, and Alice applies $U_j$ to $A'$. The resulting state is exactly $\omega_{A'B}$.

Simulating each channel use bounds the capacity from above by $\KD(\omega)$. Recovering one copy per use and distilling gives the reverse bound. Furthermore, for any two states $\omega$ and $\omega'$ on the same systems,
\begin{equation}
 \Pt(\mathcal B^\omega)=\KD(\omega),\qquad
 \frac12\norm{\mathcal B^\omega-\mathcal B^{\omega'}}_\diamond
 =\frac12\norm{\omega-\omega'}_1 .
 \label{eq:seizekey}
\end{equation}
For the upper bound on the diamond distance, fix an arbitrary input with a reference. In the two simulations, the only difference is the appended state, $\omega$ or $\omega'$. Contractivity thus gives the upper bound uniformly over all inputs. For the lower bound, choose the maximally entangled input above and apply the same recovery to both outputs. Contractivity gives the reverse inequality. Thus continuity of $\Pt$ for all finite-dimensional channels implies continuity of $\KD$ for all finite-dimensional states.

\section{Conclusion}\label{sec:conclusion}
For both quantum communication and secret-key agreement, Alice can repeat one pure-state preparation independently at every transmission. Alice and Bob can wait until the end to communicate classically and distill at any rate below capacity.

Why does simulating a single transmission across $m$ independent runs suffice for the converse? With exactly $m$ shared states, the simulation preserves the correlations of each output with its memories in the limit, by \eqref{eq:sim-rate} and \eqref{eq:contract-ext}. The joint error can still approach $1/2$ (Appendix~\ref{app:block}). Strong superadditivity lets us use all $m$ marginals simultaneously. For secret key, the essential observation is that the joint privacy test identifies a single private state even when the shields are correlated.

Continuity of $\ED$ gives uniform continuity of $\Qt$ directly. For $\Pt$, the conversion in \eqref{eq:convkey} uses ebits that the parties can generate whenever $\Qt(\N)>0$. Section~\ref{sec:keyequiv} relates the remaining continuity question to that for $\KD$.

Is the supremum in \eqref{eq:keyformula} always attained for input dimensions at least three? Is $\Pt$ continuous at channels with $\Qt=0$? It also remains to evaluate the two distillation rates in \eqref{eq:adc-value} and \eqref{eq:adkey} and to extend the simulation to energy-constrained infinite-dimensional channels.

\paragraph{Use of artificial intelligence.}
OpenAI's ChatGPT played a substantial role in the research reported
in this paper. In particular, in response to questions and suggestions
from the authors, ChatGPT devised the proofs of the main results of
this paper, including the simulation theorem (Theorem~\ref{thm:sim})
and the capacity formulas in Theorems~\ref{thm:main} and~\ref{thm:key}.
The development of these proofs involved an extended interaction
between the authors and ChatGPT, during which the authors suggested
approaches to the problems, questioned individual mathematical steps,
and sought simpler and more intuitive proofs. ChatGPT also assisted
with identifying relevant prior literature, preparing the figures,
drafting and revising the manuscript, and conducting multiple rounds
of internal mathematical and editorial review. The authors take full
responsibility for the contents of this paper.

\label{main-text-end}
\par\Needspace{10\baselineskip}
\renewcommand{\bibsection}{\pdfbookmark[1]{\refname}{references}\section*{\refname}}
\bibliographystyle{unsrtnat}
\bibliography{two-way-capacity-v8}
\clearpage
\appendix
\renewcommand{\ContentsFile}{atoc}
\begingroup
\small
\renewcommand{\contentsname}{Contents of the appendices}
\pdfbookmark[1]{Contents of the appendices}{appendix-contents}
\PrintContentsList
\endgroup

\section{Distillation from approximate target states}\label{app:hash}
Here we give the estimates for approximate maximally entangled states and approximate private states. In both cases we use the estimate for a single protocol to prove lower semicontinuity.

\subsection{Approximate maximally entangled states}
We justify the two facts used in Sections~\ref{sec:strong} and~\ref{sec:limit}. We first estimate the distillable entanglement of a state close to $\Phi_M$. We then use a fixed distillation protocol to deduce lower semicontinuity. Both arguments hold with either one-way or two-way classical communication.

\Needspace{6\baselineskip}
For a state $\omega_{UV}$, the von Neumann entropy, conditional entropy, and coherent information are defined as
\begin{align}
 H(U)_\omega&\coloneqq-\Tr[\omega_U\log_2\omega_U],\label{eq:entropy}\\
 H(U|V)_\omega&\coloneqq H(UV)_\omega-H(V)_\omega,\label{eq:cond}\\
 I(U\rangle V)_\omega&\coloneqq-H(U|V)_\omega.
 \label{eq:coh}
\end{align}
With $\ED^\to$ denoting distillation with classical messages only from Alice to Bob, the Devetak--Winter hashing inequality \cite[Theorem~3.1]{DW05}, \cite[Theorem~24.9.1]{Wilde17} gives
\begin{equation}
 \ED(U:V)_\omega\geq\ED^{\to}(U:V)_\omega\geq I(U\rangle V)_\omega .
 \label{eq:hash}
\end{equation}
For arbitrary states $\omega_{UV}$ and $\zeta_{UV}$ with $\frac12\norm{\omega-\zeta}_1\leq\eps\leq1$, the continuity bound for conditional entropy of Alicki and Fannes, in Winter's form \cite{AF04,Winter16}, gives
\begin{equation}
 \left|H(U|V)_\omega-H(U|V)_{\zeta}\right|
 \leq2\eps\log_2 |U|+g(\eps)
 \label{eq:afw}
\end{equation}
with $g$ as in \eqref{eq:binary}. Now take $|U|=|V|=M$ and $\zeta=\Phi_M$. Since $\Phi_M$ is pure and its $V$ marginal is maximally mixed, $H(U|V)_{\Phi_M}=-\log_2 M$. Substituting this value into \eqref{eq:afw} and using \eqref{eq:hash} gives
\begin{equation}
 \ED(\omega)\geq\ED^{\to}(\omega)
 \geq(1-2\eps)\log_2 M-g(\eps).
 \label{eq:nearbell}
\end{equation}

This estimate also relates the convention in \eqref{eq:ed} to the one in \cite[Eq.~(1)]{SS26}. Suppose that an LOCC channel acting on $b$ copies of $\omega$ produces a state within trace distance $\delta$ of $\Phi_M$. By \eqref{eq:mon}, \eqref{eq:weak}, and \eqref{eq:nearbell},
\begin{equation}
 (1-2\delta)\frac{\log_2 M}{b}
 \leq\ED(\omega)+\frac{g(\delta)}{b}.
 \label{eq:subsequence}
\end{equation}
If the infimum of the error over LOCC channels is at most $\delta$, we can first use \eqref{eq:subsequence} with $\delta+\nu$ for arbitrarily small $\nu>0$ and then let $\nu$ decrease to zero. Taking the limit superior in $b$ at fixed $\delta<1/2$ and then sending $\delta$ to zero bounds the resulting rate by \eqref{eq:ed}. Conversely, any rate achievable in \eqref{eq:ed} is achievable at every fixed positive error for all sufficiently large blocklengths, up to arbitrarily small rate loss. Thus, using either a limit superior or a limit inferior in the blocklength gives precisely \eqref{eq:ed} in the vanishing-error limit.

To prove \eqref{eq:lsc}, let $E$ denote either $\ED$ or $\ED^{\to}$, and allow the corresponding class of distillation protocols. Suppose $E(\omega)>0$, since otherwise \eqref{eq:lsc} follows from nonnegativity. Fix $0<R<E(\omega)$. By \eqref{eq:ed}, there is a finite blocklength $b$, a distillation channel $\cD_b$, and an integer $\ell$ such that, for some $0<\eps<1/4$,
\begin{equation}
 \frac12\norm{\cD_b(\omega^{\otimes b})-\Phi_{2^\ell}}_1\leq\eps,
 \qquad
 \frac{(1-4\eps)\ell-g(2\eps)}{b}>R .
 \label{eq:pickb}
\end{equation}
Indeed, take an achievable rate strictly larger than $R$, choose $\eps$ small enough that the factor $1-4\eps$ preserves this strict inequality, and then take $b$ sufficiently large.

For every $\omega'$ with $\frac12\norm{\omega-\omega'}_1\leq\eps/b$, contractivity and a telescoping sum replacing one factor at a time give
\begin{align}
 \frac12\norm{\cD_b((\omega')^{\otimes b})-\Phi_{2^\ell}}_1
 &\leq\frac12\norm{(\omega')^{\otimes b}-\omega^{\otimes b}}_1+\eps\label{eq:pert1}\\
 &\leq \frac b2\norm{\omega'-\omega}_1+\eps\leq2\eps.
 \label{eq:pert2}
\end{align}
By grouping copies as in \eqref{eq:weak}, LOCC monotonicity in the allowed class, and \eqref{eq:nearbell},
\begin{align}
 b E(\omega')&\geq E(\cD_b((\omega')^{\otimes b}))\label{eq:lsc1}\\
 &\geq(1-4\eps)\ell-g(2\eps)>bR.
 \label{eq:lsc2}
\end{align}
Since $R$ can be arbitrarily close to $E(\omega)$, this proves \eqref{eq:lsc}. This is the operational argument behind lower semicontinuity in \cite{Kretschmann07} and the regularized coherent-information characterizations in \cite[Theorems~3.4 and~4.2]{DW05}.

\subsection{A privacy test and an achievable key rate}\label{app:privacy}
We now prove \eqref{eq:nearprivate} and lower semicontinuity for key. The estimate must be independent of the shield dimensions, which can grow with the blocklength. For related bounds on approximate private states, see \cite{MW16key,WTB17,SW25key}. The following argument applies even if only the probability of passing the privacy test is known.

Let $\xi$ be a state on $K_AK_B S_A S_B$ and give Eve the entire purifying system $E$. Every actual extension, including all public messages and channel environments, can be obtained by a channel on $E$. Measure the two key registers in the basis of \eqref{eq:twist}, with outcomes $X$ and $Y$. The Devetak--Winter bound \cite[Theorem~2.1]{DW05} gives
\begin{equation}
 \KD(\xi)\geq I(X;Y)-I(X;E)= H(X|E)-H(X|Y).
 \label{eq:dkdw}
\end{equation}
This rate requires only forward public communication and is achievable in the private-state formulation by \cite[Theorem~5]{HHHO09}. The shields stay in the laboratories. We will bound Eve's uncertainty from below and Bob's uncertainty from above.

Let $\mathcal Z$ dephase $K_A$ in the measurement basis and act as the identity elsewhere. We first recall the identity \cite[Eq.~(40) of the preprint]{CML16}
\begin{equation}
 H(X|E)=H(\mathcal Z(\xi))-H(\xi)=D(\xi\Vert\mathcal Z(\xi)),
 \label{eq:coherence}
\end{equation}
where $H(\omega)\coloneqq-\Tr[\omega\log_2\omega]$ and the Umegaki relative entropy is $D(\alpha\Vert\beta)\coloneqq\Tr[\alpha(\log_2\alpha-\log_2\beta)]$ on nested supports $\supp\alpha\subseteq\supp\beta$, and $+\infty$ otherwise. To check the first equality, postpone Bob's measurement, which leaves $XE$ unchanged. Conditioned on $X=x$, the systems $K_B S_A S_B E$ are in a pure state. Thus the entropy of $E$ conditioned on this outcome equals the entropy of $K_B S_A S_B$ for the same outcome. Adding $H(X)$ after averaging gives $H(XE)=H(\mathcal Z(\xi))$. Also $H(E)=H(\xi)$. For the second equality, the logarithm of $\mathcal Z(\xi)$ is block diagonal on its support. Hence
\begin{equation}
 \Tr[\xi\log_2\mathcal Z(\xi)]
 =\Tr[\mathcal Z(\xi)\log_2\mathcal Z(\xi)].
 \label{eq:pinchtrace}
\end{equation}
The support inclusion follows because a vector in the kernel of the dephased state has every projected component in the kernel of $\xi$.

For the test $\Pi$ from \eqref{eq:ptest}, let $P_{\rm agree}=\sum_x\proj{x,x}_{K_AK_B}\otimes I_{S_A S_B}$. Expanding $\Phi_M$ in \eqref{eq:phi} shows that $\Pi\leq P_{\rm agree}$ and $\mathcal Z(\Pi)=P_{\rm agree}/M$. Write
\begin{equation}
 q=\Tr[\Pi\xi]\geq1-\eps,\qquad
 u=\Tr[\Pi\mathcal Z(\xi)]=\frac1M\Tr[P_{\rm agree}\xi]\leq\frac1M.
 \label{eq:testnumbers}
\end{equation}
Apply the binary measurement $(\Pi,I-\Pi)$ to both arguments of the relative entropy in \eqref{eq:coherence}. By data processing \cite{Wilde17},
\begin{align}
 H(X|E)&\geq -h_2(q)-q\log_2 u-(1-q)\log_2(1-u)\label{eq:binprivacy}\\
 &\geq(1-\eps)\log_2 M-h_2(\eps).
 \label{eq:privacyentropy}
\end{align}
Here $h_2$ is given in \eqref{eq:binary}, and $\eps\leq1/2$. Since $\Pi\leq P_{\rm agree}$, $\Prob\{X\neq Y\}\leq\eps$. Fano's inequality gives
\begin{equation}
 H(X|Y)\leq h_2(\eps)+\eps\log_2 M .
 \label{eq:privacyfano}
\end{equation}
Substituting \eqref{eq:privacyentropy} and \eqref{eq:privacyfano} into \eqref{eq:dkdw} proves \eqref{eq:nearprivate}. The projection in this argument is used only to compare two relative entropies.

For lower semicontinuity, suppose $0<R<\KD(\omega)$. Choose a rate strictly between $R$ and $\KD(\omega)$. By \eqref{eq:keycriterion}--\eqref{eq:kd}, we can fix a blocklength $b$ and an LOCC distillation protocol whose output is within trace distance $\eps<1/4$ of a private state with $M$ key values, such that
\begin{equation}
 (1-4\eps)\log_2 M-2h_2(2\eps)>bR .
 \label{eq:finitekey}
\end{equation}
We may take $\eps>0$. For $\frac12\norm{\omega'-\omega}_1\leq\eps/b$, the same protocol on $(\omega')^{\otimes b}$ has error at most $2\eps$ by \eqref{eq:pert1}--\eqref{eq:pert2}. The corresponding test then accepts with probability at least $1-2\eps$. Applying weak additivity, LOCC monotonicity, and \eqref{eq:nearprivate} gives
\begin{equation}
 b\KD(\omega')\geq (1-4\eps)\log_2 M-2h_2(2\eps)>bR.
 \label{eq:lsc-key}
\end{equation}
As $R$ can approach $\KD(\omega)$ from below, this proves the claim. At zero key the claim follows from nonnegativity. Every step works as well for distillation with only forward public communication.

\subsection{Retaining the shields before measuring the keys}\label{app:coherent-key}
We verify both directions of the equivalence in Section~\ref{sec:private} \cite{HHHO09,WTB17}. First consider the conversion of an approximate private state into a classical secret key. Write $\gamma$ for the private state in \eqref{eq:private}. If a state $\xi$ is within trace distance $\eps$ of $\gamma$, purify the actual state, including Eve and the public transcript. By Uhlmann's theorem and \eqref{eq:fvg}, a purification of $\gamma$ is within trace distance $\sqrt{2\eps-\eps^2}$ of this purification, enlarging the purifying system if necessary. Measuring the keys and discarding the shields preserves this bound by contractivity, with some ideal state for Eve. For an ideal key paired with Eve's actual marginal, the triangle inequality gives a bound of $2\sqrt{2\eps-\eps^2}$.

We now prove the direction needed for the converse. Suppose a protocol produces classical keys that are correct and secret up to vanishing error. Alice and Bob can retain the local environments of their operations, including coherent copies of their measurement outcomes. They still send each public message through a classical channel, with a copy to Eve. The sender keeps an untouched local copy of every public message. An isometric description copies the basis label to this record, the receiver, and Eve. Tracing out Eve's copy dephases the label and gives precisely the classical communication step on the two laboratories. The sender's record likewise makes the message classical for Eve. The parties can control subsequent operations on their local records. Keeping these records leaves the statistics of the keys and Eve's conditional states unchanged.

The parties purify their own local ancillas in their laboratories. Eve holds the purification of a supplied distillation state or the environments of the channel uses. Include her copies of all public messages in her system $E$. Immediately before measuring the final keys, write the pure state as
\begin{equation}
 \ket{\Omega}=\sum_{x,y=1}^M\sqrt{p_{xy}}\,\ket{x,y}_{K_AK_B}
                 \ket{v_{xy}}_{S_A S_B E}.
 \label{eq:beforekey}
\end{equation}
Here $S_A S_B$ comprises all remaining systems in the laboratories. Write $\omega_E^{xy}$ for the reduced state of $\ket{v_{xy}}$ on $E$, choosing a unit vector arbitrarily if $p_{xy}=0$. Suppose the measured state $\omega_{XYE}$ is within trace distance $\delta$ of $\kappa_{XYE}=M^{-1}\sum_x\proj{x,x}_{XY}\otimes\sigma_E$. Choose a purification $\ket z_{S_A S_B E}$ of $\sigma_E$, enlarging the shield if needed. For every $x$, Uhlmann's theorem gives a unitary $W_{xx}$ on the shield such that
\begin{equation}
 \bra{v_{xx}}(W_{xx}\otimes I_E)\ket z=\sqrt{F(\omega_E^{xx},\sigma_E)} .
 \label{eq:keyblock}
\end{equation}
Use these unitaries in \eqref{eq:keypur} and denote the resulting vector by $\ket{\Gamma}$. Orthogonality of the classical labels and the block diagonal form of the measured states give
\begin{align}
 \braket{\Omega}{\Gamma}
 &=\sum_x\sqrt{p_{xx}/M}\sqrt{F(\omega_E^{xx},\sigma_E)}
 =\sqrt{F(\omega_{XYE},\kappa_{XYE})}\geq1-\delta .
 \label{eq:keyoverlap}
\end{align}
The last inequality follows from \eqref{eq:fvg}. Tracing out $E$, the actual output before measurement is thus within trace distance $\sqrt{2\delta-\delta^2}$ of a private state with $M$ key values. The unitaries in \eqref{eq:keyblock} identify the target in the proof. No joint operation on the shield is required of the parties.

\Needspace{10\baselineskip}
\section{Individual and joint simulation errors}\label{app:block}
Could a better choice of the LOCC channel in \eqref{eq:sim} make the joint error vanish? Theorem~\ref{thm:sim} guarantees vanishing error on every pair, but for the channel below even the optimal joint error tends to $1/2$.

Label the qutrit basis by $0,1,2$ and set $P\coloneqq\proj0+\proj1$ and $P^\perp\coloneqq\proj2$. Consider the channel that measures these two subspaces and forgets the outcome. For $\theta=I/3$, the resource and the target pair in \eqref{eq:sim}--\eqref{eq:marg} coincide up to relabeling. Indeed, with $\Phi_2$ in \eqref{eq:phi} supported on levels $0,1$,
\begin{equation}
 \N(X)\coloneqq PXP+P^\perp X P^\perp,\qquad
 \rho\coloneqq(\id\otimes\N)(\Phi_3)=\tfrac23\Phi_2+\tfrac13\proj{22}.
 \label{eq:sector-pair}
\end{equation}
The projection preserves coherence within the qubit subspace. Let $\eps_m$ be the infimum of $\frac12\norm{\Omega^{(m)}-\rho^{\otimes m}}_1$ in \eqref{eq:simtest} using exactly $m$ copies of $\rho$.

Measure each reference with $\{P,P^\perp\}$ and test the corresponding pair for $\Phi_2$ or $\proj{22}$, respectively. The target passes with certainty. This test is only for the converse. Since the references are untouched, we can measure their subspaces before the simulation. Independently, the resource in \eqref{eq:sector-pair} is already a mixture over orthogonal subspaces. Thus the numbers $L$ and $K$ of Bell pairs required and available, respectively, are independent binomial random variables with parameters $m$ and $2/3$.

Fix both strings of outcomes, with $K=k$ and $L=l$. Initially the Schmidt rank across the cut separating Bob from all other systems is $2^k$. Each product Kraus operator of the LOCC simulation, including local discarding, maps a sum of $2^k$ product vectors to at most that many terms~\cite{CLMOW14}. Thus each normalized vector $\ket v$ in the resulting output decomposition has Schmidt rank at most $2^k$. Let $Q$ project onto the support of its reference marginal. For the conditional target $\ket\varphi$, maximally entangled of rank $2^l$, we have
\begin{equation}
 |\braket{v}{\varphi}|^2=|\bra v(Q\otimes I)\ket\varphi|^2
 \leq\bra\varphi(Q\otimes I)\ket\varphi
 \leq 2^{-l}\Tr[Q]\leq 2^{k-l},
 \label{eq:rank2}
\end{equation}
by Cauchy--Schwarz and the largest eigenvalue of the target reference marginal.

On $L-K\geq a$ for $a>0$, the test therefore fails with probability at least $1-2^{-a}$. Conversely, Alice measures the input and her resource shares with $\{P,P^\perp\}$. When $K\geq L$, she can teleport all $L$ qubits and have Bob prepare $\ket2$ elsewhere. This gives the exact conditional target. Comparing test probabilities and using convexity of trace distance, respectively, gives
\begin{equation}
 (1-2^{-a})\Prob\{L-K\geq a\}\leq\eps_m\leq\Prob\{L>K\}.
 \label{eq:blockgap}
\end{equation}
The difference $L-K$ is a sum of $m$ independent, identically distributed terms, each of mean zero and variance $2(2/3)(1/3)=4/9$. Taking $a=m^{1/4}$ gives $a/\sqrt m\to0$, so both bounds in \eqref{eq:blockgap} tend to $1/2$ by the central limit theorem.

\section{Input constraints and channel symmetries}\label{sec:examples}
Theorems~\ref{thm:main} and~\ref{thm:key} both identify the input state for the converse. As a result, the same reasoning handles average input constraints, concavity, and symmetries for the two capacities. Set
\begin{equation}
 k_\N(\theta)\coloneqq\KD(S:B)_{\rho^\theta},
 \label{eq:keyobjective}
\end{equation}
where $\rho^\theta$ is given in \eqref{eq:resource}. We will also see why the supremum in \eqref{eq:keyformula} is attained when $|A|=2$.

\subsection{Average input constraints and concavity}\label{sec:cost}
Suppose that a positive semidefinite operator $G$ assigns a cost to the input, so that the expected cost of sending a state $\theta$ is $\Tr[G\theta]$. A natural constraint for an adaptive protocol is to average this cost over the transmissions and all the classical records \cite{DSW18}. For a real number $P$ at least as large as the smallest eigenvalue of $G$, let $\Qt(\N,G,P)$ denote the capacity with the additional requirement
\begin{equation}
 \frac1n\sum_{t=1}^n\Tr[G\theta_t]=\Tr[G\av]\leq P
 \label{eq:cost}
\end{equation}
for each code. Then
\begin{equation}
 \Qt(\N,G,P)=
 \max_{\substack{\theta\in\cS(A)\\\Tr[G\theta]\leq P}} f_\N(\theta).
 \label{eq:costformula}
\end{equation}
Indeed, the state $\av$ in \eqref{eq:code2} satisfies \eqref{eq:cost}, and independent preparations of every feasible state obey the same constraint. The feasible set is compact. Theorem~\ref{thm:key} gives the corresponding formula for the constrained secret-key agreement capacity, since the same average input occurs in \eqref{eq:keyproduct},
\begin{equation}
 \Pt(\N,G,P)=\sup_{\substack{\theta\in\cS(A)\\\Tr[G\theta]\leq P}} k_\N(\theta).
 \label{eq:costkey}
\end{equation}

For an ensemble of input states $(p_j,\theta_j)_{j=1}^h$, the function $f_\N$ in \eqref{eq:f} satisfies
\begin{equation}
 f_\N\!\left(\sum_{j=1}^h p_j\theta_j\right)
 \geq\sum_{j=1}^h p_j f_\N(\theta_j).
 \label{eq:concave}
\end{equation}
The same holds with $k_\N$ replacing $f_\N$. To prove both assertions for arbitrary real probabilities, let $F$ be $\ED$ or $\KD$ and put $\bar\nu=\sum_j p_j\theta_j$. Alice can obtain the flagged ensemble with weights $p_j$ by the isometry and measurement in \eqref{eq:anyensemble}. Omit labels with zero probability. Given $L$ copies, the parties keep $b_{j,L}=\lfloor Lp_j-L^{2/3}\rfloor$ pairs of each type $j$ for sufficiently large $L$. As in \eqref{eq:sort1}--\eqref{eq:sort2}, the probability of a shortage is at most $\sum_j Lp_j/L^{4/3}=L^{-1/3}$. For each $j$ they distill separately at any achievable rate $R_j$ for $\rho^{\theta_j}$. On success the groups are independent and the errors add by a telescoping argument. On failure they output a fixed state. Products of private states are private states, so
\begin{align}
 F(\rho^{\bar\nu})&\geq\lim_{L\to\infty}\sum_j\frac{b_{j,L}}L R_j
 =\sum_j p_j R_j,\label{eq:conc1}\\
 F(\rho^{\bar\nu})&\geq\sum_j p_j F(\rho^{\theta_j}).\label{eq:conc2}
\end{align}
The second line follows by taking each rate arbitrarily close to its supremum. This argument requires no continuity of $\KD$. The concavity concerns the input marginal whose \emph{purification} is sent through the channel.

\paragraph{Attainment for qubit inputs.}
Concavity gives more information about $k_\N$ than is apparent from its definition. First, in every dimension,
\[
 0\leq k_\N(\theta)\leq\KD(S:A)_{\psi^\theta}\leq H(\theta).
\]
Indeed, applying $\N$ to the second share of $\psi^\theta$ is a local operation for the cut $S:A$. Distillable key is at most squashed entanglement \cite[Theorem~3 of the preprint]{MW16key}. For a pure state, every extension is a product with the extending system. Thus half the conditional mutual information equals half the mutual information, which is $H(\theta)$.

To see continuity at a full-rank $\theta$, let $\lambda>0$ be its smallest eigenvalue. For a nearby state $\theta'$, put $t=2\norm{\theta'-\theta}_1/\lambda<1$. Then both states are at least $(\lambda/2)I$, and $-t(\lambda/2)I\leq\theta'-\theta\leq t(\lambda/2)I$. It follows that $\theta'\geq(1-t)\theta$ and $\theta\geq(1-t)\theta'$. If $t>0$, the difference in each inequality divided by $t$ is a state. By concavity and nonnegativity,
\[
 k_\N(\theta')\geq(1-t)k_\N(\theta),\qquad
 k_\N(\theta)\geq(1-t)k_\N(\theta').
\]
Thus $|k_\N(\theta')-k_\N(\theta)|\leq t\log_2|A|$. At a pure state continuity follows from the entropy upper bound, which vanishes there. When $|A|=2$, every state is full rank or pure. Compactness now gives a maximum in both \eqref{eq:keyformula} and \eqref{eq:costkey}.

\paragraph{Comparison with the Choi state.}
An immediate consequence of concavity is a quantitative version of the positivity criterion in Section~\ref{sec:intro}. Set $a\coloneqq |A|$, $\tau_A\coloneqq I_A/a$, and let $J_\N\coloneqq\rho^\tau_{SB}$ denote the normalized Choi state. Then
\begin{equation}
 \ED(J_\N)\leq\Qt(\N)\leq a\ED(J_\N),\qquad \KD(J_\N)\leq\Pt(\N)\leq a\KD(J_\N).
 \label{eq:choi}
\end{equation}
The lower bounds follow by choosing $\theta=\tau$. For the upper bounds, suppose that $a>1$ and take any input state $\theta$. Since $0\leq\theta\leq I_A$, the operator $(I_A-\theta)/(a-1)$ is a state. Consequently,
\begin{align}
 \tau_A&=\frac1a\theta+\left(1-\frac1a\right)\frac{I_A-\theta}{a-1},\label{eq:decomp}\\
 F(J_\N)&\geq\frac1a F(\rho^\theta),
 \label{eq:choi-proof}
\end{align}
where we used \eqref{eq:conc2} and nonnegativity. Take the supremum over $\theta$. For $a=1$, all terms in \eqref{eq:choi} vanish. See \cite{DBH26} for the corresponding qualitative criteria.

\subsection{Using a symmetry of the channel}\label{sec:sym}
The concavity in \eqref{eq:concave} lets us average input states over symmetries without decreasing the objective. Suppose that there are unitaries $U$ and $V$ on $A$ and $B$, respectively, such that $\N(UXU^\dagger)=V\N(X)V^\dagger$ for all operators $X$ on $A$. Then
\begin{equation}
 f_\N(U\theta U^\dagger)=f_\N(\theta).
 \label{eq:invariance}
\end{equation}
Indeed, $(I_S\otimes U)\ket{\psi^\theta}_{SA}$ purifies $U\theta U^\dagger$. After the channel acts, the output is related to $\rho^\theta$ by the local unitary $V$ on Bob's system. Changing the purification on Alice's side leaves both $\ED$ and $\KD$ invariant, so \eqref{eq:invariance} also holds for $k_\N$. It follows that whenever a finite convex combination of such conjugations maps every input to the maximally mixed state $\tau_A$, $\tau_A$ is optimal in both \eqref{eq:main} and \eqref{eq:keyformula}. In general the lower bound on $\Qt$ in \eqref{eq:choi} can be strict \cite[Proposition~S15(a)]{DBH26}. For the channels with this symmetry, it is an equality. This recovers the formula in terms of the normalized Choi state for qubit Pauli channels \cite{BDSW96}.

For a channel with less symmetry, averaging can still leave a small optimization. Consider the qubit amplitude-damping channel $\cA_p$, with $0\leq p\leq1$, defined by
\begin{align}
 \cA_p(X)&\coloneqq K_0XK_0^\dagger+K_1XK_1^\dagger,\label{eq:adc}\\
 K_0&\coloneqq\proj0+\sqrt{1-p}\proj1,\qquad K_1\coloneqq\sqrt p\ket0\bra1 .
 \label{eq:kraus}
\end{align}
Pirandola reduced the two-way assisted quantum capacity of this channel to distillation of identical two-qubit states, including under an average excitation constraint \cite[Section~VI.A, Eqs.~(45)--(46), and Appendix~I]{Pir26b}. We recover this formula and obtain the corresponding secret-key formula by the same symmetry argument.

Conjugating $K_0$ and $K_1$ by $Z\coloneqq\proj0-\proj1$ leaves $K_0$ unchanged and negates $K_1$. Thus \eqref{eq:invariance} holds with $U=V=Z$. Averaging $\theta$ and $Z\theta Z$ gives $\tau_u\coloneqq(1-u)\proj0+u\proj1$, where $u=\bra1\theta\ket1$. This preserves the cost for $G=\proj1$. By concavity it suffices to purify $\tau_u$ as $\sqrt{1-u}\ket{00}+\sqrt u\ket{11}$. Applying $I\otimes K_0$ and $I\otimes K_1$ gives the unnormalized vectors $\ket{v_u}\coloneqq\sqrt{1-u}\ket{00}+\sqrt{(1-p)u}\ket{11}$ and $\sqrt{pu}\ket{10}$, respectively. By \eqref{eq:costformula} and \eqref{eq:costkey}, for $0\leq P\leq1$,
\begin{align}
 \Qt(\cA_p,\proj1,P)&=\max_{0\leq u\leq P}
 \ED\!\left(\proj{v_u}+pu\proj{10}\right),\label{eq:adc-value}\\
 \Pt(\cA_p,\proj1,P)&=\max_{0\leq u\leq P}
 \KD\!\left(\proj{v_u}+pu\proj{10}\right).
 \label{eq:adkey}
\end{align}
Taking $P=1$ removes the constraint. The continuity and concavity in $u$ of the objective in \eqref{eq:adc-value} were also established in \cite[Appendix~I.4]{Pir26b}. The LOCC distillation rates remain to be evaluated in general. For upper bounds, see \cite{Pir26b,Pir26c}. Equation~(48) of \cite{Pir26b} concerns distillation under separable operations and under operations that completely preserve positivity under partial transpose.

\paragraph{Which shared state suffices for one transmission?}
The probe in \cite[Eq.~(45)]{Pir26b} gives $\rho^{\tau_u}$ in our notation. How does this state compare with $\rho^\theta$ in Lemma~\ref{lem:onestep}? Let Alice hold $XA$ and Bob hold $Y$ in a state $\lambda_{XAY}$ with $\lambda_A=\theta$. Set $\omega_{XBY}=(\id_{XY}\otimes\cA_p)(\lambda_{XAY})$. For $F$ equal to $\ED$ or $\KD$,
\begin{equation}
 F(X:BY)_\omega
 \leq F(XAS:YB')_{\lambda\otimes\rho^\theta}
 \leq F(XAS:YB')_{\lambda\otimes\rho^{\tau_u}}.
 \label{eq:adcompare}
\end{equation}
The first inequality is \eqref{eq:one} or \eqref{eq:keyreplace}. For the second, apply the preparation procedure leading to \eqref{eq:anyensemble} with equal probabilities and the vectors $\ket{\psi^\theta}$ and $(I\otimes Z)\ket{\psi^\theta}$. Their average marginal on $A$ is $\tau_u$. Starting from $\rho^{\tau_u}_{SB'}$, Alice can thus obtain a flag identifying the two possible states on $SB'$. By the covariance under $Z$, these are $\rho^\theta$ and $(I\otimes Z)\rho^\theta(I\otimes Z)$. She sends the flag to Bob, who applies $Z$ in the second case. This LOCC conversion leaves $\lambda$ untouched, so LOCC monotonicity gives the second inequality.

The second inequality can be strict. For $p=0$, trivial memories, and $\theta=\proj+$ with $\ket+=(\ket0+\ket1)/\sqrt2$, $\rho^\theta$ is a product state and $\rho^{\tau_u}$ is a Bell pair.

\section{Parallel channels and forward assistance}\label{app:further}
Here we examine two features of the converse. We can change the channel between transmissions. We can also restrict the direction of classical communication, since the simulation in Theorem~\ref{thm:sim} uses only messages from Alice to Bob.

\subsection{Two different channels in parallel}\label{sec:parallel}
The proof of \eqref{eq:product-bound} did not require the channels in the different transmissions to be identical. This observation permits us to separate the input preparations for two different channels without separating the distillation protocols.

Let $\M\colon C\to D$ be a second channel. Use the notation $\rho^{\theta,\N}$ and $\rho^{\nu,\M}$ for the states in \eqref{eq:resource} corresponding to $\theta\in\cS(A)$ and $\nu\in\cS(C)$, respectively. Then
\begin{equation}
 \Qt(\N\otimes\M)=\max_{\theta,\nu}
 \ED\!\left(\rho^{\theta,\N}\otimes\rho^{\nu,\M}\right).
 \label{eq:product}
\end{equation}
To prove the upper bound, take a pure state $\psi_{RAC}$ attaining the maximum in \eqref{eq:intro} for $\N\otimes\M$. Alice can send $A$ through $\N$ and then $C$ through $\M$. The second input marginal is still $\psi_C$ because the first channel is trace preserving. The two-use argument \eqref{eq:twoa}--\eqref{eq:twoe}, with $\theta_1=\psi_A$ for $\N$ and $\theta_2=\psi_C$ for $\M$, bounds the distillable entanglement of the output by the right side of \eqref{eq:product}. For the reverse bound, use the two purifications independently and distill jointly. The same reasoning, starting from an arbitrary $\psi_{RAC}$ and then taking the supremum, gives
\begin{equation}
 \Pt(\N\otimes\M)=\sup_{\theta,\nu}
 \KD\!\left(\rho^{\theta,\N}\otimes\rho^{\nu,\M}\right).
 \label{eq:productkey}
\end{equation}
Indeed, use the one-transmission inequality \eqref{eq:keyreplace} for $\M$ and then for $\N$, retaining the resource for $\M$ in the second application. Any advantage of using these channels together is accounted for by joint distillation of their output states.

\subsection{Forward classical communication}\label{sec:forward}
In the simulation of Figure~\ref{fig:circuit}, every message goes from Alice to Bob. This gives a second application of the same proof. Let $\ED^{\to}$ denote distillable entanglement with only forward classical communication, and let $Q$ and $Q_\to$ denote unassisted and forward-assisted quantum capacity, respectively. Then
\begin{equation}
 Q(\N)=Q_\to(\N)=
 \max_{\theta\in\cS(A)}\ED^{\to}(S:B)_{\rho^\theta}.
 \label{eq:forward}
\end{equation}
The first equality is the forward-assistance theorem \cite{BKN00,DW05}. For the second equality, restrict the protocols in \eqref{eq:ed} and \eqref{eq:q} to forward classical communication. The proof of Lemma~\ref{lem:strong} uses independent distillation protocols in the allowed class. The hashing inequality in Appendix~\ref{app:hash} uses only forward classical communication. Theorem~\ref{thm:sim}, the local preparation of the flag in \eqref{eq:flag}, and the sorting in \eqref{eq:sort1}--\eqref{eq:sort3} all obey this restriction. Consequently, the proof through \eqref{eq:code2} applies with $\ED^{\to}$ in place of $\ED$. The reverse inequality follows by forward distillation and teleportation. The quantity $\ED^\to$ in \eqref{eq:forward} allows joint processing of arbitrarily many copies. Attainment follows from continuity of $\ED^\to$ \cite[Corollary~17]{BJ14}, for which we give an independent proof in Section~\ref{app:forward}. See also \cite{SW25} for bounds on one-way assisted entanglement distillation from channels.

\subsection{Continuity for forward distillation}\label{app:forward}
Here we justify attainment in \eqref{eq:forward}. Uniform continuity of one-way distillable entanglement was stated in \cite[Corollary~17]{BJ14}. We give an independent proof. The key step is to arrange for Alice's marginal states to agree before comparing protocols. We can then replace one pair at a time and apply a continuity bound involving the dimension of just one of Bob's systems, regardless of the size of Alice's joint operation.

\subsubsection{States with the same marginal at Alice}
First suppose that $\alpha_{AB}$ and $\beta_{AB}$ satisfy $\alpha_A=\beta_A$ and $\frac12\norm{\alpha-\beta}_1\leq u\leq1$. We show that
\begin{equation}
 \left|\ED^\to(\alpha)-\ED^\to(\beta)\right|
 \leq 4u\log_2|B|+2g(u),
 \label{eq:same-side}
\end{equation}
with $g$ as in \eqref{eq:binary}. We use the Devetak--Winter formula for one-way distillable entanglement \cite[Theorem~3.4]{DW05}. Given $b$ copies, Alice applies a quantum instrument $(\mathcal V_x)_x$ to $A^b$, retaining a quantum system $U$ and communicating the classical outcome $X$ to Bob. Each map $\mathcal V_x$ is completely positive, and their sum is trace preserving. With the identity on $B^b$ implicit, the formula reads
\begin{align}
 \mathcal V(Z)&\coloneqq\sum_x\mathcal V_x(Z)\otimes\proj x_X,\label{eq:instrument}\\
 \ED^\to(\alpha)&=\lim_{b\to\infty}\frac1b\sup_{\mathcal V}
 I(U\rangle B^bX)_{\mathcal V(\alpha^{\otimes b})}.
 \label{eq:dw-forward}
\end{align}
The quantity in \eqref{eq:dw-forward} is the average coherent information conditioned on the outcome $X$.

Fix one instrument. For $0\leq i\leq b$, set
\begin{equation}
 \omega^{(i)}_{UB^bX}
 \coloneqq\mathcal V\!\left(\beta^{\otimes i}\otimes\alpha^{\otimes(b-i)}\right).
 \label{eq:fhybrid}
\end{equation}
The states $\omega^{(i-1)}$ and $\omega^{(i)}$ are within trace distance $u$ by contractivity. More importantly, tracing out $B_i$ makes them identical. Indeed, we can take this trace before applying the instrument, at which point the only differing factor is replaced by the common marginal $\alpha_A=\beta_A$. Set $Y_i\coloneqq B_1\cdots B_{i-1}B_{i+1}\cdots B_bX$. For either state, the entropy chain rule gives
\begin{align}
 I(U\rangle B^bX)
 &=H(B_iY_i)-H(UB_iY_i)\label{eq:chainone}\\
 &=H(Y_i)-H(UY_i)+H(B_i|Y_i)-H(B_i|UY_i).
 \label{eq:chaintwo}
\end{align}
The first two terms on the right side of \eqref{eq:chaintwo} agree for the two states. By the conditional entropy bound in \eqref{eq:afw}, each of the last two changes by at most $2u\log_2|B|+g(u)$. Summing over $i$ as in \cite{LS09}, we find that
\begin{equation}
 \left|I(U\rangle B^bX)_{\omega^{(b)}}-I(U\rangle B^bX)_{\omega^{(0)}}\right|
 \leq b\left(4u\log_2|B|+2g(u)\right).
 \label{eq:onewaytel}
\end{equation}
The bound holds for every instrument. Taking the suprema, dividing by $b$, and passing to the limit in \eqref{eq:dw-forward} proves \eqref{eq:same-side}.

\subsubsection{Adjusting Alice's marginal by a local channel}
Now let $\rho_{AB}$ and $\sigma_{AB}$ be arbitrary, with $\delta\coloneqq\frac12\norm{\rho-\sigma}_1$. We construct a local channel that maps $\rho_A$ to $\sigma_A$ while disturbing $\rho_{AB}$ by at most $\sqrt\delta+\delta/2$ in trace distance. Applying \eqref{eq:same-side} will then finish the proof.

We use the filter from Winter's quantum coupling argument \cite[proof of Proposition~5]{Winter16}. Let $Z_+$ denote the positive part of a Hermitian operator $Z$, obtained by replacing its negative eigenvalues by zero. Define
\begin{equation}
 W\coloneqq \rho_A+(\sigma_A-\rho_A)_+
 =\sigma_A+(\rho_A-\sigma_A)_+,\qquad K\coloneqq\sqrt{\sigma_A}\,W^{-1/2},
 \label{eq:wfilter}
\end{equation}
where the inverse is taken on the support of $W$. Thus $W\geq\rho_A,\sigma_A$, and $\Tr[W]-1=\frac12\norm{\rho_A-\sigma_A}_1\leq\delta$. It follows that
\begin{align}
 K^\dagger K&=W^{-1/2}\sigma_AW^{-1/2}\leq I_A,\label{eq:filter1}\\
 \sigma_A-K\rho_AK^\dagger&=K(W-\rho_A)K^\dagger\geq0.
 \label{eq:filter2}
\end{align}
The trace $p$ of \eqref{eq:filter2} is at most $\Tr[W-\rho_A]\leq\delta$ by \eqref{eq:filter1}. For $p>0$, set $\nu_A\coloneqq(\sigma_A-K\rho_AK^\dagger)/p$, and otherwise choose any state $\nu_A$. The local channel
\begin{equation}
 \cT(Z)\coloneqq KZK^\dagger+\Tr[(I_A-K^\dagger K)Z]\,\nu_A
 \label{eq:localfix}
\end{equation}
satisfies $\cT(\rho_A)=\sigma_A$. Its second term prepares $\nu_A$ upon failure of the operation with Kraus operator $K$.

Let $\rho'_{AB}\coloneqq(\cT\otimes\id_B)(\rho_{AB})$, and omit the identity on $B$ in products with $K$. We first estimate the disturbance of a purification. We use $\norm{Z}_2=\sqrt{\Tr[Z^\dagger Z]}$ for the Hilbert--Schmidt norm, which agrees with the Euclidean norm on vectors. For any purification $\ket w$ of $\rho_{AB}$, set $\ket{w'}\coloneqq K\ket w$. Then
\begin{align}
 \norm{\ket w-\ket{w'}}_2^2
 &=\Tr[(I_A-K)^\dagger(I_A-K)\rho_A]\label{eq:dist1}\\
 &\leq\Tr[(I_A-K)^\dagger(I_A-K)W]\label{eq:dist2}\\
 &=\norm{\sqrt W-\sqrt{\sigma_A}}_2^2\label{eq:dist3}\\
 &=\Tr[W]+1-2\Tr[\sqrt W\sqrt{\sigma_A}]\leq\delta .
 \label{eq:dist4}
\end{align}
We used $\rho_A\leq W$ in \eqref{eq:dist2}, $K\sqrt W=\sqrt{\sigma_A}$ in \eqref{eq:dist3}, and the operator monotonicity of the square root, giving $\sqrt W\geq\sqrt{\sigma_A}$, in \eqref{eq:dist4}. In particular, $\Tr[(\sqrt W-\sqrt{\sigma_A})\sqrt{\sigma_A}]\geq0$ because the trace of the product of two positive semidefinite operators is nonnegative, even if they do not commute. Since both vectors have norm at most one, adding and subtracting $\ket{w'}\bra w$ gives
\begin{equation}
 \norm{\proj w-\proj{w'}}_1
 \leq\left(\norm{\ket w}_2+\norm{\ket{w'}}_2\right)\norm{\ket w-\ket{w'}}_2
 \leq2\sqrt\delta.
 \label{eq:dist5}
\end{equation}
Tracing out the purifying system and adding the positive semidefinite failure term of trace $p$ in \eqref{eq:localfix} now gives
\begin{align}
 \frac12\norm{\rho-\rho'}_1&\leq\sqrt\delta+p/2\leq\sqrt\delta+\delta/2,\label{eq:dist6}\\
 \frac12\norm{\rho'-\sigma}_1&\leq u_\delta\coloneqq\min\{1,\sqrt\delta+3\delta/2\}.
 \label{eq:dist7}
\end{align}
Since $\rho'_A=\sigma_A$, monotonicity under Alice's local channel and \eqref{eq:same-side} imply
\begin{equation}
 \ED^\to(\rho)\geq\ED^\to(\rho')
 \geq\ED^\to(\sigma)-4u_\delta\log_2|B|-2g(u_\delta).
 \label{eq:fcontinuous}
\end{equation}
Interchanging $\rho$ and $\sigma$ gives the other direction. As $\delta\to0$, the error tends to zero uniformly on the state space for fixed dimensions. The same compactness argument as in Section~\ref{sec:limit} now establishes attainment in \eqref{eq:forward}.

\subsection{Forward secret-key agreement}\label{sec:fkey}
We next consider protocols in which all public messages go from Alice to Bob. Let $\KD^\to$ and $P_\to$ denote the quantities in \eqref{eq:kd} and \eqref{eq:pt} under this restriction. The equivalence with the key generation task retains the direction of communication \cite{HHHO09,WTB17,SW25key}. Let $P$ denote the unassisted private classical capacity, with uniform messages $X$, vanishing decoding error, and $I(X;E^n)\to0$. Devetak established the first equality below~\cite[Section~3 of the preprint]{D05key}. We give the second and explain how the first follows with our secrecy criterion.
\begin{equation}
 P(\N)=P_\to(\N)=\max_{\theta\in\cS(A)}\KD^\to(S:B)_{\rho^\theta}.
 \label{eq:forwardkey}
\end{equation}
For the second equality, the proof of Lemma~\ref{lem:keystrong} applies to forward distillation. Running the separate protocols sends messages only to Bob, and the tests in \eqref{eq:alltests} are never implemented. The proof of \eqref{eq:nearprivate} also requires only forward communication. Thus the forward operations listed after \eqref{eq:forward} give the converse by \eqref{eq:keygroup}--\eqref{eq:keyend}, with $\KD^\to$ throughout. Achievability follows from independent preparations and forward key distillation.

To prove the first equality and attainment, consider a bipartite state $\alpha_{AB}$ with purifying system $E$. In the Devetak--Winter formula \cite[Theorem~2.8]{DW05}, Alice measures $A^b$ with a positive operator-valued measure, obtains $X$, and processes $X$ classically to give a public variable $T$. Optimizing over these two steps, denoted collectively by $\mathcal M$, gives
\begin{equation}
 \KD^\to(\alpha)=\lim_{b\to\infty}\frac1b\sup_{\mathcal M}
 \left[I(X;B^b|T)-I(X;E^b|T)\right],
 \label{eq:dwkey}
\end{equation}
where $I(X;Z|T)\coloneqq H(Z|T)-H(Z|XT)$, evaluated on the resulting state. For achievability, apply the Devetak--Winter bound to the classical variable $X$ and systems $B^bT$ and $E^bT$. The two terms $I(X;T)$ cancel. To see why no bound on the public communication rate is needed in the converse, let $X$ and $Y$ be the final keys of size $M$ and $T$ the entire transcript. Alice can combine her operations into one measurement with outcome $(X,T)$ and announce $T$. Including $T$ in the first argument of each mutual information leaves their difference unchanged. For trace distance $\delta$ from an ideal key, data processing for Bob's decoding and \eqref{eq:afw} give
\begin{align}
 I(X;B^b|T)-I(X;E^b|T)
 &\geq H(X|E^bT)-H(X|Y)\label{eq:forward-dp}\\
 &\geq(1-4\delta)\log_2 M-2g(\delta).\label{eq:forward-afw}
\end{align}
The ideal conditional entropies are $\log_2 M$ and zero, and the correction is independent of the size of $T$. Dividing by $b$ and letting $\delta$ vanish gives the converse in \eqref{eq:dwkey}.

For $\alpha=\rho^\theta$ in \eqref{eq:resource}, purify the output by retaining the environment of an isometric extension of $\N$. Alice measures $S^b$, so she can equivalently measure before the channel acts. For each $T=t$ of positive probability, this prepares an ensemble of input states for $\N^{\otimes b}$. Thus $I(X;B^b)_{T=t}-I(X;E^b)_{T=t}$ is at most the maximum over all such ensembles. Averaging over $t$ and using Devetak's regularized private capacity formula \cite[Eq.~(30) of the preprint]{D05key} gives $\KD^\to(\rho^\theta)\leq P(\N)$. Conversely, sending a uniform message with a private code yields a key. Vanishing mutual information leakage implies vanishing trace distance from independence by Pinsker's inequality, and the decoding error vanishes. Thus $P(\N)\leq P_\to(\N)$ by Appendix~\ref{app:coherent-key}.

It remains to prove continuity of $\KD^\to$ in fixed dimensions. Take $|E|=|A||B|$.

Suppose $\alpha_A=\beta_A$ and $\frac12\norm{\alpha-\beta}_1\leq u\leq1$. By Uhlmann's theorem and \eqref{eq:fvg}, we can choose purifications on $ABE$ within trace distance $v=\sqrt{1-(1-u)^2}$. For a fixed $\mathcal M$, replace one purification at a time as in \eqref{eq:fhybrid}. For $Z=B,E$, write $Z_{\ne i}$ for all copies except $i$. On tracing out $Z_i$ from $XTZ^b$, the two consecutive states agree because the input on $A_i$ is the same. The chain rule gives
\begin{align}
 I(X;Z^b|T)
 &=I(X;Z_{\ne i}|T)+H(Z_i|Z_{\ne i}T)
   -H(Z_i|XZ_{\ne i}T).
 \label{eq:keytel}
\end{align}
Only the last two terms can change. The trace distance before tracing out $Z_i$ is bounded by $u$ for Bob and by $v$ for Eve. Applying \eqref{eq:afw} twice to each mutual information, summing over $i$, and taking the suprema and limit in \eqref{eq:dwkey} gives
\begin{align}
 |\KD^\to(\alpha)-\KD^\to(\beta)|
 &\leq 4u\log_2|B|+2g(u)+4v\log_2(|A||B|)+2g(v)
 \eqqcolon w(u).
 \label{eq:kdcontinuity}
\end{align}
Here $g$ is defined in \eqref{eq:binary}. For arbitrary $\rho$ and $\sigma$, the channel in \eqref{eq:localfix} gives $\rho'$ with $\rho'_A=\sigma_A$ and the distance bound in \eqref{eq:dist7}. Since Alice can apply this channel locally,
\begin{equation}
 \KD^\to(\rho)\geq\KD^\to(\rho')\geq\KD^\to(\sigma)-w(u_\delta).
 \label{eq:kdcontinuity2}
\end{equation}
Interchanging the states proves continuity in fixed dimensions. The maximum in \eqref{eq:forwardkey} thus exists. The distinction from the two-way case is the availability of \eqref{eq:dwkey}, in which the measurement acts only at Alice.

\section{Canonical purifications and teleportation of a block of qubits}\label{app:canonical}
In \eqref{eq:goodport}, we need a single measurement that works for every port. We first prove the continuity bound that allows us to use the same canonical purification in each comparison. We then ask what happens if Alice and Bob can choose their shared resource and wish to recover the entire block.

For states $\alpha$ and $\beta$ on the same system, we claim that their canonical purifications in \eqref{eq:canonical} satisfy
\begin{equation}
 \frac12\norm{\psi^\alpha-\psi^\beta}_1\leq\sqrt{\norm{\alpha-\beta}_1}.
 \label{eq:canonical-bound}
\end{equation}
To see this, let $H\coloneqq\sqrt\alpha-\sqrt\beta$, and choose an orthonormal eigenbasis $(\ket k)_k$ of $H$ with eigenvalues $h_k$. The identity $\alpha-\beta=\sqrt\alpha H+H\sqrt\beta$ gives the Powers--St{\o}rmer inequality~\cite{PS70} as follows.
\begin{align}
 \norm{\alpha-\beta}_1
 &\geq\sum_k\left|\bra k(\alpha-\beta)\ket k\right|\label{eq:ps1}\\
 &=\sum_k |h_k|\bra k(\sqrt\alpha+\sqrt\beta)\ket k\label{eq:ps2}\\
 &\geq\sum_k |h_k|^2=\Tr[H^2]=2-2\Tr[\sqrt\alpha\sqrt\beta].
 \label{eq:ps3}
\end{align}
Measuring in the eigenbasis of $H$ cannot increase the trace distance, giving \eqref{eq:ps1}. In \eqref{eq:ps3}, the sum of two nonnegative numbers is at least the absolute value of their difference, here $|h_k|$. By \eqref{eq:overlap} and the pure-state case of \eqref{eq:fvg}, we obtain
\begin{align}
 \left(\frac12\norm{\psi^\alpha-\psi^\beta}_1\right)^2
 &=1-\left(\Tr[\sqrt\alpha\sqrt\beta]\right)^2\label{eq:ps4}\\
 &\leq 2-2\Tr[\sqrt\alpha\sqrt\beta]\leq\norm{\alpha-\beta}_1,
 \label{eq:ps5}
\end{align}
proving \eqref{eq:canonical-bound}.

\paragraph{How many extra ports are needed?}
Suppose that Alice and Bob share the canonical purification $\psi^\sigma_{S^KP^K}$ of $\sigma$ in \eqref{eq:sigma}. By \eqref{eq:turnpair}, including the inputs and references gives the canonical purification of the product state in \eqref{eq:decouple}. For $\Psi=\psi^\Xi$ in \eqref{eq:comparison}, \eqref{eq:canonical-bound} and Lemma~\ref{lem:ports} give
\begin{equation}
 \frac12\norm{(\psi^\theta_{RA})^{\otimes m}\otimes\psi^\sigma_{S^KP^K}-\Psi}_1
 \leq\sqrt{2\eta_{m,s}}\leq\sqrt{\frac{2c_d\sqrt m}{s+1}}.
 \label{eq:jointideal}
\end{equation}
Alice's measurement in \eqref{eq:povm} and Bob's selection recover all $m$ pairs from $\Psi$. By contractivity, \eqref{eq:jointideal} bounds the joint trace distance from $(\psi^\theta_{RP})^{\otimes m}$ when using $\psi^\sigma$.

For $\theta=I/2$ this gives deterministic teleportation of $m$ qubits~\cite{KMSH21,MSK21}. The joint entanglement fidelity $F$, i.e., the probability of passing the joint Bell test on the $m$ reference--output pairs, tends to one if $s/\sqrt m\to\infty$, since \eqref{eq:jointideal} bounds $1-F$.

To see necessity, allow an arbitrary shared resource independent of the inputs. Bob's only operation is to select and order $m$ distinct qubit ports out of $m+s$ as specified by Alice's message $u$. See \cite[Theorem~7]{MSK21} for the finite-blocklength optimization. Using labels $0,1$ for the qubit basis in \eqref{eq:phi}, let $X$ and $Y$ count the ones we would obtain by measuring the references and \emph{all} the ports, respectively, in the computational basis before selection. We do not actually measure these counts.

For every $u$, the Bell projector $\Pi_u$ on the indicated pairs, extended by the identity on the unused ports, satisfies
\begin{equation}
 \Pi_u\leq\Pi_{\{0\leq Y-X\leq s\}}.
 \label{eq:count-support}
\end{equation}
Indeed, in each basis vector contributing to $\ket{\Phi_2}^{\otimes m}$ the selected bits agree with the reference bits. The unused ports contribute between zero and $s$ ones. The projector on the right of \eqref{eq:count-support} projects onto the span of all basis vectors satisfying the count condition. It is independent of $u$.

Write $p_u$ for the probability of $u$ and $\omega_u$ for the conditional state of the references and all ports. Since Alice's local operation is trace preserving upon averaging over $u$, the state $\sum_u p_u\omega_u$ is the initial product of the reference and port marginals. In this averaged state $X$ is binomial with parameters $m$ and $1/2$, independently of $Y$. Therefore,
\begin{align}
 F&=\sum_u p_u\Tr[\Pi_u\omega_u]
 \leq\Tr\!\left[\Pi_{\{0\leq Y-X\leq s\}}\sum_u p_u\omega_u\right]\label{eq:joint-port-test}\\
 &=\Prob\{0\leq Y-X\leq s\}
 =\sum_y\Prob\{Y=y\}\Prob\{y-s\leq X\leq y\}\label{eq:count-prob}\\
 &\leq\max_{k\in\mathbb Z}\Prob\{k\leq X\leq k+s\}.\label{eq:count-max}
\end{align}
The binomial probabilities decrease with distance from $m/2$, so a maximizing interval is centered as close as possible to $m/2$. If $s\leq C\sqrt m$ along a subsequence for some finite $C$, its half-width is at most $C$ standard deviations. The central limit theorem for $(2X-m)/\sqrt m$ then gives $\limsup F\leq\Prob\{|Z|\leq C\}<1$ along this subsequence for a standard normal $Z$. Thus $s/\sqrt m\to\infty$ is necessary for joint fidelity tending to one in this model. This argument does not apply to the marginal criterion in \eqref{eq:marg}.

\end{document}